\documentclass[a4paper,11pt]{article}
\usepackage{iftex}
\ifPDFTeX\pdfoutput=1\fi 
\usepackage{setspace}
\PassOptionsToPackage{hyperfootnotes=true}{hyperref}
\newif\ifreviewjhep
\IfFileExists{jheppub.sty}{\reviewjheptrue}{\reviewjhepfalse}
\ifreviewjhep\usepackage{jheppub}\else
  \usepackage[hmargin=.088\paperwidth,vmargin=24mm]{geometry}
  \usepackage{amsmath,amssymb,graphicx}
  \numberwithin{equation}{section}
  \usepackage[numbers,sort&compress]{natbib}
  \usepackage{hyperref}
  \newcommand{\acknowledgments}{\section*{Acknowledgments}}
  \let\reviewauthor\author
  \renewcommand{\author}[2][]{\gdef\reviewname{#2}}
  \newcommand{\affiliation}[2][]{\expandafter\gdef\csname reviewaff#1\endcsname{#2}}
  \newcommand{\emailAdd}[1]{\gdef\reviewemail{#1}}
  \renewcommand{\abstract}[1]{\gdef\reviewabstract{#1}}
  \let\reviewtitle\maketitle
  \renewcommand{\maketitle}{\reviewauthor{\reviewname\\{\small\reviewaffa}\\{\small\reviewaffb}\\{\small\reviewemail}}\date{}\reviewtitle
    \noindent\textbf{Abstract.}\ \reviewabstract\clearpage\tableofcontents\clearpage}
\fi
\usepackage[T1]{fontenc} 
\usepackage{mathrsfs} 
\usepackage{shuffle}
\usepackage{empheq}
\usepackage{bm,bbm}
\usepackage{verbatim}
 \usepackage{makecell}
 \usepackage{float} 
 \usepackage[makeroom]{cancel}

\usepackage{booktabs}
\usepackage{multirow}

\usepackage{amsmath, amssymb, amsthm}
\let\mathscrRsfs\mathscr
\usepackage{mathtools}  
\usepackage{dsfont}
\usepackage[mathscr]{eucal}
 
\usepackage{tikz-cd}

\usepackage{array}
\usepackage{xcolor}
\hypersetup{colorlinks=true,allcolors=blue,hypertexnames=false}
\usepackage[numberlinked=true]{footnotebackref}
\newlength{\cellpadding}
\newcommand{\tablepadding}[1]{\setlength{\cellpadding}{#1}\renewcommand{\arraystretch}{0}}
\newcommand{\celltop}{\vcenter\bgroup\kern\cellpadding
  \hbox\bgroup\renewcommand{\arraystretch}{1.18}\ignorespaces}
\newcommand{\cellbottom}{\unskip\egroup\kern\cellpadding\egroup}
\newcolumntype{V}{>{\(\celltop}c<{\cellbottom\)}}
\newcolumntype{J}{>{\(\celltop}l<{\cellbottom\)}}
\newcolumntype{M}{>{\celltop\(}c<{\)\cellbottom}}

\usepackage{slashed}
 \usepackage{colortbl}
 
\DeclareRobustCommand{\frl}[1]{\url{#1}\hspace{0.5em} {\bf\color{orange}   \rule{0.5em}{.81em}  } \hspace{0.5em}}

\newcommand{\g}{\mathfrak g}
\newcommand{\eps}{\epsilon_p}\newcommand{\norm}[1]{\lVert #1\rVert}

\theoremstyle{definition}
\newtheorem{theorem}{Theorem}[section]  
\newtheorem{lemma}[theorem]{Lemma}       
\newtheorem{proposition}[theorem]{Proposition}
\newtheorem{corollary}[theorem]{Corollary}
\newtheorem{conjecture}[theorem]{Conjecture}

\theoremstyle{definition}
\newtheorem{definition}{Definition}[section]   
\newtheorem{example}[definition]{Example}      

\theoremstyle{remark}
\newtheorem{remark}{Remark}[section]        

\newcommand{\bedef}{\begin{definition}}
\newcommand{\eedef}{\end{definition}}

\newcommand{\bethm}{\begin{theorem}}
\newcommand{\eethm}{\end{theorem}}

\newcommand{\bermk}{\begin{remark}}
\newcommand{\eermk}{\end{remark}}

\newcommand{\belma}{\begin{lemma}}
\newcommand{\eelma}{\end{lemma}}

\newcommand{\beconj}{\begin{conjecture}}
\newcommand{\eeconj}{\end{conjecture}}

\newcommand{\beprop}{\begin{proposition}}
\newcommand{\eeprop}{\end{proposition}}

\newcommand{\becor}{\begin{corollary}}
\newcommand{\eecor}{\end{corollary}}

\newcommand{\beex}{\begin{example}}
\newcommand{\eeex}{\end{example}}

       \newcommand{\ceff}{c^\text{eff}}

\usepackage{xparse}

\newcommand{\Def}[1][]{%
  \par\medskip\noindent \textbf{Definition%
  \if\relax\detokenize{#1}\relax
  \else\ (\textbf{#1})%
  \fi. } \ignorespaces
}
\newcommand{\Thm}[1][]{%
  \par\medskip\noindent \textbf{Theorem%
  \if\relax\detokenize{#1}\relax
  \else\ (\textbf{#1})%
  \fi. } \ignorespaces
}
\newcommand{\Lem}[1][]{%
  \par\noindent\textbf{Lemma%
  \if\relax\detokenize{#1}\relax
  \else\ (\textbf{#1})%
  \fi. }\ignorespaces
}
\newcommand{\Prop}[1][]{%
  \par\noindent\textbf{Proposition%
  \if\relax\detokenize{#1}\relax
  \else\ (\textbf{#1})%
  \fi. }\ignorespaces
}

\newcommand{\wt}{\widetilde}

\newcommand{\wh}{\widehat}

\newcommand{\al}{\alpha}
\newcommand{\bt}{\beta}

\usepackage{tikz}

\newcommand{\be}{\begin{equation}}
\newcommand{\ee}{\end{equation}}
\newcommand{\bpm}{\begin{pmatrix}}
\newcommand{\epm}{\end{pmatrix}}

\newcommand{\beqn}{\begin{eqnarray}}
\newcommand{\eeqn}{\end{eqnarray}}

\newcommand{\p}{\partial}

\newcommand{\Z}{\mathbb Z}

\usepackage{pgffor}
\foreach \x in {A,...,Z}{
  \expandafter\xdef\csname b\x\endcsname{\noexpand\mathbb{\x}}
}
\foreach \x in {A,...,Z}{
  \expandafter\xdef\csname c\x\endcsname{\noexpand\mathcal{\x}}
}
\foreach \x in {A,...,Z}{
  \expandafter\xdef\csname sc\x\endcsname{\noexpand\mathscr{\x}}
}
\foreach \x in {A,...,Z}{
  \expandafter\xdef\csname s\x\endcsname{\noexpand\mathscr{\x}}
}
\foreach \x in {A,...,Z}{
  \expandafter\xdef\csname sf\x\endcsname{\noexpand\mathsf{\x}}
}
\foreach \x in {a,...,z}{
  \expandafter\xdef\csname sf\x\endcsname{\noexpand\mathsf{\x}}
}
\foreach \x in {a,...,z}{
  \expandafter\xdef\csname ds\x\endcsname{\noexpand\mathds{\x}}
}
\foreach \x in {A,...,Z}{
  \expandafter\xdef\csname  fk\x\endcsname{\noexpand\mathfrak{\x}}
}
\foreach \x in {a,...,z}{
  \expandafter\xdef\csname  fk\x\endcsname{\noexpand\mathfrak{\x}}
}
\foreach \x in {A,...,Z}{
  \expandafter\xdef\csname ss\x\endcsname{\noexpand\mathscrRsfs{\x}}
}
 
\usepackage{etoolbox}

\newcommand{\DeclareOperator}[1]{%
  \expandafter\DeclareMathOperator\csname #1\endcsname{#1}%
}
 
\newcommand{\DeclareText}[1]{%
  \expandafter\providecommand\csname #1\endcsname{\ensuremath{\mathrm{#1}}}%
}

\newcommand{\DeclareBoldface}[1]{%
  \expandafter\providecommand\csname #1\endcsname{\ensuremath{\mathbf{#1}}}%
}

\newcommand{\DeclareSerif}[1]{%
  \expandafter\providecommand\csname #1\endcsname{\ensuremath{\mathsf{#1}}}%
}

\forcsvlist{\DeclareOperator}
{gr, Sym, Fun, End, Aut, Inn, Out, Pic, Tor, Bock, Ext, Hom, Spec, FPdim, Dim, Ker, Cok, PE, PL, rk,Diag,diag, arccosh, sgn, Real, Res, Imag, Tr, tr, lcm, Span, GL, SL, PGL, PSL,   Sq, Arf, ABK, HH, HC, PV, Map
}

\forcsvlist{\DeclareText}{Strip,Tube,Dome,Tub,Dom,id,Id,ev,coev, 
 Spin,Pin,HB,CB,HS,SNF,AdS,Irr, OS,
Ch,CFT,QFT,YM,Ver,SU,SO,Sp,Vol,Vect,sVec,sVect,Reps,Grp,Bord,op,loc 
 }
 
\forcsvlist{\DeclareBoldface}{Mod,Bimod,Alg}
\forcsvlist{\DeclareSerif}{Cats}

\ifreviewjhep
\fi
\allowdisplaybreaks[1]

\author[a,b ]{Hongliang Jiang} 
\affiliation[a]{Center for Mathematics and Interdisciplinary Sciences, Fudan University, Shanghai 200433, China }
\affiliation[b]{Shanghai Institute for Mathematics and Interdisciplinary Sciences (SIMIS), Shanghai 200433, China} 

\emailAdd{jianghongliang@fudan.edu.cn }

\title{ Higgsless Lagrangian SCFTs, VOAs, and Macdonald indices}

\abstract{
Four-dimensional $\mathcal N=2$ superconformal field theories (SCFTs) with trivial Higgs branches provide a natural starting point for the systematic classification and deeper understanding of the SCFT/VOA correspondence. Their associated vertex operator algebras (VOAs) are expected to be strongly finite, yet need not be rational.   In this paper, we propose  the associated VOAs for all Higgsless Lagrangian SCFTs, which have been classified recently.  These VOAs fall into two distinct classes, which we refer to as the uniform and non-uniform classes. In the uniform class, the associated VOAs are described by   higher-rank generalizations of the doublet algebra, whereas the non-uniform cases are either identified through bootstrap methods or admit a free-field screening construction. Our proposals are supported by several pieces of evidence, including agreement of the central charges, matching of the series expansions of the SCFT Schur indices and the corresponding VOA supercharacters to very high orders, and consistency with the high-temperature asymptotics. For the uniform class, we further propose a simple and general formula for the     characters of    non-vacuum modules. In several  simple examples, we verify  explicitly that  the general formulas capture the known results and   satisfy  the corresponding modular linear differential equations. We also investigate the Macdonald indices of these theories. For the uniform class, we propose a simple closed-form general formula that  correctly reproduces both the Hall–Littlewood and Schur limits, and agrees with the gauge-integral description to high orders in the series expansion.
Taken together, our higher-rank doublet algebra, its module character formulas, and our Macdonald index expressions  point towards a possible unified framework for describing a large class of Higgsless SCFTs. In particular, specializing to rank one, this framework reproduces known results for non-Lagrangian Higgsless SCFTs associated with doublet algebras.
}

\begin{document}
\maketitle

 \section{Introduction}

 Understanding strongly coupled quantum field theories (QFTs) is one of the most important and challenging problems in theoretical physics. Supersymmetry provides a powerful framework in which many observables can be computed exactly. In particular, certain protected sectors exhibit rich mathematical structures while retaining considerable physical simplicity. One of the most prominent examples is the SCFT/VOA correspondence \cite{Beem:2013sza}.

Although the SCFT/VOA correspondence has been studied for more than a decade, it is fair to say that our understanding of it remains rather limited. One of the most fundamental questions is: given an SCFT, how can we identify its associated VOA? This is a central problem in the study of the SCFT/VOA correspondence. However, there is currently  {no simple universal}   method for identifying the associated VOA of a given SCFT. This difficulty persists even for Lagrangian SCFTs. Although these theories have been classified \cite{Bhardwaj:2013qia}, the associated VOAs are still unknown in most cases. While a well-defined BRST procedure exists for constructing these VOAs, its practical implementation is often rather tedious. To make progress on this question, it is natural to begin with an even simpler class of SCFTs.

In this paper, we address this question for a particularly simple class of Lagrangian SCFTs with trivial Higgs branches (HBs). This problem is interesting for at least two reasons. First, this family  of theories has been classified, initially in~\cite{Chen:2026vyz}, with the two missing theories subsequently identified in~\cite{Jiang20273}.~\footnote{The original classification in the first version of \cite{Chen:2026vyz} missed two exceptional theories $\cE_7,\cE_8$, which were later identified by the present author, with details given in \cite{Jiang20273}. } Second, it has been conjectured that  the Higgs branch can be identified with the associated variety of the corresponding VOA \cite{Beem:2017ooy}. Thus, a trivial Higgs branch suggests a particularly simple algebraic structure for the VOA. Indeed, VOAs whose associated varieties are trivial are precisely the lisse, or \(C_2\)-cofinite, VOAs.

Based on the classification in \cite{Chen:2026vyz,Jiang20273}, we denote these  Higgsless Lagrangian SCFTs by \(\cX,\cY,\cZ,\cE_7,\cE_8,\wh\cD_k\), where the first three, \(\cX,\cY,\cZ\), are sporadic theories, the next two $\cE_7,\cE_8$ are exceptional theories, and the last one $\wh\cD_k$ is an infinite family. Given  the classification of Higgsless Lagrangian SCFTs, we propose a complete identification of their associated VOAs. Interestingly, our results naturally fall into two classes. For the first class, consisting of \(\cY,\cE_7,\cE_8,\wh\cD_k\), the associated VOAs admit a uniform description in terms of higher-rank generalizations of doublet algebras, denoted by \(\cA (\fkg,p)\).   The second class, consisting of \(\cX\) and \(\cZ\), has no known description of this form. The VOA associated with the simplest case, \(\cX\), was already identified using bootstrap methods in \cite{Chen:2026vyz}. Here, we tackle the remaining case, \(\cZ\), and propose a free-field realization of its VOA in terms of screening charges. We also establish its set of strong generators up to conformal weight ten. Our proposal for these VOAs is   supported by agreement in  the central charges,  and {high-temperature asymptotic behavior},  \footnote{Interestingly, we find that the   Schur index of $\cE_7$ is exponentially suppressed  in the high-temperature limit, and the effective central charge is negative. }  as well as by  highly nontrivial agreement between the Schur index and the corresponding VOA character to high orders.   In the uniform class, we also find that the   character formula for the  vacuum module  of the higher rank doublet algebra admits a simple generalization  to the non-vacuum case. We test this general formula in several simple examples. It not only reproduces the known results in the literature, but  also satisfies the modular linear differential equation. 

We then turn to the Macdonald indices of these theories and propose closed-form expressions for them. For \(\cY,\cE_7,\cE_8,\wh\cD_k\), we again find a   simple general  formula. Our proposal correctly reproduces both the Hall–Littlewood and Schur limits,  and agrees with direct gauge-integral computations to high orders. For $\cX$, we also find a simple closed-form expression. A simple closed-form expression for the Macdonald index of $\cZ$, however, remains an open problem.

The rest of the paper is organized as follows. In Section \ref{HgslsSCFT}, we review the classification of Higgsless Lagrangian SCFTs, together with their basic properties and Hall–Littlewood indices. In Section \ref{doubletalgs}, we review the   free-field construction of higher-rank doublet VOAs, their character formulas, and their high-temperature asymptotics.   In Section \ref{AssociatedVOA}, we propose the associated VOAs for all interacting Lagrangian  Higgsless SCFTs and present  {multiple pieces of supporting evidence}.  {In Section~\ref{sec:module-characters}, we discuss modularity and propose the formula for non-vacuum module characters.} In Section \ref{MacdInx}, we propose closed-form expressions for their Macdonald indices.
In Section \ref{doubalg}, we  specialize to the rank-one case associated with non-Lagrangian theories.
Finally, in Section \ref{conclusions}, we summarize our results and discuss several open questions. Some technical details are collected in the appendices.

\bigskip
\noindent
{\bf Note added}: While we were finalizing this paper, an updated version of \cite{Chen:2026vyz} appeared in which the authors conjecture the associated VOAs for most of the SCFTs and defer the details to \cite{CDR20262}. Their VOA identifications for $\cY,\wh\cD_k$, $\cE_7$, and $\cE_8$ overlap with ours. We thank the authors of \cite{CDR20262} for coordinating the submission to arXiv.

 \section{Higgsless Lagrangian SCFTs} \label{HgslsSCFT} \label{TripVOA}

In this section, we review the classification of interacting Higgsless Lagrangian  {SCFTs, their central charges and indices.}

 \subsection{Classification: \texorpdfstring{$\cX,\cY,\cZ,\cE_7,\cE_8,\wh\cD_k$}{X, Y, Z, E7, E8, D-hat k}}
The focus of this paper is on the interacting Higgsless Lagrangian 4d $\cN=2$ SCFTs, which have been classified \cite{Chen:2026vyz,Jiang20273}. \footnote{In the first version of the classification in \cite{Chen:2026vyz}, the $\cE_7,\cE_8$ theories  {were missing. The present author later identified them as Higgsless} \cite{Jiang20273}. }
They can be organized into six classes: three sporadic theories $\cX,\cY,\cZ$, two exceptional theories $\cE_7,\cE_8$, and an infinite sequence $\wh\cD_k$ with $k\in \bZ_{\ge 1}$. The non-sporadic {theories} are all orthosymplectic  gauge theories with  {bifundamental} half-hypermultiplets, and their quivers  take the shape of $E_7,E_8$ for $\cE_7,\cE_8$, and $D_{2k+2}$ for $ \wh\cD_k$, respectively.
The explicit  {descriptions of these theories are} given below:

\begin{enumerate}%[label=(\roman*), leftmargin=*, itemsep=1em]
	\item \(\cX=\mathrm{USp}(4)   \) with one half-hypermultiplet in the \(\mathbf{16}\)

	\item \(\cY=\mathrm{SU}(3) \times \mathrm{SU}(2)\) with one half-hypermultiplet in the \( (\mathbf{8} , \mathbf{2}) \)

	\item $\cZ= \mathrm{SO}(6) - \mathrm{USp}(8) - \text{a half-hypermultiplet in the }\mathbf{asym3} $, with gauge group $\mathrm{SO}(6)\times\mathrm{USp}(8)$ and one half-hypermultiplet  in each of the representations $(\mathbf6,\mathbf8)$ and $(\mathbf1,\mathbf{48})$, where $\mathbf{48} $ is the traceless third exterior power of the defining representation $\bf 8$ of $\mathrm{USp}(8)$
	\bigskip
	
		\item  \(\cE_7\)= $\hspace{.3cm}$\begin{tikzpicture}[
		baseline=(usp4.center),
		 scale=0.7907, % <--- Add this to scale down
		transform shape,
			% Define styles for the nodes
			soNode/.style={
				circle,
				draw=black,
				fill=orange!15,
				minimum size=1.8cm,
				inner sep=1pt,
				font=\large
			},
			uspNode/.style={
				circle,
				draw=black,
				fill=blue!10,
				minimum size=1.8cm,
				inner sep=1pt,
				font=\large
			},
			% Define style for the connecting lines
			edge/.style={thick, draw=black}
			]
			
			% Central node
			\node[uspNode] (usp16) at (0,0) {\(\mathrm{USp}(16)\)};
			
			% Top arm (Length 1) - Vertical
			\node[soNode] (so10) at (0, 2.5) {\(\mathrm{SO}(10)\)};
			\draw[edge] (usp16) -- (so10);
			
			% Left arm (Length 2) - Horizontal
			\node[soNode] (so12) at (-2.5, 0) {\(\mathrm{SO}(12)\)};
			\node[uspNode] (usp4) at (-5.0, 0) {\(\mathrm{USp}(4)\)};
			\draw[edge] (usp16) -- (so12);
			\draw[edge] (so12) -- (usp4);
			
			% Right arm (Length 3) - Horizontal
			\node[soNode] (so14) at (2.5, 0) {\(\mathrm{SO}(14)\)};
			\node[uspNode] (usp8) at (5.0, 0) {\(\mathrm{USp}(8)\)};
			\node[soNode] (so6)  at (7.5, 0) {\(\mathrm{SO}(6)\)};
			
			\draw[edge] (usp16) -- (so14);
			\draw[edge] (so14) -- (usp8);
			\draw[edge] (usp8) -- (so6);
			
		\end{tikzpicture}
		
		\item  \( \cE_8\)= $\hspace{.3cm}$\begin{tikzpicture}[
		baseline=(usp8.center),
			 scale=0.751, % <--- Add this to scale down
			transform shape,
			% Define styles for the nodes (using circles)
			soNode/.style={
				circle,
				draw=black,
				fill=orange!15,
				minimum size=1.9cm,
				inner sep=1pt,
				font=\large
			},
			uspNode/.style={
				circle,
				draw=black,
				fill=blue!10,
				minimum size=1.9cm,
				inner sep=1pt,
				font=\large
			},
			% Define style for the connecting lines
			edge/.style={thick, draw=black}
			]
			
			% Central node
			\node[uspNode] (usp28) at (0,0) {\(\mathrm{USp}(28)\)};
			
			% Top arm (Length 1) - Vertical
			\node[soNode] (so16) at (0, 2.5) {\(\mathrm{SO}(16)\)};
			\draw[edge] (usp28) -- (so16);
			
			% Left arm (Length 2) - Horizontal
			\node[soNode] (so20) at (-2.5, 0) {\(\mathrm{SO}(20)\)};
			\node[uspNode] (usp8) at (-5.0, 0) {\(\mathrm{USp}(8)\)};
			\draw[edge] (usp28) -- (so20);
			\draw[edge] (so20) -- (usp8);
			
			% Right arm (Length 4) - Horizontal
			\node[soNode] (so24) at (2.5, 0) {\(\mathrm{SO}(24)\)};
			\node[uspNode] (usp16) at (5.0, 0) {\(\mathrm{USp}(16)\)};
			\node[soNode] (so12) at (7.5, 0) {\(\mathrm{SO}(12)\)};
			\node[uspNode] (usp4) at (10.0, 0) {\(\mathrm{USp}(4)\)};
			
			\draw[edge] (usp28) -- (so24);
			\draw[edge] (so24) -- (usp16);
			\draw[edge] (usp16) -- (so12);
			\draw[edge] (so12) -- (usp4);
			
		\end{tikzpicture}
		
		\item  \(\widehat\cD_k \)= $\hspace{.3cm}$\begin{tikzpicture}[
		baseline=(usp4k.center),
			scale=0.735, % <--- Add this to scale down
			transform shape,
			% Define styles for the nodes
			soNode/.style={
				circle,
				draw=black,
				fill=orange!15,
				minimum size=1.8cm,
				inner sep=1pt,
				font=\small
			},
			uspNode/.style={
				circle,
				draw=black,
				fill=blue!10,
				minimum size=1.8cm,
				inner sep=1pt,
				font=\small
			},
			% Define style for the connecting lines
			edge/.style={thick, draw=black}
			]
			
			% Central node
			\node[uspNode] (usp4k) at (0,0) {\(\mathrm{USp}(4k)\)};
			
			% Top arm (Length 1) - Vertical
			\node[soNode] (soTop) at (0, 2.5) {\(\mathrm{SO}(2k+2)\)};
			\draw[edge] (usp4k) -- (soTop);
			
			% Left arm (Length 1) - Horizontal
			\node[soNode] (soLeft) at (-2.5, 0) {\(\mathrm{SO}(2k+2)\)};
			\draw[edge] (soLeft) -- (usp4k);
			
			% Right arm (Long) - Horizontal
			\node[soNode] (so4k) at (2.5, 0) {\(\mathrm{SO}(4k)\)};
			\node[uspNode] (usp4k_4) at (5.0, 0) {\(\mathrm{USp}(4k-4)\)};
			
			% Dots to indicate continuation (shifted left)
			\node (dots) at (7.2, 0) {\Large \(\dots\)};
			
			\node[uspNode] (usp4) at (9.5, 0) {\(\mathrm{USp}(4)\)};
			\node[soNode] (so4) at (12.0, 0) {\(\mathrm{SO}(4)\)};
			
			% Draw right arm edges
			\draw[edge] (usp4k) -- (so4k);
			\draw[edge] (so4k) -- (usp4k_4);
			\draw[edge] (usp4k_4) -- (dots);
			\draw[edge] (dots) -- (usp4);
			\draw[edge] (usp4) -- (so4);
			
		\end{tikzpicture}
  %  \par\smallskip
\end{enumerate}
% HV1216 BEGIN 521

 In the orthosymplectic quivers above, each edge denotes one bifundamental half-hypermultiplet. In the $\wh\cD_k$ case,  starting from the central $\mathrm{USp}(4k)$ node, the long arm consists of the pairs $\mathrm{USp}(4j)-\mathrm{SO}(4j)$ in descending order from $j=k$ to $j=1$.  For $k=1$ the diagram reduces to three $\mathrm{SO}(4)$ nodes attached to $\mathrm{USp}(4)$.

The central charges can be read off from the counting of multiplets:
  \be
    a_{4d} = \frac{5n_v + n_h}{24},
    \qquad
    c_{4d} = \frac{2n_v + n_h}{12},
   \ee
   where \(n_v=\dim  G\), and a half-hypermultiplet in a representation \(\cR\) of \(G\) contributes \(\frac12\dim_{\mathbb C}\cR\) to \(n_h\), while a full hypermultiplet in \(\cR\) contributes \(\dim_{\mathbb C}\cR\) to \(n_h\).

For convenience, we also introduce the notation
\be
  c\equiv c_{2d}=-12c_{4d} = -(2n_v + n_h),\qquad
\widehat c^{\text{eff}}=48(c_{4d}-a_{4d}) .
\ee
Thus \(c\) is the central charge of the associated VOA. The quantity $\widehat c_{\rm eff}$ is introduced here for convenience; its  {precise relation to} the actual effective central charge is subtle, as we will explain later on.

Some important properties of these theories are summarized in Table~\ref{tabSCFT}:

 \begin{table}[htbp]
    \centering     \renewcommand{\arraystretch}{3.86} 
    \Large
    \tablepadding{5pt}
\setlength{\tabcolsep}{3pt}
    \begin{tabular}{|V|V|V|V|V||V|}
       \hline SCFT & \(a_{4d}\) & \(c_{4d}\) & \(c \) & \(\quad \widehat c^{\text{eff}} \quad \) & $(\fkg, p )$ \\
        \hline
        \(\cX\) & \(\displaystyle\frac{29}{12}\) & \(\displaystyle\frac{7}{3}\) & \(-28\) & \(-4\) & $\cellcolor{gray!15} (A_4, \frac53)$ \\
        \hline
        \(\cY\) & \(\displaystyle\frac{21}{8}\) & \(\displaystyle\frac{5}{2}\) & \(-30\) & \(-6\)& $(A_2,3)$ \\
        \hline
        \(\cZ\) & \(\displaystyle\frac{101}{8}\) & \(\displaystyle\frac{25}{2}\) & \(-150\) & \(-6\)& $\cellcolor{gray!15} (E_6, \frac32)$ \\
        \hline
        \(\cE_7\) & \(\displaystyle\frac{2387}{24}\) & \(\displaystyle\frac{595}{6}\) & \(-1190\) & \(-14\)& $(E_7, 2)$ \\
        \hline
        \(\cE_8\) & \(\displaystyle\frac{929}{3}\) & \(\displaystyle\frac{928}{3}\) & \(-3712\) & \(-16\) & $(E_8, 2)$ \\
        \hline
        \( \wh\cD_k\) & $\frac{(k+1)(16k^2+20k+5)}{12}$ & $\frac{(k+1)^2(4k+1)}{3} $ & $-4(k+1)^2(4k+1)$ & $-4(k+1)$ &
         $(D_{2k+2}, 2)$ \\
        \hline
    \end{tabular}
    \caption{Central charges of Higgsless Lagrangian SCFTs. Here $c=-12c_{4d}$ and $\widehat c^{\text{eff}}=48(c_{4d}-a_{4d})$. The last column lists the proposed Lie-algebra data for the Schur indices,  {and, for the unshaded entries, the corresponding VOAs.}
    }
    \label{tabSCFT}
\end{table}

 For the orthosymplectic quiver in the shape of $D_K$, which corresponds to $\wh\cD_k$ with $K=2k+2$, the central charges can also be written as
\be
a_{4d}=\frac{K(4K^2-6K+1)}{24}, \quad c_{4d}=\frac{K^2(2K-3)}{12}, \quad c=-K^2(2K-3), \quad \widehat c^{\text{eff}}=-2K.
\ee

 For later convenience, we will divide these theories into two classes:
 \beqn
 \text{ the uniform class}:&& \cY, \cE_7, \cE_8, \wh\cD_k \label{ufmcls},
 \\
 \text{ the non-uniform class}:&& \cX, \cZ. \label{nonufmcls}
  \eeqn

\subsection{Superconformal index  {for Lagrangian theories} }

For a 4d $\mathcal{N}=2$ SCFT, the superconformal index is defined as
\footnote{The fugacity  $p$ will be taken to zero in the study of HL, Schur and Macdonald indices, and should not be confused with the $p$ used to label the VOAs  later on. Also, $r$ here is the $U(1)_r$ charge and should not be confused with the rank of  the gauge group. }
\be\label{eq:full-index}
\mathcal{I}(p,q,t)
= \operatorname{Tr}(-1)^F\,
  p^{j_2 - j_1 - r}\, q^{j_2 + j_1 - r}\, t^{R + r},
\ee
where $j_1,j_2$ are Lorentz spins, $R,r$ are the $SU(2)_R$ Cartan eigenvalue and $U(1)_r$ charge, respectively,  and $F\equiv 2(j_1+j_2)\pmod 2$ is the fermion number. The trace above is taken over states satisfying $\Delta-2j_2-2R+r=0$.  See \cite{Gadde:2020yah} for a review of the superconformal index. 

We focus on the following limits
\beqn
\text{Macdonald } (p\to 0):\qquad
\mathcal{I}^M(q,t)
&=& \operatorname{Tr}_{\mathrm{Mac}}(-1)^F\, q^{2j_1}\, t^{R+r},
  \\
\text{Schur } (t=q,\; p\text{ drops out}):\qquad
\mathcal{I}^S(q)
&=& \operatorname{Tr}_{\mathrm{Schur}}(-1)^F\, q^{\Delta - R}, \\
\text{Hall--Littlewood } (p\to 0,\; q\to 0):\qquad
\mathcal{I}^{\mathrm{HL}}(t)
&=& \operatorname{Tr}_{\mathrm{HL}}(-1)^F\, t^{R+r}.
\eeqn
For the Macdonald index it is also convenient to use $q$ and $T=t/q$ as fugacities. The Schur index can be obtained from the Macdonald index by setting $t=q$,  {while the HL index} can be obtained from the Macdonald index by taking $q\to 0$ at fixed $t$.

For a Lagrangian $\mathcal{N}=2$ theory with gauge group $G$ (rank $r $, Weyl group $W $, root system $\Delta $) and half-hypermultiplets in a pseudo-real representation $\mathcal{R}$ of $G$, the index is given by the contour integral~
\footnote{For full hypermultiplets, we just need to include both $\cR$ and its conjugate $\bar \cR$.  }~\footnote{Here the plethystic exponential of a multivariable function $f(x_1,\dots,x_k)$ is given by
\be\label{eq:PE-def}
\operatorname{PE}\bigl[f(x_1,\dots,x_k)\bigr]
:= \exp\!\left(\sum_{n=1}^{\infty}\frac{1}{n}\,f(x_1^n,\dots,x_k^n)\right).
\ee}
\be\label{eq:gauge-PE}
\mathcal{I}(p,q,t)
= \oint_G [d\bm x]_G\,
  \operatorname{PE}\!\Bigl[
    f_V(p,q,t)\,\chi_{\mathrm{adj}}(\bm x)
    + f_{\frac{1}{2}H}(p,q,t)\,\chi_{\mathcal{R}}(\bm x)
  \Bigr],
\ee
where $\bm x=(x_1,\dots,x_{r })$  {parametrizes} the maximal torus $\mathbb{T}^{r } = \{|x_i|=1\}$, $\bm x^w := \prod_{i=1}^{r } x_i^{w_i}$ for any weight $w$, $\chi_{\mathrm{adj}}(\bm x) = r  + \sum_{\alpha\in\Delta } \bm x^\alpha$, $\chi_{\mathcal{R}}(\bm x) = \sum_{w\in\mathcal{R}} \bm x^w$, and $[d\bm x]_G$ is the Haar measure
\be\label{eq:Haar}
[d\bm x]_G
= \frac{1}{|W |}
  \left(\prod_{i=1}^{r }\frac{dx_i}{2\pi i x_i}\right)
  \prod_{\alpha\in\Delta } (1 - \bm x^\alpha).
\ee

The same formula \eqref{eq:gauge-PE} holds in all three limits upon substituting the corresponding single-letter indices $f_V$ and $f_{\frac{1}{2}H}$:

\begin{table}[H]\centering
\tablepadding{5pt}
\begin{tabular}{|J|J|V|V|}
\hline
Index & Fugacities & Vector $f_V$ & Half-hyper $f_{\frac{1}{2}H}$ \\
\hline
Full & $ p,q,t $ &
$\displaystyle \frac{-p - q - t + pq/t + 2pq}{(1-p)(1-q)}$ &
$\displaystyle \frac{t^{1/2} - pq\,t^{-1/2}}{(1-p)(1-q)}$ \\ \hline
Macdonald & $ q,t $ \;($p\to 0$) &
$\displaystyle \frac{-q - t}{1-q}$ &
$\displaystyle \frac{t^{1/2}}{1-q}$ \\ \hline
Schur & $q$ \;($t=q$) &
$\displaystyle \frac{-2q}{1-q}$ &
$\displaystyle \frac{q^{1/2}}{1-q}$ \\ \hline
Hall--Littlewood & $t$ \;($p,q\to 0$) &
$-t$ &
$t^{1/2}$ \\
\hline
\end{tabular}
\caption{{Single-letter indices in the different limits.} \label{sleindx}}
\end{table}
 \subsection{HL index}
 For a Lagrangian theory, the superconformal index is given by the gauge integral \eqref{eq:gauge-PE}, which is in principle straightforward to write down but can be difficult to evaluate. We begin with  {the simplest case, the Hall--Littlewood (HL) limit,} and discuss the Schur and Macdonald indices in later sections.

 {By evaluating} the gauge integral explicitly, we obtain the following results for the HL indices:
\beqn
\mathcal{I}_{\cX}^{\mathrm{HL}} &=& 1 - t^2 + t^3, \label{HLxind} \\
\mathcal{I}_{\cY}^{\mathrm{HL}} &=& 1 + 2 t^3, \label{HLyind} \\
\cI_\cZ^{\text{HL}}&=& 1+2t^5, \label{HLzind} \\
\cI_{\cE_7}^{\text{HL}}&=& 1-7t^{15}+7t^{19}-t^{28}, \label{HLe7ind} \\
\cI_{\cE_8}^{\text{HL}}&=& 1+14t^{31}+t^{50}, \label{HLe8ind}
\eeqn
and
\be
\cI_{\wh\cD_k}^{\text{HL}}= \sum_{j=0}^{k+1} \binom{k+1}{j} t^{2(k+1)j - \binom{j}{2}} + (-2)^{k+1} t^{(k+1)^2}. \label{HLDkind}
\ee

 The HL indices of the three sporadic theories $\cX,\cY,\cZ$ were given in \cite{Chen:2026vyz}. We reproduced those results and computed the HL indices of the remaining theories.
 For $\cE_7$ and $\cE_8$, the above formulae have been checked  {through orders $t^{120}$ and $t^{70}$}, respectively. For $\wh\cD_k$ with $1\le k\le10$, the proposed polynomial formulae have been verified up to order $t^{50}$.

 {A common obvious  feature of the HL indices above} is that they are all finite polynomials in $t$, assuming that they are exact.  {The finiteness of the HL indices is consistent with the triviality of the Higgs branches.} Recall that the HL index counts multiplets $\wh\cB, \cD$ and the identity operator in the notation of \cite{Dolan:2002zh}.
 The Higgs branch operators $\wh\cB$ can never give a finite polynomial, because they can  {acquire a vacuum expectation value}, and thus  {cannot} be nilpotent. On the other hand, $\bar \cD,\cD$ are nilpotent. Therefore, if the Higgs branch is trivial, then the HL index  {receives contributions only from $\cD$-type multiplets, leading to a finite polynomial}.\footnote{Rigorously speaking, this requires that the HL ring  has finitely many generators, which is expected to be true for finite SCFTs. }

\subsection{Basics of the SCFT/VOA correspondence}

 Every 4d $\cN=2$ SCFT can be associated with a vertex operator algebra or chiral algebra~\cite{Beem:2013sza}
 \be
 \bV: \text{4d $\cN=2$ SCFT} \to \text{ VOA}.
 \ee
 The SCFT/VOA correspondence captures the Schur sector of the SCFTs.

 Two important entries in the SCFT/VOA dictionary are
     \be
c_{2d}=-12c_{4d}, \qquad k_{2d}=-\frac12k_{4d},
 \ee
where $c$ and $k$ denote the central charge and the flavor level, respectively, in the indicated dimension.

 In particular, the SCFT/VOA correspondence implies that the Schur index
 of a 4d $\cN=2$ SCFT $\cT$ is identified with the vacuum (super)character of the associated VOA~\cite{Beem:2013sza}
 \be
  \cI^S_\cT(q)=\chi_{\bV[\cT]}.
 \ee
 Here $\chi_{\bV[\cT]}=\operatorname{STr}_{\mathbb V[\mathcal T]}q^{L_0}$ denotes the normalized (super)character, which starts with 1 for the vacuum. We will also use $\widehat\chi=q^{-c/24}\chi$ to denote the full character, which enjoys nice properties under modular transformations.

 Another important relation, conjectured in \cite{Beem:2017ooy}, is that the Higgs branch of the SCFT is given by the associated variety of the VOA
 \be
 \text{HB}[\cT]=X_{\bV[\cT]}=\text{Specm } R_{\bV[\cT]},
 \ee
 where $R_\cV\equiv \cV/ C_2(\cV)$ denotes  {Zhu's $C_2$ algebra of the VOA} $\cV$ \cite{Zhu1996}.

 Assuming the conjectural identification above, a trivial Higgs branch thus implies that the associated variety is just a point, and  {Zhu's} $C_2$ algebra of the associated VOA is finite dimensional.  {In this case}, the VOA is called lisse or $C_2$-cofinite or strongly finite.~\footnote{{Strictly speaking, the term \emph{strongly finite}} also requires simplicity, CFT type and self-contragredience, which we always assume. }
  {Strongly rational VOAs, often called rational VOAs in the physics literature, form an important class of lisse VOAs.}
  {However, our main interest in this paper is in} strongly finite but non-rational VOAs.

\section{Higher-rank doublet algebra}\label{doubletalgs}
 In this section, we introduce  {a large family} of vertex (super)algebras,  {denoted by} $\cA(\fkg,p)$, which can be regarded as the higher-rank generalizations of the doublet algebra $\cA(p)$. We will first describe their construction using screening charges,  and then discuss their (super)characters and high-temperature asymptotics.

\subsection{Construction and  {free-field realization}}
We consider a family of VOAs $ \cA(\fkg,p)$, which is labelled by    a simply-laced simple Lie algebra $\fkg$  \cite{sugimoto2021feigintipuninconjecture,Sugimoto_2022}~\footnote{For simplicity, here we only consider the case in which  $\fkg$ is simply-laced. The construction also extends to non-simply laced Lie algebras.} and an integer $p\geq 2$ \footnote{If $p=1$,  {  the background charge vanishes in} \eqref{cqcahrges}, leading to less interesting VOAs.}   subject to further  locality condition \eqref{pconditions}.  

Some important properties  {of Lie algebras relevant} to this paper are reviewed in Appendix~\ref{Liealgs}.
 We write $\alpha_i$ for the simple roots with normalization $(\alpha_i,\alpha_i)=2$, $\rho$ for the Weyl vector, $\Delta$ for the root system,  $\Delta_+$ for the positive roots, $Q$ for the root lattice, and $P$ for the weight lattice. The rank of $\fkg$ is $r=\text{rank }\fkg$.

Consider a set of free bosons obeying the following OPEs:
\be
\phi_i(z)\phi_j(w)\sim\delta_{ij}\log(z-w),\qquad i,j=1,\ldots,\operatorname{rank}\fkg.
\ee
We then add the following    background charge
\be \label{cqcahrges}
  \cQ = \Big( \sqrt{p} - \frac{1}{\sqrt{p}}\Big) \rho.
\ee
The stress tensor is
\be\label{Tstrs}
T= \sum_i\Big[ \frac12 {:}(\p\phi_i)^2{:}+\cQ_i\p^2 \phi_i \Big].
\ee

For each simple root \(\alpha_i\in \Delta\), we define the screening current and charge
\be\label{JScrens}
J_i = e^{-\alpha_i \cdot \phi/\sqrt{p}}, \qquad
S_i = \operatorname{Res} e^{-\alpha_i \cdot \phi/\sqrt{p}}. %, \qquad
%Q_i = \operatorname{Res} e^{\sqrt{p}\,\alpha_i\cdot \phi}.
\ee
The screening currents have conformal weight one, which can be checked using the following formula
\be\label{hmueqs}
h( e^{\mu\cdot\phi})=\frac12(\mu,\mu)- (\cQ,\mu).
\ee

 We then define the algebra as the joint kernel of these screening charges $S_i$ in the rescaled weight-lattice theory \cite{sugimoto2021feigintipuninconjecture,Sugimoto_2022}:

\be\label{Wgpdef}
\cA (\fkg,p)\equiv \scW_{\sqrt{p}P(\fkg)} = \bigcap_{i=1}^r \ker S_i \subset V_{\sqrt{p}P(\fkg)}.
\ee

The resulting VOA is the weight-lattice extension of the higher-rank triplet \(W\)-algebra, $\scW_{\sqrt{p}\,Q(\fkg)}$, also known as the Feigin--Tipunin algebra \cite{Feigin:2010FT}. We refer to such VOAs as higher-rank doublet algebras and denote them by \(\cA(\fkg,p)\).\footnote{The terminology and notation follow from the fact that \(\cA(\fkg,p)\) generalizes the doublet algebra \(\cA(p)\), which corresponds to the special case \(\fkg=A_1=\fks\fkl_2\). This parallels the terminology ``higher-rank triplet algebra'' \(\cW(\fkg,p)\), which generalizes the standard triplet algebra \(\cW(p)\) corresponding to \(\fkg=\fks\fkl_2\). In terms of notation in \cite{sugimoto2021feigintipuninconjecture,Sugimoto_2022}, they  correspond to \(\cA(\fkg,p)=\scW_{\sqrt{p}\,P(\fkg)}\) and \( \cW(\fkg,p)=\scW_{\sqrt{p}\,Q(\fkg)}\).}

The central charge can be computed from the OPE  {of the stress tensor} \eqref{Tstrs} and is given by
\beqn\label{cWpg}
c_{\cA(\fkg,p)} = r - 12 \Big( \sqrt{p} - \frac{1}{\sqrt{p}}\Big)^2 (\rho,\rho)
&=&
 \text{rank } \fkg - h_{ \fkg} \dim \mathfrak{g} \left( p + \frac{1}{p} - 2 \right)
\\&=&
r \left[ 1 - \frac{h_{ \fkg}(h_{ \fkg}+1)(p-1)^2}{p} \right]
 ,
\eeqn
where we used $ 12(\rho,\rho) = h _\fkg \dim \mathfrak{g} , \dim\mathfrak g=r(h_{\mathfrak g}+1)$ with   $h_\fkg$   the Coxeter number.

 For the full weight-lattice extension to be local in the vertex superalgebra sense, we require
\be\label{pconditions}
 p\in p_\fkg^{\min}\bZ_{>0},
\ee
 where $p_\fkg^{\min}$  {is} the least positive multiplier making the lattice integral, explicitly given by:
\begin{table}[H]
    \centering
    \tablepadding{5pt}
    \begin{tabular}{|V|V|V|V|V|V|}
        \hline
        \(\mathfrak{g}\) & \(A_r\) & \(D_r\) & \(E_6\) & \(E_7\) & \(E_8\) \\
        \hline
        \(p_\fkg^{\min}\) & \(r + 1\) & \(\nu_r = \frac{4}{\gcd(2,r)} =
\begin{cases}
2 & r \text{ even}, \\
4 & r \text{ odd}.
\end{cases}\) & \(3\) & \(2\) & \(1\) \\
        \hline
    \end{tabular}
\end{table}

 Equation~\eqref{pconditions} essentially comes from the locality condition of the full rescaled weight lattice.
 {Note that the VOA} $ \cA(\fkg,p)$ is a sub-VOA of the lattice VOA $V_L$ with
$
L=\sqrt{p}\,P(\mathfrak g)
$,
 so a sufficient condition for  {the existence of} $ \cA(\fkg,p)$  {is that the lattice VOA $V_L$ be well defined.}

 For a bosonic lattice vertex algebra, $L$ must be even, i.e.
\be
(\ell,\ell')\in\mathbb Z,
\qquad
(\ell,\ell)\in2\mathbb Z,\qquad
\quad\forall\ell,\ell'\in L.
\label{lattcd}
\ee
These conditions ensure integral OPE powers and bosonic locality for $V_L$.
For a lattice super-VOA $V_L$, one can relax evenness in \eqref{lattcd} and only impose that $(\ell,\ell')\in\mathbb Z$ for all $ \ell,\ell'\in L$. Imposing such a condition $(\ell,\ell')\in\mathbb Z$ for $ \ell,\ell'\in L=\sqrt{p}\,P(\mathfrak g)$ in the rescaled weight lattice gives exactly the condition \eqref{pconditions}.
If $p$ does not satisfy \eqref{pconditions}, this full extension is not an ordinary local vertex superalgebra, although one may seek  {other generalizations}.

Actually, \eqref{pconditions} also ensures the following two conditions:
\begin{itemize}
\item\(h_{p,\lambda}\equiv
\frac{p}{2}(\lambda,\lambda)
+(p-1)(\rho,\lambda) \in\frac12\mathbb Z\) for all \(\lambda\in P\),
\item \(p(\lambda,\mu)\in\mathbb Z\) for all \(\lambda,\mu\in P\) .
%\item {There exists a multiplicative parity on $P$ with value $(-1)^{p(\lambda,\lambda)}$ on $L_\lambda$ }
\end{itemize}
 {Indeed, $pC^{-1}$ has integral entries for the Cartan matrix $C$ precisely under \eqref{pconditions}, and $2\rho\in Q$ gives $2(\rho,\lambda)\in\mathbb Z$.}

 For a dominant integral weight $\lambda$, the field $O_\lambda=e^{-\sqrt p\lambda\cdot\phi}$ lies in the kernel of every $S_i$. To see this, consider its OPE with the screening current $J_i(z)$ \eqref{JScrens}:
 \be
 J_i(z)O_\lambda(w)
\sim
(z-w)^{(\alpha_i,\lambda)}
\left[e^{-(\sqrt{ p}\,\lambda+\alpha_i/\sqrt{ p})\cdot\phi(w)}
+O(z-w)\right],
\ee
where we have ignored  {the constant} cocycle factor.
Because \(\lambda\) is dominant integral, \((\alpha_i,\lambda)\ge 0\) is a nonnegative integer. The expansion therefore has only nonnegative powers of \(z-w\). Even when \((\alpha_i,\lambda)=0\), the leading term is just  {a normally ordered product}, rather than a pole.  {Thus} \(S_i\) annihilates $O_\lambda$ for every \(i\),  {and $O_\lambda$ lies in the common kernel}.

Using \eqref{hmueqs}, we have
\be
h(O_\lambda)= h(e^{-\sqrt p\lambda\cdot\phi})=
\frac{p}{2}(\lambda,\lambda)
+(p-1)(\rho,\lambda),
\ee
and its fermion parity is \cite[Sec.~2.3.2]{sugimoto2026liealgebraicpatternlogarithmic}
 \be\label{fparity}
 (-1)^F O_\lambda=(-1)^{p(\lambda,\lambda)}O_\lambda.
\ee

  Finally,  {we would also like} to mention another condition on $p$. It is proved in \cite[Corollary 3.7]{Sugimoto_2022}
that $ \cA(\fkg,p)$ is simple if
\be\label{simpconds}
p\ge h_{\fkg}-1.
\ee
  {This condition is sufficient but may not be necessary.}
 This sufficient condition does not establish simplicity for $\fkg=D_{2k+2},E_7,E_8$ and $p=2$, which are relevant to our SCFTs below. We leave the question of  {a necessary and sufficient condition to future work}.

\subsection{Character formula}

In this section, we present a formula for the character of the VOA \cite{sugimoto2026liealgebraicpatternlogarithmic}.
The   character formula follows from the Weyl-type character formula in \cite{sugimoto2021feigintipuninconjecture}, together with the weight-lattice extension in \cite{Sugimoto_2022}. %  

Let us start by introducing  
\be\label{Fgpch}
 \scF^{(\fkg,p)}(q ; X) = \frac{1}{(q; q)^r_\infty} \sum_{\lambda \in P_+(\mathfrak{g})} \chi_\lambda(X) q^{ h_{ p ,\lambda}} \prod_{\alpha \in \Delta_+(\fkg) } \left( 1 - q^{(\lambda + \rho, \alpha)} \right).
\ee

This corresponds to the trace over all states  {in the VOA with a specified insertion}
\footnote{Rigorously speaking, the interpretation of \eqref{Fgpch} and \eqref{eq:ade-super-series}  {as (super)characters is conditional. The proof applies when} \eqref{simpconds} holds. Nevertheless, in our application, we have also verified the relevant supercharacter formulae by enumerating operators in the VOA explicitly, up to a certain weight: more precisely,  for  $\cA(E_7,2),  \cA(D_4,2),\cA(D_6,2)$, we   have also reproduced their characters     up to order $q^{20}$, and for $ \cA(E_8,2)$ up to $q^{25}$.  Therefore, we conjecture that the same character formula still holds  for $p<h_\fkg-1$.  }
\be
 \scF^{(\fkg,p)} (q ; X) =\Tr \hat X q^{L_0} .
\ee
 Taking the trivial insertion $\hat X$ corresponding to $X=1$ gives the ordinary character.
\footnote{The variable $X$ records the group action on the multiplicity spaces $V_\lambda$, and has nothing to do with  {a flavor current}.   }

 We are more interested in the supercharacter, which assigns a minus sign to fermionic operators:
 \be
  \scF^{(\fkg,p)}(q;X_F) =\text{STr } q^{L_0} =\Tr (-1)^F q^{L_0} .
\ee

We use $\chi_{\cA(\fkg,p)}$ to denote the supercharacter,  {which admits a uniform closed-form expression} \cite{sugimoto2026liealgebraicpatternlogarithmic}:
\be
\chi_{\cA(\fkg,p)}(q) = \frac{1}{(q; q)^r_\infty} \sum_{\lambda \in P_+(\mathfrak{g})} d_{ p ,\lambda} q^{ h_{ p ,\lambda}} \prod_{\alpha \in \Delta_+(\fkg) } \left( 1 - q^{(\lambda + \rho, \alpha)} \right),
\label{eq:ade-super-series}
\ee
where
\be
h_{ p ,\lambda}=\frac{ p }{2}(\lambda, \lambda) + ( p - 1)(\rho, \lambda)
\ee
and
\be
d_{ p ,\lambda} =
\epsilon_p(\lambda) \dim V_\lambda , \qquad \epsilon_p(\lambda) =(-1)^{ (\lambda, \lambda) p }, \qquad
\dim V_\lambda=\prod_{\alpha \in \Delta_+(\fkg) } \frac{(\lambda+\rho,\alpha)}{(\rho,\alpha)}.
\ee
Note that for $\alpha \in Q$, we have $p((\lambda+\alpha)^2-\lambda^2)\in 2\bZ$,  and thus $\epsilon_p(\lambda)=\epsilon_p(\lambda+\alpha)$.

 We can also obtain the supercharacter from \eqref{Fgpch} by choosing a specific insertion. For the cases $(\fkg,p)=(A_2,3),(D_{2k+2},2),(E_7,2),(E_8,2)$ relevant below, we take $X_F=e^{2\pi i(p-1)\rho}$ and obtain
\begingroup\medmuskip=3mu\thickmuskip=4mu\relax\be\label{chiWgp}
\chi_{\cA(\fkg,p)}(q) = \scF^{(\fkg,p)}(q ; e^{2\pi i ( p -1) \rho}) = \frac{1}{(q; q)^r_\infty} \sum_{\lambda \in P_+(\mathfrak{g})} \chi_\lambda(e^{2\pi i ( p -1) \rho}) q^{ h_{ p ,\lambda}} \prod_{\alpha \in \Delta_+(\fkg) } \left( 1 - q^{(\lambda + \rho, \alpha)} \right).
\ee\endgroup

This follows from the fermion parity \eqref{fparity}, which can be alternatively written as
\footnote{Note that we have the formula:
$\chi_\lambda(e^{2\pi i n\rho}) = e^{2\pi i n(\lambda,\rho)} \dim V_\lambda = (-1)^{2n(\lambda,\rho)} \dim V_\lambda $ for $n\in\mathbb Z$.}
\be
 (-1)^{p(\lambda,\lambda)}=e^{2\pi i(p-1)(\rho,\lambda)}, \qquad
d_{ p ,\lambda} =\chi_\lambda (e^{2\pi i ( p -1) \rho}),
\ee
 which is valid for $(\fkg,p)=(A_2,3),(D_{2k+2},2),(E_7,2),(E_8,2)$. Other cases may require a different insertion~\footnote{In general, the fermion parity insertion is $X_F %=\exp\Big( \pi i\sum_{\{i:\,p(\omega_i,\omega_i)\ {\rm odd}\}}\alpha_i \Big)
 =\exp\Big( \pi i\sum_{i=1}^r p(\omega_i,\omega_i) \alpha_i
 \Big)$.} \cite[Sec.~2.3.3]{sugimoto2026liealgebraicpatternlogarithmic}.

In this paper,  {to compare with the index of the 4d theory}, we mainly focus on the supercharacters where fermionic states contribute with a minus sign. For simplicity, and by abuse of terminology, we sometimes abbreviate \emph{supercharacter} to \emph{character}.

\subsection{{High-temperature limit of the character}}

Now we would like to study  {the high-temperature limit, or Cardy limit,} of the supercharacter of $\cA(\fkg,p)$. We provide the detailed analysis in Appendix~\ref{CardyChar}, and only present the final result here.
 {In the high-temperature limit} $\beta\to 0^+$ or equivalently $q\to 1^-$, the supercharacter takes the following asymptotic form
 \be
\chi_{\cA(\fkg,p)} (e^{-\bt})
\sim C_{\mathfrak g,p}
\bt^{-M}
\exp\!\left[\frac{\pi^2}{6\beta}
\ceff \right],
\ee
 {where the relevant quantities are given by}
\be\label{CMeff}
\ceff=r-\frac{12\|\mu\|^2}{p},
\quad
M=|\{\al>0|(\al,\mu)=1\}|,
\quad
C_{\mathfrak g,p}
=\frac{\sqrt{| P/Q|}}{p^{\frac12\dim\mathfrak g }}\,
\frac{[4\pi\sin(\pi/p)]^M}
{\prod_{\alpha>0:\,(\alpha,\mu)=1}(\rho,\alpha)} .
\ee
Here $\mu\in P$ is  {a characteristic vector for fermion parity that satisfies}
\be
\epsilon_p(\lambda) =(-1)^{ (\lambda, \lambda) p }=e^{2\pi i(\mu,\lambda)}, \qquad \forall \lambda \in P (\fkg).
\ee

 We choose $\mu$ to be the unique dominant weight of minimal norm in the specified coset of $P/Q$. It is either zero or a minuscule weight.
 
  {The explicit values of the quantities in} \eqref{CMeff} for different $(\fkg,p)$ are given in Table~\ref{ADEasym}.

   \begin{table}[htbp]
\centering
\tablepadding{6pt}
\setlength{\tabcolsep}{2.4pt}
\begin{tabular}{|V|V|V|V|V|}
\hline
$\mathfrak{g}$ & $p$ & $\ceff$ & $M$ & $C_{\mathfrak{g},p}$ \\
\hline
$A_{n-1}$ & $\gcd(n,2)\,n\mathbb{Z}$ & $n-1$ & $0$ &
$\displaystyle \frac{\sqrt{n}}{p^{(n^2-1)/2}}$ \\
$D_r$ & $\displaystyle \frac{8\mathbb{Z}}{\gcd(r,4)}$ & $r$ & $0$ &
$\displaystyle \frac{2}{p^{r(2r-1)/2}}$ \\
$E_6$ & $3\mathbb{Z}$ & $6$ & $0$ &
$\displaystyle \frac{\sqrt{3}}{p^{39}}$ \\
$E_7$ & $4\mathbb{Z}$ & $7$ & $0$ &
$\displaystyle \frac{\sqrt{2}}{p^{133/2}}$ \\
$E_8$ & $\mathbb{Z}$ & $8$ & $0$ &
$\displaystyle \frac{1}{p^{124}}$ \\
\hline
$A_{n-1}$ ($2\mid n$) & $n(2\mathbb{Z}+1)$ &
$\displaystyle n-1-\frac{3n}{p}$ & $\displaystyle \frac{n^2}{4}$ &
$\displaystyle \frac{\sqrt{n}}{p^{(n^2-1)/2}}\,\frac{G(\frac{n}{2}+1)^2}{G(n+1)}\,[4\pi\sin(\pi/p)]^{n^2/4}$ \\
$D_r$ ($4\nmid r$) & $\displaystyle \frac{4(2\mathbb{Z}+1)}{\gcd(r,4)}$ &
$\displaystyle r-\frac{12}{p}$ & $2r-2$ &
$\displaystyle \frac{2}{p^{r(2r-1)/2}}\,\frac{[4\pi\sin(\pi/p)]^{2r-2}}{(r-1)(2r-3)!}$ \\
$E_7$ & $2(2\mathbb{Z}+1)$ &
$\displaystyle 7-\frac{18}{p}$ & $27$ &
$\displaystyle \frac{\sqrt{2}}{p^{133/2}}\,\frac{8\,[4\pi\sin(\pi/p)]^{27}}{3\cdot 13!\,17!}$ \\
\hline
\end{tabular}%
\caption{Effective central charge $\ceff$, power $M$, and asymptotic prefactor $C_{\mathfrak{g},p}$ for simply-laced $\mathfrak{g}$ and $p\in\mathbb{Z}_{>1}$. The upper and lower blocks, separated by a horizontal rule, correspond to the trivial and non-trivial $\mu$, respectively. Here $G(m)=\prod_{j=1}^{m-2} j!$ is the Barnes $G$-function.}
\label{ADEasym}
\end{table}

\newpage
\section{Associated VOAs of Higgsless Lagrangian SCFTs} \label{AssociatedVOA}
In this section, we will propose the associated VOAs for all the Higgsless Lagrangian SCFTs, generalizing the original proposal for $\cX,\cY$ in \cite{Chen:2026vyz}.
They actually fall into two classes, the uniform class  consisting of $\cY, \cE_7,\cE_8, \wh\cD_k$ and the non-uniform class consisting of $\cX,\cZ$.
We discuss each proposal   one by one. We will justify our proposals by matching  {the central charges and comparing the SCFT Schur index with the VOA character}. We will also provide further support by  {matching the high-temperature asymptotics}.

For later convenience, we introduce the notation
  \be
 f_n(q) = (q^n;q^n)_\infty =\prod_{j=1}^\infty (1-q^{nj}), \qquad
 \eta(n\tau)=q^{n/24}f_n(q) ,\quad q=e^{2\pi i\tau},\quad \operatorname{Im}\tau>0,
  \ee
  and the  {weight-four} {Eisenstein} series is

\be
 E_4(q)=\frac{f_1^{16}}{f_2^8}+256q\frac{f_2^{16}}{f_1^8}=1+240q+2160q^2+\cdots.
\ee

\subsection{\texorpdfstring{$\cY$}{Y}}
Let us start with $\cY$, whose VOA  {was} bootstrapped in \cite{Chen:2026vyz}.
From the Lagrangian description, the Schur index can be computed  \be %\label{SchuY}
 \cI_{\cY}(q) = \frac{f_3^3/f_1^3 - f_1^6}{9q} = 1 + q^2 + 8q^3 + 9q^4 + 16q^5 + 26q^6 + 54q^7 + 99q^8 + 150q^9 + \cdots,
  \label{SchurY}
  \ee
where we also provide   a closed-form expression. 

  Our proposal is that the associated VOA actually admits another equivalent description in terms of the higher-rank doublet algebra:
  \be\label{bVYs}
  \bV[\cY]\cong \cA (A_2,3).
  \ee
 Indeed, it is easy to compute that $c_{\cA(A_2,3)}=-30$ using \eqref{cWpg}, which agrees with Table~\ref{tabSCFT}.
  Moreover, we can compute the supercharacter of $ \cA(A_2,3)$ using \eqref{chiWgp}. We find that it agrees with the Schur index \eqref{SchurY}:
 \be
\chi_{\cA (A_2,3)}=\cI_{\cY}.
 \ee
This equality has been checked up to order $q^{100}$. This provides  {strong support} for the proposal \eqref{bVYs}.

\subsection{\texorpdfstring{$\cE_7,\cE_8$}{E7, E8}}
Now we turn to the exceptional theories $\cE_7,\cE_8$.
 Our proposal for  {the associated VOAs is} that
  \be
  \bV[\cE_7]\cong {\cA(E_7,2)},\qquad
    \bV[\cE_8]\cong {\cA(E_8,2)}.
  \ee
  Again, we can  {compute the central charges} using \eqref{cWpg} and get $c_{\cA(E_7,2) }=-1190,c_{\cA(E_8,2) }= -3712$, in  agreement    with the 4d predictions in Table~\ref{tabSCFT}.

We can then compute the characters using \eqref{chiWgp}. In the $E_8$ case, \eqref{chiWgp} reduces to
\be
\chi_{\cA(E_8,2)}
 =\frac{q^{-155}}{f_1(q)^8}\sum_{\nu\in Q(E_8)}\left(\prod_{\alpha>0}\frac{(\nu,\alpha)}{(\rho,\alpha)}\right)q^{\|\nu-\rho/2\|^2}.
\ee

 In the $E_7$ case, \eqref{chiWgp} can be written explicitly as follows
\beqn
\chi_{\cA(E_7,2)}
&=& \frac{1}{C f_1(q)^7}
\sum_{t,n_1,\ldots,n_6\in\mathbb Z}
(-1)^t\,
q^{\,\sum_{i=1}^7n_i(n_i+R_i)-t(t+19)/2}\nonumber \\
&& \qquad \times
\prod_{1\le i<j\le8}(z_i-z_j)
\prod_{2\le i<j<\ell\le8}
\bigl(z_1+z_i+z_j+z_\ell-19-t\bigr),
\eeqn
where \(C=1!\,5!\,7!\,9!\,11!\,13!\,17!\) and
\be
n_7=2t-\sum_{i=1}^6n_i,\qquad n_8=0,\qquad
R=(17,6,5,4,3,2,1,0),\qquad z_i=R_i+n_i.
\ee
 More explicitly, their perturbative expansions read:
 \footnote{Although the condition \eqref{simpconds} does not hold, we have also verified the character results directly by enumerating the states in the screening kernels. The same comment applies to all characters below. }
% \beqn
%
%\chi_{\cA(E_7,2)}(q)&=& 1+q^2+q^3+2q^4+2q^5+5q^6+5q^7+10q^8+12q^9+20q^{10}\nonumber \\
%&& +25q^{11}+41q^{12}+51q^{13}+79q^{14}
%+ 47q^{15}+95q^{16}+O(q^{17}),
%\eeqn
% 
 \beqn\label{chiE7}
\chi_{\mathcal A(E_7,2)}(q)
&= &1+q^2+q^3+2q^4+2q^5+5q^6+5q^7 +10q^8+12q^9+20q^{10}+25q^{11}+41q^{12} \nonumber\\
&&+51q^{13}+79q^{14}+47q^{15}+95q^{16} +86q^{17}+119q^{18}+229q^{19}+217q^{20}\nonumber\\
&&+241q^{21}+309q^{22}+405q^{23}+310q^{24} +568q^{25}+458q^{26}+687q^{27}\nonumber\\
&& {-338q^{28}}+54q^{29}+337q^{30} -638q^{31}-672q^{32}-210q^{33}+264q^{34}\nonumber\\
&&+1652q^{35}-1426q^{36}-3757q^{37} -5011q^{38}+590q^{39}-9954q^{40} +O(q^{41}),
\eeqn

and
\beqn
\chi_{\cA(E_8,2)}(q) &=& 1 + q^2 + q^3 + 2q^4 + 2q^5 + 4q^6 + 4q^7 + 8q^8 + 9q^9 + 14q^{10} \nonumber \\
&& \quad + 17q^{11} + 27q^{12} + 32q^{13} + 48q^{14} + 60q^{15} + 85q^{16} + 107q^{17} \nonumber \\
&& \quad + 150q^{18} + 188q^{19} + 259q^{20} + 328q^{21} + 440q^{22} + 560q^{23} \nonumber \\
&& \quad + 746q^{24} + 944q^{25} + 1243q^{26} + 1578q^{27} + 2055q^{28} + 2604q^{29} \nonumber \\
&& \quad + 3370q^{30} +  {4505}\,q^{31} +  {5722}\,q^{32} +  {7403}\,q^{33} + O(q^{34}).
\eeqn

Meanwhile, we can use the Lagrangian descriptions to compute the Schur indices explicitly.  {The comparisons} strongly suggest the following equalities:
\be
\cI_{\cE_7}=\chi_{\cA(E_7,2)},\qquad
\cI_{\cE_8}=\chi_{\cA(E_8,2)}.
\ee
These equalities have been verified up to order $q^{100}$ and $q^{40}$ for $\cE_7$ and $\cE_8$, respectively.

\subsection{\texorpdfstring{$\wh\cD_k$}{D-hat k}}
For the infinite sequence, we propose that
  \be
  \bV[\wh\cD_k]\cong {\cA(D_{2k+2},2)}.
  \ee
Indeed,
\be
c_{\cA(D_{2k+2},2)}= (2k+2)\left[ 1 - \frac{(4k+2)(4k+3) }{2} \right]=-4(k+1)^2(4k+1),
\ee
in agreement with the prediction  {from the 4d SCFT} in Table~\ref{tabSCFT}.

 Specializing \eqref{chiWgp} to this case gives
\beqn
\chi_{\cA(D_{2k+2},2)}
&=&\frac{1}{C_K f_1 ^K}
\sum_{\varepsilon=0}^1(-1)^{(k+1)\varepsilon}
\sum_{m_1,\ldots,m_K\in\mathbb Z}
q^{\,\sum_{i=1}^Km_i(m_i+\varepsilon-i +1)-\varepsilon k(k+1)}
 \\[-2pt]
& &\hspace{36mm}\times
\prod_{1\le i<j\le K}(m_j-m_i)(m_j+m_i+\varepsilon),
\eeqn
where $K=2k+2$ and
\be
C_K= \prod_{1\le i<j\le K}[(j-1)^2-(i-1)^2]
=2^{1-K}\prod_{j=1}^{K-1}(2j)! .
\ee
  For $k=1$, we also find the following   formula, which agrees with the Weyl sum through $q^{100}$
 \be
\chi_{\cA(D_4,2)}=
 \frac{1}{7680\,q^3} \left[15\left(\dfrac{f_2}{f_1}\right)^8-(14+E_4)f_1^8\right].
\ee

 More explicitly, these characters have the following perturbative expansions:
\begingroup\setlength{\arraycolsep}{2pt}\medmuskip=2mu\thickmuskip=3mu\relax
\beqn
\chi_{\cA(D_4,2)}&=& 1+q^2+q^3+28q^4+28q^5+57q^6+135q^7+218q^8+597q^9+O(q^{10}),\\
\chi_{\cA(D_6,2)}&=& 1+q^2+q^3+3q^4+3q^5+20q^6+21q^7+42q^8-5q^9+O(q^{10}),\\
\chi_{\cA(D_8,2)}&=& 1+q^2+q^3+3q^4+3q^5+7q^6+8q^7+33q^8+37q^9+O(q^{10}).
\eeqn\endgroup
 Comparing    the Schur index, which can be computed  {from the Lagrangian, with the characters} above suggests the following identity.
\be
\cI_{\wh\cD_k}=\chi_{\cA(D_{2k+2},2)}.
\ee
We have checked this equality up to $q^{100}$ for all $1\le k \le 10$.

\subsection{\texorpdfstring{$\cX$}{X}}
We now turn to $\mathcal X$, the simplest sporadic theory.

The Schur index is given by
\be
\cI_{\cX}(q) = \frac{f_5/f_1 - f_1^4}{5q}= 1 - q^2 + 2q^3 + 2q^4 + 4q^5 + q^6 + 2q^7 + 5q^8 + 4q^9 + \cdots
. \label{SchurX}
\ee

The associated VOA of $\cX$ was also bootstrapped in \cite{Chen:2026vyz}. In particular, the strong generators of the associated VOA are
 $
T, \Lambda_a, W_{ab}=W_{ba}
$ with $a,b=+,-$. They have conformal weights $h_T=2, h_\Lambda=2, h_W=3$. Note that $\Lambda_a$ are fermionic, while $T,W_{ab}$ are both bosonic.

 The OPEs involving $T$ are standard. The remaining singular OPEs are given below:
 \beqn
\Lambda_a(z)\Lambda_b(0) &\sim& \frac{-7\epsilon_{ab}}{z^4} + \frac{\epsilon_{ab}T}{z^2} + \frac{\frac{1}{2}\epsilon_{ab}T' + W_{ab}}{z}, \\[10pt]
W_{ab}(z)W_{cd}(0) &\sim& \epsilon_{(a(c}\epsilon_{b)d)} \left( \frac{-28}{z^6} + \frac{6T}{z^4} + \frac{3T'}{z^3} + \frac{\frac{3}{2}T'' - T^2}{z^2} + \frac{\frac{1}{2}T''' - TT'}{z} \right) \nonumber \\
&& \quad + \left( \frac{2\epsilon_{(a(c}W_{b)d)}}{z^3} + \frac{2\epsilon_{(a(c}W'_{b)d)}}{z^2} + \frac{\epsilon_{(a(c}W''_{b)d)} - 2\epsilon_{(a(c}TW_{b)d)}}{z} \right) \nonumber \\
&& \quad - \left( \frac{2\epsilon_{(a(c}\Lambda_{b)}\Lambda_{d)}}{z^2} + \frac{2\epsilon_{(a(c}\Lambda'_{b)}\Lambda_{d)}}{z} \right), \\[10pt]
W_{ab}(z)\Lambda_c(0) &\sim& \frac{4\epsilon_{(ac}\Lambda_{b)}}{z^3} + \frac{3\epsilon_{(ac}\Lambda'_{b)}}{z^2} + \frac{\frac{3}{2}\epsilon_{(ac}\Lambda''_{b)} - \epsilon_{(ac}T\Lambda_{b)}}{z},
\eeqn
where the  {antisymmetric tensor is normalized by} $\epsilon_{+-}=1$.
 {Parentheses symmetrize each indicated index pair with unit weight. For instance, $\epsilon_{(ac}\Lambda_{b)}=(\epsilon_{ac}\Lambda_b+\epsilon_{bc}\Lambda_a)/2$. Products at coincident points are normally ordered. All fields on the right-hand sides of the OPEs are evaluated at the origin.
 
In this case, we have not identified this VOA with a known higher-rank doublet algebra.  In Appendix~\ref{freeXVOA}, we   propose an unconventional free-field realization.

Interestingly,  we find that the character    also arises as a specialization of our higher-rank doublet character formula in \eqref{Fgpch}
    \be
 \cI_{\cX}(q) = \frac{f_5/f_1 - f_1^4}{5q}= \scF^{(A_4,\frac53)}(q;e^{4\pi i\rho/3}).
 \ee
This has been checked through $q^{200}$. We also  {prove this equality explicitly in Appendix~\ref{IndxEq}}.
 
 At $p=5/3$ the lattice $\sqrt p\,P(A_4)$ is not integral, so the earlier lattice construction does not give a well-defined local VOA $\cA(A_4,5/3)$. The identity proved here concerns $q$-series. Nevertheless, it would be interesting to understand whether  {this identity allows us} to make sense of the VOA $ \cA(A_4,\frac53)$    through a new realization.

\subsection{\texorpdfstring{$\cZ$}{Z}}
The final Higgsless theory is $\cZ$.
A high-order expansion of the gauge integral suggests the following closed form for the Schur index \footnote{Alternatively, one can also write
\be
\cI_{\cZ}(q) =
\frac{(f_3/f_1)^3}{58320\,q^6}
\left( 9A^4B - 8AB^2 + 40AB + 39B + 40A - 120 \right),
\ee
where $A=\frac{f_1^3+9qf_9^3}{f_3},
B=\frac{f_1^9}{f_3^3}$. The two expressions are related by $E_4=9A^4-8AB$.}
\beqn\label{SchuIZ}
\mathcal{I}_{\cZ}(q) &=& \frac{f_1^6(E_4 + 40A+ 39) + 40(A - 3)f_3^3/f_1^3}{58320q^6}
\\&=&
1+q^2+q^3+2q^4+9q^5+12q^6+17q^7+29q^8+50q^9+56q^{10}+\cdots, \qquad
\eeqn
where
\be
A(q) = \frac{f_1^3 + 9qf_9^3}{f_3}, \qquad
E_4(q)=\frac{f_1^{16}}{f_2^8}+256q\frac{f_2^{16}}{f_1^8}=1+240q+2160q^2+\cdots.
\ee

 The proposed closed form in \eqref{SchuIZ} also agrees with the following specialization of \eqref{Fgpch}.
    \be
 \cI_{\cZ}(q) = \scF^{(E_6,\frac32)}(q;e^{\pi i\rho}).
 \ee
This equality has been checked up to $q^{100}$. As before, the  {right-hand side does not define a local VOA because $p$ is fractional.} And the proposed equality is an identity of  $q$-series. 

 Below, we propose a free-field construction of the associated VOA using screening charges.
We start with three free bosons
\be
\phi_i(z)\phi_j(w)\sim\delta_{ij}\log(z-w),\qquad i,j\in \{1,2,3\},
\ee
and the lattice
\be
L=\{(m,n,m+n+3l)\mid m,n,l\in\bZ\} \cong A_2\oplus\sqrt3\mathbb Z,
\ee
which is
generated by  the following vectors \footnote{Alternatively, one can  {choose the basis} $
v_1=(1,0,1), v_2=(0,-1,-1), v_3 =(-1,-1,1)$. The resulting Gram matrix is exactly $C_{A_2} \oplus (3)$, where $C_{A_2} $ is the Cartan matrix of $A_2$.
}
\be
U=(1,0,1),\quad
V=(0,1,1),\quad
W=(-1,-1,1).
\ee

The background charge is
\be
\cQ=\left(-\frac12,-\frac12,-\frac72\right),
\ee
and
\be
T=\frac12\sum_i:\p\phi_i \p\phi_i:
+\sum_i \cQ_i \p^2 \phi_i.
\ee

The three screenings are
\be
S_I=\operatorname{Res} e^{s_I\cdot\phi}(z),
\ee
where
\be
s_1=(1,0,0),\qquad
s_2=\frac13(-1,-1,1),\qquad
s_3=(0,1,0).
\ee
Note that each $s_I$ lies in the dual lattice $L^*$ and has  conformal weight $\frac12\|s_I\|^2-(\cQ,s_I)=1$. 

Therefore, we can define the  following algebra as the intersection of the three kernels 
 \be \label{Wstarsf}
\cW_{\star}\equiv\bigcap_{I=1}^3\ker S_I
\subset V_L,
\ee
 where $V_L$ is the lattice vertex superalgebra associated with $L$.

To make the VOA more explicit, we can try to find the strong generators. Up to weight 10, we  {find the following  strong generators listed}
in Table~\ref{tabstronggenerators}. \footnote{We conjecture that these form the complete list of strong generators of this VOA.}

\begin{table}[htbp]
    \centering
    \tablepadding{4pt}
    \begin{tabular}{|V|V|V|V|V|}
\hline
        Weight & Generators & Number & Parity & $G_2\times SU(2)$ representation \\
\hline
        2 & \(T\) & 1 & even & \((\mathbf{1}, \mathbf{1})\) \\
        5 & \(X_i\) & 7 & even & \((\mathbf{7}, \mathbf{1})\) \\
        6 & \(B\) & 1 & even & \((\mathbf{1}, \mathbf{1})\) \\
        7 & \(F_a\) & 2 & odd & \((\mathbf{1}, \mathbf{2})\) \\
        8 & \(C\) & 1 & even & \((\mathbf{1}, \mathbf{1})\) \\
        9 & \(Z_i\) & 7 & even & \((\mathbf{7}, \mathbf{1})\) \\
        10 & \(Y_{i,a}\) & 14 & odd & \((\mathbf{7}, \mathbf{2})\) \\
\hline
    \end{tabular}
    \caption{ {Strong generators through conformal weight ten.} Here $i,a$ are the fundamental indices of $G_2$ and  {$SU(2)$, respectively}. }
    \label{tabstronggenerators}
\end{table}

In the last column of Table~\ref{tabstronggenerators}, we list the corresponding $G_2\times SU(2)$ representations. This comes from the fact that the lattice $L$ can also be regarded as the direct sum of the rescaled  {weight lattices}
\footnote{To see this,  {consider the linear combinations} $
\alpha_1=(U-V)/\sqrt{3},
\alpha_2=(-2U+V)/\sqrt{3},
\alpha_3=-2W/\sqrt{6}.
$ {Computing the Cartan matrix shows} that $\alpha_1,\alpha_2$ are the short and long simple roots of $G_2$, and $\alpha_3 $ is the simple root of $A_1$.  }
\be\label{LG2A1}
L\cong \sqrt3\,P(G_2)\oplus\sqrt6\,P(A_1).
\ee
So  {each operator transforms in a specific representation} of $G_2\times SU(2)$, which acts  {as an automorphism group} of the VOA. We checked  {the OPEs and explicitly verified} this up to weight 10. We leave  {a complete analysis at all weights for future work}.
% 
%Our proposal is that
%\be
% \cW_\star\cong \bV[\cZ].
%\ee

From the OPE  {of the stress tensor} above, we find the central charge
\be
c=3-12\cQ^2=-150.
\ee
 This agrees with the prediction from the four-dimensional SCFT  in Table~\ref{tabSCFT}.

Using \eqref{Wstarsf}, we can  {determine} the surviving states in the kernel and enumerate  {the operators in the VOA according to their conformal weights} and fermion parity. This gives  {a way to compute} the supercharacter. Our computation suggests the following equality
\beqn
\chi_{\cW_{\star}}&=&\cI_{\cZ}
\\
&=&1+q^2+q^3+2q^4+9q^5+12q^6+17q^7+29q^8+50q^9+56q^{10}+113q^{11}+180q^{12}+264q^{13}
\nonumber \\
&& +406q^{14}+586q^{15}+892q^{16} 
 +1268q^{17}+1812q^{18} 
 +2610q^{19}+3764q^{20}+O(q^{21}).
 \nonumber
\eeqn
This equality has been checked up to $q^{20}$.   Given these agreements, we are motivated to propose that
\be
\bV[\cZ]\cong\cW_{\star}.
\ee

 \subsection{{High-temperature limit} }

 {To further support our proposal}, we want to   show that the Schur index and VOA character have the same  {asymptotic behavior in the high-temperature limit} $q=e^{-\beta}\to 1$.

In general, we expect that the Schur index has the following asymptotic behavior:
\be
 \cI^S(e^{-\beta})\sim C\,\beta^{-M}
 \exp\!\left(\frac{\pi^2}{6\beta}\ceff\right),
 \qquad \beta\to0^+ .
 \label{eq:target}
\ee
This is expected to be true up to exponentially or polynomially small corrections.  Our goal now is to determine $C$, $c^{\rm eff}$ and $M$ explicitly from the gauge group and matter representations of a Lagrangian SCFT.

Our analysis  {largely follows} \cite{ArabiArdehali:2023bpq}, and extends it to the leading prefactor $C$.
We start with the following formula for the Schur index, which is a rewriting of \cite[Eq.~(2.8)]{ArabiArdehali:2023bpq}

\be
 \cI(e^{-\beta})=
 \frac{A(h)}{|W|h^r}\int_{\mathbb T^r}
 e^{-\frac{2\pi}{h}[2(a_{4d}-c_{4d})+L(x)]}\,D_h(x)\,d^rx.
 %\qquad
%
 \label{eq:start}
\ee
 {The notation is} explained below. We set $h=\beta/(2\pi)$, so $q=e^{-2\pi h}$ and $\widetilde q=e^{-2\pi/h}$. We denote by $\Delta_+$ the positive roots and by $\cR_+$   the  set of weight representatives, one for each pair  $\{w,-w\}$,   in the matter representation.
 We use torus coordinates of period one, with total volume one.

The Rains function is
\be
 L(x)=\frac12\sum_{w\in\cR_+}\vartheta(w\cdot x)
       -\sum_{\alpha\in\Delta_+}\vartheta(\alpha\cdot x),
 \qquad \vartheta(u)=\{u\}(1-\{u\})=\vartheta(-u),
 \label{eq:rains}
\ee
where $\{u\}$ is the fractional part of $u$. The other two functions are
\be
 P_\pm(u;h)=\prod_{n\in\bZ}\left(1\pm e^{-2\pi|u-n|/h}\right),\qquad
 D_h(x)=\frac{\prod_{\alpha\in\Delta_+}P_-(\alpha\cdot x;h)^2}
              {\prod_{w\in\cR_+}P_+(w\cdot x;h)},
 \label{eq:products}
\ee
and
\be
A(h)=e^{\beta c_{4d}/2}\prod_{j\ge1}(1-\widetilde q^j)^{2r}.
\ee
In the limit $h\to 0$, we have $A(h)\to1$ and $0\le D_h(x)\le1$. We are only interested in the leading asymptotic contribution.
It is easy to see that the dominant contribution comes from
\be
L_{\min}=\min_x L(x), \qquad
\cM=\{x| L(x) =L_{\min}\}.
\ee
The locus $\cM$ may have several components with various dimensions. We focus on  a face of maximal
dimension and denote it by $F\subset \cM \subset \mathbb T^r$. We  {write its dimension as} $M=\dim F=\dim \cM$.
The leading contribution thus comes from the locus $F$ and the fluctuations around it.

 {Factoring the minimum out of \eqref{eq:start} gives the exact expression}
\be\label{fsdfs}
 {\cI(e^{-\beta})=
\frac{A(h)e^{\,2\pi \ceff /(24h)}}{|W|h^r}
\int_{\mathbb T^r}
e^{-2\pi [L(x)-L_{\min}]/h}D_h(x)\,d^rx,}
\ee
where
\be
c^{\text{eff}}=48(c_{4d}-a_{4d}) -24 L_{\min}.
\ee

 To obtain the full leading term we sum over all faces of maximal dimension in a subdivision by the root and weight hyperplanes.
We  choose a point $y$ in the relative interior of the $M$-dimensional face $F$, thus not sitting on the boundary,  and write its neighboring points as
$x=y+hs$, where $s$ belongs to the normal space $N_F$. For fixed $s$, piecewise
linearity of Rains function gives, for all sufficiently small $h>0$,
\be
 L(y+hs)=L_\text{min}+h\,\ell_F(s)  ,\qquad
 \ell_F(s)=\left.\frac{d}{dt}L(y+ts)\right|_{t=0^+}.
 \label{eq:slope}
\ee

Meanwhile, we also have
\be
D^F (s)=\lim_{h\to0^+} D _h(y+hs)= \frac{\displaystyle\prod_{\alpha\in\Delta^F_{ +}}
       (1-e^{-2\pi|\alpha\cdot s|})^2}
      {\displaystyle\prod_{w\in\mathcal R^F_{ +}}
       (1+e^{-2\pi|w\cdot s|})},
\ee  
where we used  \eqref{eq:products} and the formula
\be
 \lim_{h\to0^+}P_\pm(u+hv;h)=
 \begin{cases}
  1\pm e^{-2\pi|v|},& u\in\Z,\\
  1,&u\notin\Z .
 \end{cases}
 \label{eq:light}
\ee
Here $\Delta^F_{ +}$ and $\mathcal R^F_{ +}$  {are the roots and weights} in the two sums of
\eqref{eq:rains} whose pairing with $y$ is integral. Physically,  $\Delta^F_{ +}$ are the positive roots of the unbroken gauge algebra, and 
$\mathcal R^F_{ +}$ are the representatives of weights supporting light matter modes.  {  Thus they cannot} change continuously as we move along $F$ and are constant on the relative interior of $F$ by construction of the subdivision.

Thus, we can simplify \eqref{fsdfs}
\beqn
 \cI &\sim&
 \frac{e^{ \frac{2\pi}{24h} \ceff} }{|W|h^r}\int
 e^{-2\pi\ell_F(s)} \,D_h(x)\,d^rx
 \\&\sim&
 \frac{e^{ \frac{2\pi}{24h} \ceff} }{|W|h^r}h^{r-M}
 \int_F d^M y
  \int_{N_F }
 e^{-2\pi\ell_F(s)}\,D^F(s)\,d^{r-M}s
 \\&\sim &
 \frac{e^{ \frac{2\pi}{24h} \ceff} }{|W|h^M}\text{vol}(F)
 \int_{N_F }
 e^{-2\pi\ell_F(s)}\,D^F(s)\,d^{r-M}s
\eeqn
where we used $d^rx=h^{r-M}d^My\,d^{r-M}s$.

  {In the calculation above, we consider only one face $F$}.
If there are  {multiple components}, we need to   sum these contributions over all maximal-dimensional faces to obtain the leading asymptotic data.  {Collecting these results}, we find the following    asymptotic data
\be\label{CJF1}
c^{\text{eff}}=48(c_{4d}-a_{4d}) -24 L_{\min}, \qquad
M=\dim \{x| L(x) =L_{\min}\}, \qquad
L_{\min}=\min_x L(x),
\ee
and
\be\label{CJF}
C =
 \frac{(2\pi)^M}{|W|}\sum_{\dim F=M}\text{vol} (F)\,J_F , \qquad
 J_F=\int_{N_F}e^{-2\pi\ell_F(s)}
  \frac{\displaystyle\prod_{\alpha\in\Delta^F_{ +}}
       (1-e^{-2\pi|\alpha\cdot s|})^2}
      {\displaystyle\prod_{w\in\mathcal R^F_{ +}}
       (1+e^{-2\pi|w\cdot s|})}\,d^{\,r-M}s.
\ee

For illustration, let us consider $\cX$, which gives
\[
\Delta_+=\{2e_1,2e_2,e_1+e_2,e_1-e_2\}, \qquad
\mathcal R_+=
\{2e_1+e_2,2e_1-e_2,e_1+2e_2,
-e_1+2e_2,e_1,e_1,e_2,e_2\}.
\]

 In the Weyl
  chamber \(0\leq y\leq x\leq1/2\),
\be
L(x,y) = -y+[2y-x]_++[2x+y-1]_++[x+2y-1]_+,
\ee
where \([u]_+=\max(u,0)\). The minimum of $L$ is
\be
(x_*,y_*)=\left(\frac25,\frac15\right),
\qquad L_{\min}=-\frac15.
\ee
Therefore $F$ is a point, and
\be\label{cefsX}
\ceff_\cX= -4-24\left(-\frac15\right)=\frac45, \qquad M_\cX=0.
\ee
Furthermore, we have
\[
\begin{aligned}
\Delta_+^F
&=\{\alpha\in\Delta_+:
\alpha\cdot\boldsymbol x_*\in\mathbb Z\}=\emptyset,\\
\mathcal R_+^F
&=\{w\in\mathcal R_+:
w\cdot\boldsymbol x_*\in\mathbb Z\}=\{2e_1+e_2,-e_1+2e_2\}.
\end{aligned}
\]

Then we obtain 
\be
\begin{aligned}
L(x,y)-L_{\min}
 &=[x+2y-1]_+
 +
 \frac{|2y-x |+|2x+y-1|}{2}
+\frac12(x-x_*)+\frac12(y-y_*) .
\end{aligned}
\ee

We  {can now change coordinates} to $(s_1,s_2)$ via
$
(x,y)=(x_*,y_*)+ h(s_1,s_2)
%+\frac{\beta}{2\pi}(s_1,s_2).
$.
Then $\ell_F(s_1,s_2)=\tfrac12(s_1+s_2+|2s_2-s_1|+|2s_1+s_2|)$ and 
 \be
D^F(s)=
\frac{1}{
(1+e^{-2\pi|2s_1+s_2|})
(1+e^{-2\pi|2s_2-s_1|})}.
\ee
Using \eqref{CJF}, we then get
\footnote{The integral can be computed using $ \int_{\mathbb R}\frac{e^{-\pi a u}}{2\cosh(\pi u)}\,du
 =\frac{1}{2\cos(\pi a/2)}$, which follows from Euler's beta integral.}
\be\label{cefsXX}
C_{\mathcal X}=J_F
=\int_{\mathbb R^2}
\frac{e^{-\pi(s_1+s_2)}\,ds_1ds_2}
{2\cosh\!\big(\pi(2s_2-s_1)\big)
\,2\cosh\!\big(\pi(2s_1+s_2)\big)}=\frac{1}{5\sqrt 5}.
\ee
 {Here the eight} Weyl images of the minimum cancel the factor \(1/|W|=1/8\). 

On the other hand, the closed form expression  of \eqref{SchurX} gives the following asymptotic behavior in the limit $q\to 1$:
\be 
\cI_\cX(q) = \frac{1}{5\sqrt{5}}\exp\!\left(\frac{2\pi^2}{15\beta} + \frac{7}{6}\beta\right)\left[1 - \left(\frac{4\pi^2\sqrt{5}}{\beta^2} + 1\right)e^{-\frac{4\pi^2}{5\beta}} + O\!\left(e^{-\frac{8\pi^2}{5\beta}}\right)\right],
\ee 
in agreement with \eqref{cefsX} and \eqref{cefsXX}.

 Similarly,  \eqref{SchuIZ}  gives
\be
\mathcal{I}_{\mathcal{Z}}(q) \sim   \frac{\pi}{3^8\,\beta} \exp\!\left(\frac{\pi^2}{3\beta}\right)  .
\ee
This can be verified  using the previous general  formalism \eqref{CJF1} and \eqref{CJF}.
 
We can perform similar computations for other Higgsless theories, and we collect all the asymptotic data in Table~\ref{HighTSchur}. %\footnote{For \(\wh \cD_k\), the prefactor \(C\) is conjectural but has been checked for all   \(1\le k\le30 \).}
% H 

  {The asymptotic data for the supercharacters of the higher-rank doublet algebras are given in Table~} \ref{ADEasym}.
 By comparison, we see that they match precisely  {with the asymptotic data} for the uniform class of SCFTs, using  {the identifications in Table~}\ref{tabSCFT}. This provides further evidence for our proposals.

\begin{table}[htbp]
\centering
\tablepadding{5pt}
\setlength{\tabcolsep}{5pt}
\setlength{\tabcolsep}{3.5pt}
\begin{tabular}{|V|V|V|V|V|V|}
\hline
SCFT & \(\wh c^\text{eff} \) & \(L_{\min}\)
     & \(\ceff \) & \(M\) & \(C\) \\
\hline
\(\mathcal X\) & \(-4\) & \(-1/5\) & \(4/5\) & \(0\)
 & \(\dfrac{1}{5\sqrt{5}}\) \\
\(\mathcal Y\) & \(-6\) & \(-1/3\) & \(2\) & \(0\)
 & \(\dfrac{1}{27\sqrt{3}}\) \\
\(\mathcal Z\) & \(-6\) & \(-1/3\) & \(2\) & \(1\)
 & \(\dfrac{\pi}{3^8}\) \\
\(\widehat D_k\) (\(k\) odd)
 & \(-4(k+1)\) & \(-K/8\) & \(K\) & \(0\)
 & \(2^{1-K(2K-1)/2}\) \\
\(\widehat D_k\) (\(k\) even)
 & \(-4(k+1)\) & \(-(K-2)/8\) & \(K-6\) & \(2K-2\)
 & \(\dfrac{2^{2-K(2K-1)/2}(4\pi)^{2K-2}}{(2K-2)!}\) \\
\(\mathcal E_7\) & \(-14\) & \(-1/2\) & \(-2\) & \(27\)
 & \(\dfrac{\pi^{27}}{1536\,13!\,17!}\) \\
\(\mathcal E_8\) & \(-16\) & \(-1\) & \(8\) & \(0\)
 & \(2^{-124}\) \\
\hline
\end{tabular}
\caption{High-temperature asymptotics of the Schur index
\(\mathcal I(e^{-\beta})\sim C\,\beta^{-M}
\exp\!\bigl(\pi^2 \ceff /(6\beta)\bigr)\).
Here \(K=2k+2\). }
\label{HighTSchur}
\end{table}

Interestingly, for \(\mathcal E_7\), we find a negative effective central charge, \(c^{\mathrm{eff}}=-2\), implying that the Schur index is exponentially suppressed in the high-temperature limit. This is possible because the Schur index is a supertrace, allowing cancellations between bosonic and fermionic states.  From  \eqref{chiE7}, the first negative coefficient appears at order $q^{28}$.

\section{Modularity and modules}\label{sec:module-characters}
In this section, we want to generalize the previous  {discussion of the vacuum modules}, and study  non-vacuum {module characters}. 
 We mainly focus on the uniform class and briefly discuss the sporadic theory $\cZ$ at the end.

\subsection{Module character formula}
%For the uniform class
%\((\mathfrak g,p)=(A_2,3),(D_{2k+2},2),(E_7,2),(E_8,2)\),
%we propose to the non-vacuum supercharacters by varying the weight
%\(\beta\) in the vacuum formula.

We now propose formulas for the non-vacuum supercharacters of the higher-rank doublet algebras.

Our proposal is based on the following function
\beqn\label{Fbetafm}
 \wh\scF_\beta^{(\fkg,p)}(q;X)
&=&
\frac{q^{-r/24}}{f_1^r}
\sum_{\lambda\in P_+}\chi_\lambda(X)
\sum_{w\in W}\det(w)\,
q^{\,\frac1{2p}\|pu-w\beta\|^2}, \qquad u=\lambda+\rho
\\&=&
  q^{h_\beta-c/24}\bigl(1+\cdots\bigr), \qquad
  \label{Fbetafm2}
 %(\beta\in P_{++},\ p\rho-\beta\in P_+),}
%\\&=&
%\frac{1}{\eta(\tau)^r}
%\sum_{\lambda\in P_+}
%\chi_\lambda(x)\,
%q^{\frac{\|pu-\beta\|^2}{2p}}\,
%\prod_{\alpha\in\Delta_+}\left(1-q^{(u,\alpha)}\right)\times
%\,q^{(u,\nu)}\chi_\nu(q^{-u}) , \quad \nu=\beta-\rho
%\qquad\qquad
\eeqn
  where we impose $p\rho-\beta\in P_+$ and $\beta\in\rho+P_+$ in order to have the leading behavior in the second line.
The conformal weight is
 \be\label{hbetaform}
  h_\beta=\frac{\|p\rho-\beta\|^2-(p-1)^2\|\rho\|^2}{2p} .
 \ee
For $\beta=n\rho$ with $n\in\mathbb Z_{>0}$,  {using the Weyl denominator formula} \eqref{WeylDeId}, we can alternatively rewrite it as
\be
 \wh\scF_{n\rho}^{(\fkg,p)}(q;X)=\frac{q^{-r/24}}{f_1^r}
\sum_{\lambda\in P_+}\chi_\lambda(X)\,
q^{\frac1{2p}\|p\lambda+(p-n)\rho\|^2}
\prod_{\alpha>0}\left(1-q^{n(\lambda+\rho,\alpha)}\right).
\ee
 {Setting $n=1$ recovers} the previous formula in \eqref{Fgpch}:
\be\label{FgpchVacModule}
  \wh\scF_{\rho}^{(\fkg,p)}(q;X)=q^{-c/24}\scF^{(\fkg,p)}(q;X).
\ee
Therefore, \eqref{Fbetafm} generalizes our previous vacuum character formula, up to an overall normalization factor.

 For the uniform class $(\fkg,p)=(A_2,3),\allowbreak (D_{2k+2},2),\allowbreak (E_7,2),\allowbreak (E_8,2)$,  {we showed above} that $\wh \scF_\beta^{(\fkg,p)}(q;e^{2\pi i(p-1)\rho})$ with $\beta=\rho$ gives the vacuum character formula.
Our main proposal is that choosing more general $\beta$ in \eqref{Fbetafm} gives candidate non-vacuum supercharacters.

\subsection{\texorpdfstring{$\cY$}{Y}}
We start with the theory $\cY$, whose associated VOA is $\cA(A_2,3)$ with $c=-30$.
As discussed in \cite{Chen:2026vyz}, the supercharacter,  {including the central charge factor}, satisfies a monic $SL(2,\bZ)$ MLDE of order 7: 
\be
 {\scD_{\cY}\bigl(q^{5/4}\cI_{\cY}(q)\bigr)=0,}
\ee
 where
\beqn\label{DYfm}
 \scD_{\cY} &=& D_q^{(7)} - 385 \mathbb{E}_4 D_q^{(5)} - 6020 \mathbb{E}_6 D_q^{(4)} + 16275 \mathbb{E}_4^2 D_q^{(3)} - 207900 \mathbb{E}_4 \mathbb{E}_6 D_q^{(2)} \\
&&
  - (1440600 \mathbb{E}_6^2 + 592875 \mathbb{E}_4^3) D_q^{(1)} - 8505000 \mathbb{E}_4^2 \mathbb{E}_6 \ .
\eeqn

In this case $\rho=(1,0,-1)$ and $X=e^{2\pi i(p-1)\rho}=1$ is actually trivial.  {Thus we can} consider the following simple function.
 \beqn
\wh \chi_{h_{k\rho}}(q ) \equiv
 \wh\scF_{k\rho}^{(A_2,3)}(q;1)
&=&
\frac{1}{\eta(\tau)^2}
\sum_{\lambda\in P_+(A_2)}\chi_\lambda(1)\,
q^{\,\frac16\|3(\lambda+\rho)-k\rho\|^2}
\prod_{\alpha\in\Delta_+}
\left(1-q^{k(\lambda+\rho,\alpha)}\right)
\\&=&
\frac{q^{(3-k)^2/3-1/12}}{(q;q)_\infty^2}
\sum_{a,b\ge0}
\frac{(a+1)(b+1)(a+b+2)}{2}\,
q^{a^2+ab+b^2+(3-k)(a+b)}
\\&&\qquad\times
(1-q^{k(a+1)})(1-q^{k(b+1)})(1-q^{k(a+b+2)}) ,
\eeqn 
where $\lambda=a\omega_1+b\omega_2$.

 For $k=1,2,3$, their conformal weights are \(0,-1,-4/3\), respectively.  {We can evaluate the characters explicitly:} \footnote{These characters also agree with those in \cite{Chen:2026vyz}, up to a linear combination: $ \wh\chi^\text{here}_{-1}= \wh\chi^\text{there}_{-1}+2 \wh\chi _{0}$.}
 \be
 \wh\chi_0=\frac{q^{1/4}}9\left[\left(\frac{f_3}{f_1}\right)^3-f_1^6\right],
\quad \wh\chi_{-1}=\frac{q^{1/4}}9\left[8\left(\frac{f_3}{f_1}\right)^3+f_1^6\right],
 \quad \wh\chi_{-4/3} =q^{-1/12}\frac{f_1^3+9q f_9^3}{f_1^2 f_3}.
\label{eq:bs-Y}
\ee
 We have verified that all three functions $\wh \chi$ above are annihilated by $\scD_{\cY}$ in \eqref{DYfm}.
 Therefore, they are  {candidate characters of modules of the associated VOA}.

   {For $k>3$}, one can verify that $\wh\scF_{k\rho}$ similarly solves the MLDE, but  {these functions} turn out to be   linearly dependent: they are   linear combinations of the first three at $X=1$. 
 For example,
\beqn
 \wh\scF_{4\rho}^{(A_2,3)}& =& 8\wh\scF_{\rho}^{(A_2,3)}+7\wh\scF_{2\rho}^{(A_2,3)},\\
 \wh\scF_{5\rho}^{(A_2,3)}& =& 13\wh\scF_{\rho}^{(A_2,3)}+14\wh\scF_{2\rho}^{(A_2,3)},\\
 \wh\scF_{6\rho}^{(A_2,3)}& =& 8\wh\scF_{3\rho}^{(A_2,3)}.
\eeqn
% % 
 Note that for $k>3$, the leading-weight condition above \eqref{Fbetafm2} no longer holds.  
 
\subsection{\texorpdfstring{$\wh\cD_1$}{D-hat 1}}
Our next example is $\wh\cD_1$, whose associated VOA has central charge $c=-80$.
We find that the vacuum character of the associated VOA satisfies a non-monic order-16 MLDE.  {Its explicit form is not illuminating, so we omit it here.} Nevertheless, we find the following simple indicial equation:
\be\label{bhsdf}
\left(b+\tfrac16\right)
\left(b-\tfrac13\right)^9
\left(b-\tfrac43\right)^5
\left(b-\tfrac{10}{3}\right)=0.
\ee
Using the relation $b=h-c/24$, the four roots correspond to the conformal weights $-7/2,-3,-2,0$,  {with multiplicities}  {$1,9,5,1$, respectively.}

To study non-vacuum modules, we choose $\beta$ as follows
\be\label{fsfsFs}
\wh \chi_{h_\beta}(q) = \wh\scF_{\beta}^{(D_4,2)}(q;1),\qquad \beta =\sfa(\rho-\omega_2)+\sfb\omega_2.
\ee
Note that in the current  case $\rho=(3,2,1,0)\in Q(D_4)$, so the insertion $e^{2\pi i\rho}$ acts trivially on all integral weights.
This gives the conformal weights \(-7/2,-3,-2,0\) for $\sfa,\sfb\in\{1,2\}$. These are exactly the conformal weights obtained  {from the indicial equation} \eqref{bhsdf}.
The  {explicit forms} of the corresponding characters $\wh \chi_{h_\beta} $ are given in Table~\ref{tabD4modules}, where we also provide the  simplified closed form for the characters. We have checked that they agree with \eqref{fsfsFs} up to $q^{100}$. 

  \begin{table}[H]
\centering
\tablepadding{6pt}
\setlength{\tabcolsep}{5pt}
\newcommand{\vpad}[1]{\(\displaystyle #1\)}
\begin{tabular}{|V|V|V|V|}
\hline
\((\sfa,\sfb)\) & \(\beta\) & \(h\) & \(\wh\chi\) \\
\hline
\((1,1)\) & \(\rho\) & \(0\) &
\vpad{\begin{gathered}\frac{q^{1/3}}{7680} \left[15\left(\dfrac{f_2}{f_1}\right)^8-(14+E_4)f_1^8\right]\\[2pt] = q^{10/3}(1 + 0 q + 1 q^2 + 1 q^3 + 28 q^4 + \dots)\end{gathered}} \\
\hline
\((1,2)\) & \(\rho+\omega_2\) & \(-2\) &
\vpad{\begin{gathered}\frac{q^{1/3}}{1920} \left[105\left(\dfrac{f_2}{f_1}\right)^8+(E_4-106)f_1^8\right]\\[2pt] = q^{4/3}(1 + q + 4 q^2 + 29 q^3 + 60 q^4 + \dots)\end{gathered}} \\
\hline
\((2,1)\) & \(2\rho-\omega_2\) & \(-3\) &
\vpad{\begin{gathered}\frac{q^{1/3}}{3840} \left[2625\left(\dfrac{f_2}{f_1}\right)^8+(1214+E_4)f_1^8\right]\\[2pt] = q^{1/3}(1 + 3 q + 31 q^2 + 86 q^3 + 249 q^4 + \dots)\end{gathered}} \\
\hline
\((2,2)\) & \(2\rho\) & \(-7/2\) &
\vpad{\begin{gathered}q^{-1/6} \dfrac{f_1^8+32qf_4^8}{f_1^4 f_2^4}\\[2pt] = q^{-1/6}(1 + 28 q + 134 q^2 + 568 q^3 + 1809 q^4 + \dots)\end{gathered}} \\
\hline
\end{tabular}%
\caption{Candidate module characters.   }
\label{tabD4modules}
\end{table}

\subsection{\texorpdfstring{$ \cE_8$}{E8}}

For the exceptional theory $\cE_8$, we choose $\beta=2\rho$.  {The conformal weight is} $h_\beta=-155$ and the candidate character takes the form
\be
 \wh\chi_{-155}(q)=\wh\scF_{2\rho}^{(E_8,2)} (q;1)=\frac{\sum_{\mu\in P(E_8)}q^{\|\mu\|^2}}{\eta(\tau)^8}
=q^{-1/3}\left[\frac{E_4}{f_1^8}-240q\left(\frac{f_2}{f_1}\right)^{16}\right].
\ee
 We verified the last equality up to $q^{100}$. One can also verify that it satisfies the same MLDE as the vacuum character.

\subsection{\texorpdfstring{$\cZ$}{Z}}
Finally, let us consider  {the remaining sporadic theory} $\cZ$, whose associated VOA has central charge $c=-150$. One can show that the supercharacter satisfies a non-monic $SL(2,\bZ)$ MLDE of order 30. We refrain from writing down the complicated MLDE explicitly. Nevertheless, the indicial equation is very simple:
\beqn
0&=&
\left(b+\frac1{12}\right)^2
\left(b-\frac14\right)^8
\left(b-\frac7{12}\right)^5 \left(b-\frac{11}{12}\right)
\left(b-\frac54\right)^5
\left(b-\frac{19}{12}\right)^2\nonumber \\
&& \times
\left(b-\frac94\right)^4
\left(b-\frac{13}{4}\right)^2
\left(b-\frac{25}{4}\right).
\eeqn
From this equation, we can easily read off the  {roots of the indicial equation and the weights} of the candidate modules, which are collected in Table~\ref{tabmsd}.
 \begin{table}[H]
\centering
\tablepadding{5pt}
\setlength{\tabcolsep}{5pt}
\setlength{\tabcolsep}{2.7pt}
\begin{tabular}{|V|V|V|V|V|V|V|V|V|V|}
\hline
Multiplicity & 2 & 8 & 5 & 1 & 5 & 2 & 4 & 2 & 1 \\
\hline
\(h\) & \( -19/3\) & \( -6\) & \( -17/3\) & \( -16/3\) & \( -5\) & \( -14/3\) & \( -4\) & \( -3\) & \( 0\) \\
\hline
\(b\) & \(-1/12\) & \(1/4\) & \(7/12\) & \(11/12\) & \(5/4\) & \(19/12\) & \(9/4\) & \(13/4\) & \(25/4\) \\
\hline
\end{tabular}%
\caption{Indicial roots and candidate conformal weights. \label{tabmsd}}
\end{table}

In particular, from Table~\ref{tabmsd}, we find that
the smallest indicial root $b_{\min}=-1/12$ gives $h_{\min}=-19/3$,  {corresponding to the effective central charge}
\be
%c=-30, \qquad h_{min}=-\frac43, \qquad
\ceff=c-24h_{\min}=2.
\ee
 Also, the root $b=1/4$ in Table~\ref{tabmsd} corresponds to $\widehat h=-6$, which gives
\be
 \widehat c^{\rm eff}=c-24\widehat h=-150-24(-6)=-6=48(c_{4d}-a_{4d}).
\ee
Therefore, the combination $c-a $ also appears in the exponent of the $S$-transformed vacuum character, although it does not correspond to the leading contribution. Indeed, from   \eqref{SchuIZ}, one can show that
\be
\cI_{\cZ}(q) = \frac{\pi}{6561\,\bt}\exp\!\left(\frac{\pi^2}{3\bt} + \frac{25}{4}\bt\right)\!\left[1 - \frac{3\sqrt{3}}{2\pi}\beta + \left(\frac{72\pi^6}{5\,\beta^6} + \frac{24\sqrt{3}\,\pi^3}{\beta^3} + \frac{351\pi^2}{10\,\beta^2} + 3 + \frac{9\sqrt{3}}{2\pi}\beta\right)e^{-\frac{4\pi^2}{3\beta}} + O\!\left( \frac{e^{-\frac{8\pi^2}{3\beta}}}{\beta{^{ 3}}}\right)\right].
\ee

\section{Macdonald index} \label{MacdInx}
 In this section we study the Macdonald indices of the Lagrangian SCFTs and propose closed-form expressions for them. 

\subsection{\texorpdfstring{$\cY,\cE_7,\cE_8,\wh\cD_k$}{Y, E7, E8, D-hat k}}

We start by  {discussing the} $ \cY,\cE_7,\cE_8,\wh\cD_k $ SCFTs. They can be treated uniformly, as we have already seen from their  {Schur indices} and associated VOAs.

 \subsubsection{Macdonald proposal}

 We will propose a conjectural formula for this class of SCFTs. To state it, we first introduce the following function
 \be
\label{MacFcn}
\scS^{(\fkg,p)}_{ \zeta}(q, t) = \frac{1}{\prod_{d \in \text{Cas}(\mathfrak{g})} (q t^{d-1}; q)_\infty} \sum_{\lambda \in P_+(\fkg)} \epsilon_p(\lambda)\left( q^{\lambda^2 / 2} t^{(\rho, \lambda)} \right)^p \frac{P_\lambda((t/q)^\zeta; q, t) P_\lambda(t^\rho; q, t)}{N_\lambda(q, t)} ,
\ee
where $\zeta$ is a weight and $P_\lambda$ is the monic Macdonald polynomial for  {the Lie algebra} $\fkg$, whose definition can be found, for example, in  \cite{Macdonald2000Root}.
\footnote{Our proposal  \eqref{MacFcn} is  {motivated by} the Macdonald index formula for  {class-$\cS$ theories computed from a two-dimensional TQFT perspective} in \cite{Gadde:2011uv}. It would be interesting to make  {the connection between the two formulas} precise. }

 {Note that the principal} specialization of the Macdonald polynomial admits a simple form \cite{Macdonald2000Root}
\be
P_\lambda(t^\rho;q,t) = t^{-(\rho,\lambda)} \prod_{\alpha \in \Delta_+(\mathfrak{g}) } \frac{(t^{\rho_\alpha+1};q)_{\lambda_\alpha}}
{(t^{\rho_\alpha};q)_{\lambda_\alpha}}, \qquad
\rho_\alpha = (\rho,\alpha), \qquad \lambda_\alpha = (\lambda,\alpha),
\ee
and the denominator factor is \cite{Macdonald2000Root}
\be
N_\lambda(q,t) = \prod_{\alpha \in \Delta_+(\mathfrak{g})} \frac{(t^{\rho_\alpha+1};q)_{\lambda_\alpha} (q t^{\rho_\alpha-1};q)_{\lambda_\alpha}}{(t^{\rho_\alpha};q)_{\lambda_\alpha} (q t^{\rho_\alpha};q)_{\lambda_\alpha}}, \qquad
\rho_\alpha = (\rho,\alpha), \qquad \lambda_\alpha = (\lambda,\alpha).
\ee

 For $\wh\cD_k, \cE_7,\cE_8 $, we propose that their
Macdonald indices are given by:

\be\label{XDEpos}
\cI^M_{\cE_7}= \scS_{\sigma}^{(E_7,2)},\qquad
 \cI^M_{\cE_8}= \scS_{\sigma}^{(E_8,2)},\qquad
\cI^M_{\wh\cD_k}= \scS_{\sigma}^{(D_{2k+2},2)}.
\ee
Here
\be\label{sigmaweight}
\sigma=\sum_{i=1}^r \sigma_i\omega_i,\qquad \sigma_i =(-1)^{\operatorname{dist}(i,i_0)}, \qquad
\operatorname{dist}(i,j)=\min\{k\ge0:(A^k)_{ij}>0\},
\ee
where $A=2I-C$ is the adjacency matrix of the Dynkin diagram and $i_0$ is any reference node.\footnote{Note that different choices of reference node $i_0$ can at most change $\sigma$ by an overall sign, and we have
\be\nonumber
P_\lambda(s^{-\zeta};q,t)=P_{\lambda^*}(s^\zeta;q,t),\qquad s=t/q, \qquad \lambda^*=-w_0\lambda ,
\ee
where $w_0$ is the longest element of the Weyl group.
The other factors in our proposed sum are invariant under \(\lambda\mapsto\lambda^*\), so this just relabels the sum over \(P_+\).
}
  Thus $\operatorname{dist}(i,j)$ is the distance between nodes $i$ and $j$.

For $\cY$, we propose that its Macdonald index is
\be\label{Ypos}
\cI^M_{\cY}= \scS_{\rho}^{(A_2,3)}.
\ee

 \subsubsection{HL limit}

 In the above formula, we can  {take the HL limit} by setting $q\to 0$ with $t=Tq$ fixed. Such limits are studied systematically in Appendix~\ref{HLlimits}. 
 We find that  {our proposals} in \eqref{XDEpos} and \eqref{Ypos} indeed correctly reproduce the HL indices \eqref{HLyind}, \eqref{HLe7ind}, \eqref{HLe8ind}, and \eqref{HLDkind}.

\subsubsection{Schur limit}

Now we want to simplify \eqref{MacFcn} in the Schur limit $t=q$. In this case, we have
\be
P_\lambda(s^\zeta;q,q)=\chi_\lambda(s^\zeta ), %\qquad (t/q)^\zeta=1,
\ee
where \(\chi_\lambda\) is the irreducible Weyl character.  Since $(t/q)^\zeta=1$, this immediately gives
\be
{
P_\lambda((t/q)^{ \zeta};q,t)\big|_{t=q}
 =\chi_\lambda(1)
=\dim V_\lambda=\prod_{\al>0}
\frac{(\lambda+\rho,\al)}{(\rho,\al)}.
}
\ee

Furthermore,
\be
N_\lambda(q,q)
=
\prod_{\alpha>0}
\frac{(q^{\rho_\alpha+1};q)_{\lambda_\alpha}
(q^{\rho_\alpha};q)_{\lambda_\alpha}}
{(q^{\rho_\alpha};q)_{\lambda_\alpha}
(q^{\rho_\alpha+1};q)_{\lambda_\alpha}}
=1.
\ee

The remaining principal specialization is
\be
P_\lambda(q^\rho;q,q)
=q^{-(\rho,\lambda)}
\prod_{\alpha>0}
\frac{(q^{\rho_\alpha+1};q)_{\lambda_\alpha}}
{(q^{\rho_\alpha};q)_{\lambda_\alpha}}
=
q^{-(\rho,\lambda)}
\prod_{\alpha>0}
\frac{1-q^{(\rho+\lambda,\alpha)}}
{1-q^{(\rho,\alpha)}}.
\ee

  {Putting everything together}, we arrive at
\be
 \scS^{(\fkg,p)}_{\zeta}(q,q)=
\frac{1}{\prod_{d\in\mathrm{Cas}(\mathfrak g)}
(q^d;q)_\infty}
\sum_{\lambda\in P_+}
\epsilon_p(\lambda)\,
q^{\frac p2(\lambda,\lambda)+(p-1)(\rho,\lambda)}
\dim V_\lambda\,
\prod_{\alpha>0}
\frac{1-q^{(\rho+\lambda,\alpha)}}
{1-q^{(\rho,\alpha)}}.
\label{IMsclm}
\ee

In the simply-laced ADE case, we have $ (\rho,\alpha)=\operatorname{ht}(\alpha)$, which is the height of $\alpha$.
Let \(d_1,\ldots,d_r\) denote the Casimir degrees. The   root-height identity gives
\be
\prod_{\alpha>0}
(1-q^{(\rho,\alpha)})
=
\prod_{i=1}^r(q;q)_{d_i-1}.
\ee
 {Combining this with}
 $
(q^d;q)_\infty
=\frac{(q;q)_\infty}{(q;q)_{d-1}}
$, we find the remarkable cancellation
\be
\prod_{d\in\mathrm{Cas}(\mathfrak g)}
(q^d;q)_\infty
\prod_{\alpha>0}(1-q^{(\rho,\alpha)})
=(q;q)_\infty^r.
\ee

Consequently, \eqref{IMsclm} becomes
\be
 \scS^{(\fkg,p)}_{\zeta}(q,q)
=\frac{1}{(q;q)_\infty^r}
\sum_{\lambda\in P_+}
\epsilon_p(\lambda)\,
q^{\frac p2(\lambda,\lambda)+(p-1)(\rho,\lambda)}
\dim V_\lambda
\prod_{\alpha>0}
\left(1-q^{(\lambda+\rho,\alpha)}\right),
\ee
 which  {is exactly the} character formula in \eqref{eq:ade-super-series}. Therefore, the Macdonald formula \eqref{MacFcn} also  correctly reproduces the Schur index, which is equivalent to the supercharacter \eqref{eq:ade-super-series},   as required.

 \subsubsection{Perturbative checks}

 We can further check  {our proposals} \eqref{XDEpos} and \eqref{Ypos} by comparing their perturbative expansions with the Macdonald indices computed  {from the gauge integrals}. We find   agreement to very high orders: up to $q^{100}$ for   $\cY$, and up to $q^{40}$ for $\wh \cD_k, \cE_7$, $\cE_8$ with $1\le k \le 10$.

We show    {  the first few  terms}   of     Macdonald indices below:
 
 \beqn
\mathcal I^M_{\mathcal Y}(q,T)
&=& 1+q^2T+q^3(3T+3T^2+2T^3)+q^4(3T+4T^2+2T^3)+q^5(3T+6T^2+5T^3+2T^4)
\nonumber \\
&& \quad
+q^6(3T+9T^2+9T^3+5T^4) +q^7(3T+12T^2+18T^3+14T^4+6T^5+T^6)
\nonumber \\
&& \quad
+q^8(3T+18T^2+30T^3+30T^4+14T^5+4T^6)+O(q^9),\\[14pt]
\mathcal I^M_{\mathcal E_7}(q,T)
&=& 1+(q^2+q^3)T+(q^4+q^5)(T+T^2)+(q^6+q^7)(T+2T^2+T^3+T^5)\nonumber \\
&& \quad+q^8(T+3T^2+2T^3+T^4+T^5+T^6+T^7)+O(q^9),\\[14pt]
\mathcal I^M_{\mathcal E_8}(q,T)
&=& 1+(q^2+q^3)T+(q^4+q^5)(T+T^2)+(q^6+q^7)(T+2T^2+T^3)\nonumber \\
&& \quad+q^8(T+3T^2+2T^3+T^4+T^7)+O(q^9),\\[14pt]
\mathcal I^M_{\wh\cD_1}(q, T) 
&=&
 1 + q^2T + q^3T
  + q^4\bigl(T + 7T^2 + 14T^3 + 6T^4\bigr) + q^5\bigl(T + 7T^2 + 14T^3 + 6T^4\bigr)\nonumber \\
&& + q^6\bigl(T + 8T^2 + 21T^3 + 20T^4 + 7T^5\bigr)  
 + q^7\bigl(T + 8T^2 + 28T^3 + 48T^4 + 35T^5 + 14T^6 + T^7\bigr) \nonumber\\
&& + q^8\bigl(T + 9T^2 + 35T^3 + 69T^4 + 62T^5 + 35T^6 + 7T^7\bigr) 
+O(q^9).
%&& + q^9\bigl(T + 9T^2 + 42T^3 + 104T^4 + 166T^5 + 169T^6 + 91T^7 + 15T^8\bigr)\nonumber \\
%&& + q^{10}\bigl(T + 10T^2 + 49T^3 + 153T^4 + 305T^5 + 365T^6 + 210T^7 + 43T^8\bigr)
%  + O(q^{11}).
\eeqn 

\subsection{\texorpdfstring{$\cX $}{X}}

 The Macdonald index of $\cX$ can be computed. The first few terms are given by
 \beqn
\cI_{\cX}^M
&=& 1-T^2q^2
 +(T+T^3)q^3 +(T+T^3)q^4 +(T+T^2+T^3+T^4)q^5\nonumber \\
&& +(T+T^2-T^5)q^6 +(T+T^2+T^4-T^5)q^7 +(T+2T^2+2T^4-T^5+T^6)q^8
\nonumber \\
 && +(T+2T^2+2T^4-T^5)q^9
  +(T+3T^2+T^3+3T^4+T^5
   +2T^6+T^7)q^{10}
+O(q^{11}).
\qquad\qquad %\nonumber
\eeqn

Based on the high-order expansion for $\cX$, we propose the following  {closed-form expression to all orders} for the Macdonald index
 \be
\cI_{\cX}^M(q,T)
= \sum_{a,b,k\geq0}
\frac{(qT^2;q)_k }
{(q;q)_a(q;q)_b(q;q)_k}\frac{T^{b-a+1} - T^{a-b}}{T - 1} \times q^{(a+k)(a+k+1)+(b+k)(b+k+2)}
T^{2(a+b+k)}.
 \ee
 This agrees with our gauge integral computation up to $q^{100}$.
 
In the Schur limit, we need to set $T\to 1$ and replace the quotient $\frac{T^{b-a+1} - T^{a-b}}{T - 1}$ by $2(b-a)+1$.  

In the HL limit, \(q\to0\) with $t=T q$ fixed, only three triples, $(0,0,0),(1,0,0),(0,1,0)$, survive, yielding
\be
\mathcal I_{\cX}^\text{HL}(t)
=1-t^2+t^3.
\ee
This is consistent with \eqref{HLxind}.
 \subsection{\texorpdfstring{$ \cZ$}{Z}}

The final theory is $\cZ$.  {We do not have} a simple closed formula for the Macdonald index.  Nevertheless, we can compute the Macdonald index  {from the gauge integral}.  {Below, we present } the first few terms of the  Macdonald index  
 \beqn
\mathcal I^M_{\cZ}(q, T) & = & 1 + q^2T + q^3T+ q^4(T + T^2)
% \\&
  + q^5\bigl(T + T^2 + 2T^3 + 3T^4 + 2T^5\bigr) \nonumber\\
&& + q^6\bigl(T + 2T^2 + 3T^3 + 3T^4 + 3T^5\bigr)
 + q^7\bigl(T + 2T^2 + 3T^3 + 5T^4 + 5T^5 + T^6\bigr) \nonumber \\
&& + q^8\bigl(T + 3T^2 + 4T^3 + 8T^4 + 8T^5 + 5T^6\bigr) \nonumber\\
&& + q^9\bigl(T + 3T^2 + 5T^3 + 10T^4 + 13T^5 + 12T^6 + 4T^7 + 2T^8\bigr) \nonumber \\
&& + q^{10}\bigl(T + 4T^2 + 6T^3 + 13T^4 + 19T^5 + 15T^6 + 2T^7 - 2T^8 - 2T^9\bigr)
  + O(q^{11}).
\eeqn 

\section{{Rank-one doublet algebra}}\label{doubalg}

 We now specialize to the rank-one case $\fkg=A_1$, and further discuss the corresponding character formulas and the proposed Macdonald index.

\subsection{{Characters of} vacuum and non-vacuum modules}

For $\fkg=A_1$, we have the conventional doublet algebra \cite{feigin2007fermionic,feigin2008characters}
\be
\cA(p) =\cA(A_1,p),
\ee
with central charge
\be
c_p =c_{\cA(p)}= 1 - \frac{6(p-1)^2}{p}.
\ee
 For even $p> 2$, the algebra is strongly generated by $T,\Psi,\wt\Psi$, with $h_T=2$ and $h_\Psi=h_{\wt\Psi}=h_{2,1}=(3p-2)/4$.  \footnote{For odd $p$, the doublet fields have nonintegral OPE powers, so the algebra requires generalized locality.}
 The doublet fields $\Psi,\wt\Psi$ are bosonic for $p\equiv 0\pmod 4$ and fermionic for $p\equiv 2\pmod 4$.

 We focus on the two cases $p=4m+2$ and $p=4$ that arise in the study of four-dimensional SCFTs. The corresponding 4d SCFTs are the  {Argyres--Douglas theory} and the rank-one frozen theory \cite{Jiang:2026keq,Deb:2025cqr,Jiang:2026nby}
\be
\bV[(A_2,D_{3m+1})] \cong \cA(4m+2), \qquad
\bV[IV^*_{Q=1}] \cong \cA(4),
\ee
where $m\ge1$. \footnote{In the special case of $m=0$ and thus $p=2$, the VOA reduces to the symplectic fermion algebra and the SCFT is actually just a free vector multiplet, which can be  {formally labeled} as $(A_2,D_1)$. In addition, at $p=2$, the stress tensor  $T$ is composite. }

 The four-dimensional central charges and the corresponding
doublet algebra data are summarized in the following table.

\begin{table}[htbp]
\centering
\tablepadding{4pt}
\setlength{\tabcolsep}{5pt}
\begin{tabular}{|V|V|V|V|V|V|}
\hline
4d SCFT & \(a\) & \(c\) & \(p\)
& doublet weight & insertion \(X\) \\
\hline
\((A_2,D_{3m+1}) \)
& \(\displaystyle\frac{96m^2+43m+5}{24(2m+1)}\)
& \(\displaystyle\frac{(3m+1)(8m+1)}{6(2m+1)}\)
& \(4m+2\) & \(3m+1\) & \(-1\) (odd) \\
\hline
Frozen \(IV^*_{Q=1}\)
& \(\displaystyle\frac{55}{48}\)
& \(\displaystyle\frac{25}{24}\)
& \(4\) & \(\displaystyle\frac52\) & \(+1\) (even) \\
\hline
\end{tabular}
\end{table}

The SCFT indices and VOA characters have been studied previously \cite{feigin2007fermionic,feigin2008characters}. See also \cite{Jiang:2024baj}. Our aim is to place these results in the framework developed in the previous sections.

Let us start with the VOA characters. For the case at hand $\fkg=A_1$, we have $\rho=\omega$, where $\omega$ is the  {fundamental weight normalized by} $(\omega,\omega)=1/2$.

We study the specialization of \eqref{Fbetafm} to the current  $A_1$ case, and   define
\be\label{Fsqx}
F_s(q, X) := \wh\scF_{s\omega}^{(A_1, p)}(q, X) = \frac{1}{\eta(\tau)} \sum_{r \ge 1} \chi_{r-1}(X) q^{(pr-s)^2/(4p)} (1 - q^{rs}),
\ee
where $\chi_{r-1}(X) = X^{r-1} +X^{r-3} + \dots + X^{1-r}$. This is exactly the character formula
 for the graded module $M_s$ of the doublet VOA, given in \cite[Sec.~2.2]{feigin2008characters}, with $1\le s\le p$. 
 The conformal weights can be computed from \eqref{hbetaform}:
\be
h_{ s\omega} = \frac{(p -s)^2 - (p-1)^2}{4p}, \qquad
h_{ s\omega} - \frac{c_p}{24} = \frac{(p -s)^2}{4p} - \frac{1}{24}.
\ee

In particular, $s=1$ corresponds to the vacuum module.
For $p=4m+2$, setting $s=1$ and $X=-1$ in \eqref{Fsqx} gives the vacuum supercharacter
\be
 \wh\chi_{\cA(4m+2)}(q)=F_1(q;-1)=\frac{1}{\eta(\tau)}\sum_{r\ge 1}r (-1)^{r-1}q^{(pr-1)^2/(4p)}(1-q^r).
\ee
For $p=4$, setting $s=1$ and $X= 1$ in \eqref{Fsqx} gives the vacuum character
\be
 \wh\chi_{\cA(4)}(q)=F_1(q;1)=\frac{1}{\eta(\tau)}\sum_{r\ge 1}r q^{(4r-1)^2/ 16}(1-q^r).
\ee

With $\tau=i\beta/(2\pi)$, it is easy to find that the characters have the following asymptotic expansions in the limit $\beta\to0 $ \cite{Jiang:2026keq}:
\beqn
  \wh\chi_{\mathcal{A}(4m+2)}(e^{-\beta})&=& \frac{2\pi}{(2m+1)^{3/2}\beta} \sin\frac{\pi}{4m+2}\, e^{\frac{\pi^2 (m-1)}{3(2m+1)\beta}} + \cdots ,
\\
  \wh\chi_{\mathcal{A}(4)}(e^{-\beta})
&=&\frac{1}{4\sqrt2}e^{\pi^2/(6\beta)}
-\frac{\sqrt2\,\pi}{\beta}e^{-5\pi^2/(6\beta)}
+\cdots .\label{CardyA4}
\eeqn
 The leading terms agree with Table~\ref{ADEasym}. For the frozen theory, the central charges are $a=55/48$ and $c=25/24$. Thus $-8\pi^2(a-c)/\beta=-5\pi^2/(6\beta)$, which matches the exponent of the \emph{subleading} term in \eqref{CardyA4}.

\subsection{Macdonald index}

Based on our previous discussion, we now make a similar proposal that the Macdonald index of $(A_2,D_{3m+1})$ is given by the specialization of the formula in \eqref{MacFcn}:
\be
\cI^M_{(A_2,D_{3m+1})}=\scS_{\rho}^{(A_1,4m+2)}.
\ee

To justify this proposal, let us  {simplify} \eqref{MacFcn} in the current case. We set \(\zeta=l\rho\), \(\lambda=n\rho\), and use the physical supertrace sign \(\epsilon_p(n\rho)=(-1)^{pn/2}\) for even \(p\).
 Our previous Macdonald formula \eqref{MacFcn} gives
 \be \label{Slrho}
 \scS^{(A_1,p)}_{l\rho}(q,t)
=\frac{1}{(qt;q)_\infty}
\sum_{n\ge0}(-1)^{pn/2}
q^{pn^2/4}t^{(p-1)n/2}
\frac{(qt;q)_n}{(q;q)_n}\,
\cP_n(T^l).
\ee

To proceed, we need to use the rank-one Macdonald polynomial
\be\label{Pnsfs}
\cP_n(s)\equiv P_{n\rho}(s^{ \rho};q,t)
=
\frac{(q;q)_n}{(t;q)_n}
\sum_{j=0}^n
\frac{(t;q)_j(t;q)_{n-j}}
     {(q;q)_j(q;q)_{n-j}}\,
s^{\, (j-n/2)}.
\ee
 {This follows} by expanding the generating function \cite{Macdonald1995}
\be
\sum_{n=0}^\infty \frac{(t;q)_n}{(q;q)_n}\cP_n(s)z^n= \frac{(tzs^{1/2};q)_\infty(tzs^{-1/2};q)_\infty}{(zs^{1/2};q)_\infty(zs^{-1/2};q)_\infty}.
\ee

 Setting $l=1$ and $p=4m+2$ in \eqref{Slrho} then gives
\be\label{cSAp}
\scS^{(A_1,4m+2)}_{ \rho}(q,t)
=\frac1{(qt;q)_\infty}
\sum_{n\ge0} (-1)^n
q^{\frac{(2m+1)n^2 + n}{2}}
t^{2mn}
\frac{(qt;q)_n}{(t;q)_n}
\sum_{j=0}^n
\frac{(t;q)_j(t;q)_{n-j}}
     {(q;q)_j(q;q)_{n-j}}\,
\left(\frac{t}{q}\right)^j .
\ee
 For $m=1$, this gives 
\be
{
\begin{aligned}
\scS^{(A_1,6)}_{\rho}(q,qT)
&=1+T(q^2+q^3)+(T-T^3)(q^4+q^5)+(T+T^2)q^6\\
&\quad +(T+T^2-T^3-T^4)q^7+(T+2T^2-T^3-T^4)q^8\\
&\quad +(T+2T^2-T^3-2T^4)q^9
  +(T+3T^2-T^3-3T^4)q^{10}+O(q^{11}).
\end{aligned}}
\ee
  {This agrees with the result} in \cite[Eq.~(41)]{Jiang:2026keq}.

 For all $m\ge1$ the series \eqref{cSAp} admits the following equivalent form
\be\label{cSAp2}
 \scS^{(A_1,4m+2)}_{\rho} 
 = \frac{(q^3 T^2;q)_\infty}{(q^2 T;q)_\infty}
   \sum_{n_m\ge\dots\ge n_1\ge 0}
   \frac{T^{2(n_1+\dots+n_m)}\,q^{\sum_{i=1}^m(n_i^2+2n_i)}}
        {\prod_{i=2}^m(q;q)_{n_i-n_{i-1}}}\,
   \frac{(qT;q)_{n_1}(q^2 T;q)_{n_1}}{(q^3 T^2;q)_{2n_1}}.
\ee
Both \eqref{cSAp} and \eqref{cSAp2} are further equivalent to the Nahm sum  {proposal for the Macdonald index} in \cite{Jiang:2026keq}.
We prove the equality of  {the three expressions for the Macdonald index} in Appendix~\ref{Mdeqs}.

For the frozen theory, we propose that its Macdonald index is given by
\be
\cI^M_{IV^*_{Q=1}}=\scS_{2\rho}^{(A_1, 4)}
=
 \frac{1}{(t;q)_\infty}
\sum_{a,b\ge 0}
q^{(a+b)^2+a-b}\, t^{(a+5b)/2}
\left(1 - tq^{a+b}\right)
\frac{(t;q)_a(t;q)_b}{(q;q)_a(q;q)_b}
\ee
where we used \eqref{Slrho} and \eqref{Pnsfs}.
In the HL and Schur limits, we get
\beqn
\mathcal I^{\mathrm{HL}}(t)&=& 1+t^{5/2},\\
\mathcal I^S(q)&=&
\frac{1}{(q;q)_\infty}
\sum_{n\geq0}(n+1)q^{n^2+3n/2}(1-q^{n+1}).
\eeqn
This proposal can be further checked using the $\cN=1$ realization of the frozen theory in \cite{Jiang:2026nby}. We find complete agreement
through $q^{20}$ at fixed $T=t/q$. The details will be given elsewhere.

 \section{Conclusion} \label{conclusions}

  In this paper, we propose identifications of the VOAs associated with the Higgsless Lagrangian SCFTs. We also propose closed-form expressions for the Macdonald indices of all theories in this class, with the exception of the most sporadic theory, \(\cZ\).

The associated VOAs exhibit a clear and intriguing pattern. Most of them belong to a family of higher-rank doublet algebras, admitting a remarkably uniform description. The remaining two sporadic theories, however, do not seem to fit into this framework in the conventional sense. It would be interesting to investigate these cases further and determine whether there is a deeper, possibly hidden, connection to the doublet family. In this regard,  {we make the following observation}: the Schur indices of  $\cX,\cZ$ can nevertheless be expressed in terms of the character formula of higher-rank doublet algebras, even though the corresponding VOAs are not well-defined in the original sense. This suggests that the doublet character formula may capture a more general underlying structure that extends beyond the conventional construction of these higher-rank doublet VOAs.  %  
 
The most sporadic theory $\cZ$ deserves deeper understanding. The associated VOA is constructed   {from a free-field screening construction}, which does not fall into the  {family of higher-rank doublet algebras}, although they are both  {constructed} from free fields.    {This suggests that there may be} a more general framework which includes both.  We also provide a free field realization of the associated VOA of $\cX$, which has some unconventional features and requires a more systematic understanding.  Figuring out a unified framework is very useful for the exploration of VOAs.

Another interesting open problem is to find a simple closed-form expression for the Macdonald index of \(\cZ\). Given the relatively simple expressions we have found for the other theories, it would be particularly interesting to understand whether a similarly simple  Macdonald formula exists in this case. The known Schur and Hall–Littlewood limits should provide useful constraints in this direction.

The higher-rank doublet algebras provide the associated VOAs for most of the Higgsless SCFTs considered in this work. Since these algebras form a much larger family than the subset   considered here, it is natural to ask whether other members of this family also arise from four-dimensional SCFTs. This question is particularly interesting because, within the Higgsless families, we have shown that the doublet family associated with \(\mathfrak g=A_1\) indeed has a four-dimensional SCFT origin \cite{Jiang:2026keq}. It would be very interesting to extend this correspondence to other members of higher-rank doublet  families and explore the possible four-dimensional origins of the corresponding VOAs.

It would also be important to understand the representation theory of these higher-rank doublet VOAs more systematically. Since they are logarithmic VOAs, their module structures are expected to be considerably richer than those of rational VOAs. In particular, one may encounter ordinary modules as well as logarithmic modules. Furthermore, solving the associated modular linear differential equations (MLDEs) can produce candidate character functions that do not necessarily correspond to genuine VOA modules. Distinguishing physical module characters from such spurious solutions is therefore an important problem. We  have proposed  a   closed-form expression  \eqref{Fbetafm} that can   serve as the candidate characters of a  non-vacuum modules,  which depends on an  additional weight. We have verified in several examples that our proposals reproduce known module characters and satisfy the corresponding MLDEs. Nevertheless, a complete understanding of the module structure, including the identification and classification of all genuine modules, remains an important open direction.

Closely related to the representation theory is the question of modularity. In particular, it would be interesting to determine the modular transformation properties of the characters and, whenever possible, explicitly compute the corresponding \(S\) and \(T\) matrices. For logarithmic VOAs, the ordinary characters alone may not form a closed representation of the modular group, and a proper understanding may require additional logarithmic characters or pseudo-trace functions. 

Moreover, the lattice \eqref{LG2A1}, which is relevant to the associated VOA of $\cZ$, motivates us to consider a more general lattice $L=\bigoplus_{i=1}^n\sqrt{p_i}\,P(\fkg_i)$ and to further construct the putative VOA $\scW_{\bigoplus_{i=1}^n\sqrt{p_i}P(\fkg_i )}$,  {where there are $n>1$ simple Lie algebra factors.} It would be interesting to   explore this generalization, by figuring out the screening charges, character formula and modules  in this setting. 

Finally,  at the mathematical level, the simplicity of the proposed VOAs is not automatic and has not been established in general: the simplicity condition \eqref{simpconds} proved in \cite{Sugimoto_2022} does not apply in the  case of  $\wh\cD_k,\cE_7,\cE_8$ SCFTs, and thus our application of the corresponding character formula is not fully proved. We have also tested the proposal by enumerating operators in the VOA up to a  certain conformal weight. A rigorous proof of simplicity would put the proposed identifications on firmer mathematical ground. It would also sharpen our understanding of the higher-rank doublet algebras themselves. 

 We hope to understand some of the questions in the future. 

\acknowledgments

We thank Leonardo Rastelli for correspondence and for coordinating the arXiv submission.
   This work was supported by the startup grant at SIMIS and the Shanghai Pujiang Program (No. 25PJA128).
We acknowledge the assistance of AI tools with computations and language improvement.

\appendix

  \section{Simply-laced Lie algebras}\label{Liealgs}

\subsection{General properties}
Consider a  {simple, simply-laced} Lie algebra $\fkg$ of rank $r \equiv \operatorname{rank} \fkg$. We collect its basic invariants in Table~\ref{tab:ade-data}.

 \begin{table}[htbp]
\centering
\tablepadding{4pt}
\setlength{\tabcolsep}{3pt}
\setlength{\tabcolsep}{2.4pt}
\begin{tabular}{|V|V|V|V|V|V|V|}
\hline
\(\fkg\) & \(\dim \fkg\) & \(r\) & \(h\) & Cas & $Z$ & \(W\) \\
\hline
\(A_{N-1}\) & \(N^2-1\) & \(N-1\) & \(N\) & \(2, 3, \dots, N\) & \(\bZ_N\) & \(S_N\) \\
\(D_K\) & \(2K^2-K\) & \(K\) & \(2K-2\) & \(2, 4, \dots, 2K-2, K\) &
$\begin{cases}
\bZ_2 \times \bZ_2, & K \text{ even} \\
\bZ_4, & K \text{ odd}
\end{cases}$ & \(S_K \ltimes (\bZ_2)^{K-1}\) \\
\(E_6\) & 78 & 6 & 12 & \(2, 5, 6, 8, 9, 12\) & \(\bZ_3\) & \(W(E_6)\) \\
\(E_7\) & 133 & 7 & 18 & \(2, 6, 8, 10, 12, 14, 18\) & \(\bZ_2\) & \(W(E_7)\) \\
\(E_8\) & 248 & 8 & 30 & \(2, 8, 12, 14, 18, 20, 24, 30\) & \(1\) & \(W(E_8)\) \\
\hline
\end{tabular}
\caption{Basic data for simply laced Lie algebras. Here $Z$ is the center of the simply connected group, Cas is the  {set of degrees of the Casimir invariants, counted} with multiplicity, and $W$ is the Weyl group.  {We take $N\ge 2$ for $A_{N-1}$ and $K\ge 4$ for $D_K$. In type $D_K$ with $K$ even, the degree $K$ occurs twice.}
 }
\label{tab:ade-data}
\end{table}

Let $\alpha_i$ and $\omega_j$ ($1 \le i, j \le r$) denote the simple roots and fundamental weights, respectively, satisfying
\be
(\alpha_i,\alpha_j)=C_{ij}, \qquad (\omega_i, \alpha_j) =\delta_{ij},
\ee
where $C$ is the Cartan matrix of $\fkg$. They are related by
\be
\alpha_i=\sum_{j=1}^r C_{ij}\,\omega_j.
\ee
Here we normalize the invariant inner product so that every simple root has length squared $2$, and write $\|x\|^2 = (x,x)$ for weights and roots. The Dynkin adjacency matrix $A = 2I - C$ has eigenvalues $2\cos\!\big(\pi(d_i - 1)/h\big)$, where $d_i$ are the degrees of the fundamental Casimir invariants, whose multiset is denoted by $\operatorname{Cas}(\fkg)$. The Weyl group $W$ of the root system has order
\be
|W| = \prod_{i=1}^r d_i.
\ee

The root lattice $Q(\fkg)$ and weight lattice $P(\fkg)$ are defined by
\be
Q(\fkg) =\sum_{i=1}^r \bZ \alpha_i, \qquad
P(\fkg) =\sum_{i=1}^r \bZ \omega_i,
\ee
with non-negative cones
\be
Q_+(\fkg) =\sum_{i=1}^r \bZ_{\ge 0} \alpha_i, \qquad
P_+(\fkg) =\sum_{i=1}^r \bZ_{\ge 0} \omega_i,
\ee
corresponding to the positive root cone and the set of dominant integral weights, respectively.

The root system $\Delta(\fkg)$ and the set of positive roots $\Delta_+(\fkg)$ are given by
\beqn
\Delta(\fkg)& =&\Big\{\alpha \in Q(\fkg)\,\Big|\, (\alpha, \alpha)=2 \Big\},
\\
\Delta_+(\fkg)& =&\Delta(\fkg) \cap Q_+(\fkg)=\Big\{\alpha \in Q_+(\fkg)\,\Big|\, (\alpha, \alpha)=2 \Big\}
\\
& =&
\Big\{ \sum_{i=1}^r b_i \alpha_i \,\Big|\, b_i \in \bZ_{\ge 0},\; \sum_{i,j=1}^r b_i b_j C_{ij}=2 \Big\}.
\eeqn

All roots in $\Delta(\fkg)$ are obtained from the simple roots via Weyl reflections. We write $\alpha > 0$ as shorthand for $\alpha \in \Delta_+(\fkg)$.

These lattices and root counts satisfy
\be
P/Q \cong Z, \qquad
|\Delta| = \dim \fkg - \operatorname{rank} \fkg = r h, \qquad
|\Delta_+| = \frac{\dim \fkg - \operatorname{rank} \fkg}{2} = \frac{r h}{2},
\ee
where $Z$ is the center of the simply connected Lie group associated to $\fkg$, and we have used the identity
\be
\dim \fkg = r(h+1).
\ee

The Weyl vector is defined by
\be
\rho = \frac{1}{2} \sum_{\alpha \in \Delta_+} \alpha = \sum_{i=1}^r \omega_i,
\ee
and obeys
\be
(\rho, \rho) = \frac{h \dim \fkg}{12} = \frac{r h(h+1)}{12}.
\ee

Given a positive root $\alpha \in \Delta_+$,  {we can expand it in} the simple root basis
\be
\alpha = \sum_{i=1}^r c_i \alpha_i, \qquad \operatorname{ht}(\alpha) = \sum_{i=1}^r c_i = (\alpha, \rho),
\ee
where $c_i \in \bZ_{\ge 0}$ and $\operatorname{ht}(\alpha)$ is the height of $\alpha$ (using $(\alpha_i, \rho) = 1$). The highest root $\theta \in \Delta_+$ is the unique root of maximal height.  {It is} also the highest weight of the adjoint representation and satisfies
\be
\operatorname{ht}(\theta) = (\theta, \rho) = h - 1, \qquad (\theta, \theta) = 2,
\ee
where $h$ is the Coxeter number of $\fkg$ (equal to the dual Coxeter number $h^\vee$ since $\fkg$ is  {simply laced}). The expansion coefficients in $\theta = \sum_{i=1}^r a_i \alpha_i$ are the (Kac) marks of $\fkg$, which satisfy $h = 1 + \sum_{i=1}^r a_i$.

We also have the following Weyl denominator identity:
\be\label{WeylDeId}
\sum_{w\in W}\det(w)\,e^{2\pi i(w\rho,x)}
     = \prod_{\alpha\in\Delta_+}\!\bigl(e^{\pi i(\alpha,x)}-e^{-\pi i(\alpha,x)}\bigr)
 = e^{ 2 \pi i(\rho,x)} \prod_{\alpha\in\Delta_+}\!\bigl(1-e^{-2\pi i(\alpha,x)}\bigr).
\ee

Another useful formula is the Weyl character formula: \footnote{We use the additive notation $\chi_\lambda(x)$ and multiplicative notation $\chi_\lambda(X)$ with $X=e^{2\pi i x}$ interchangeably.  {At a singular point}, the quotient is understood by continuity.}
\be
\label{WeylchFm}
\chi_\lambda(x) = \frac{\sum_{w \in W} \det(w)\, e^{2\pi i(w(\lambda + \rho),\, x)}}{\sum_{w\in W}\det(w)\,e^{2\pi i(w\rho,x)}},
\qquad
\chi_\lambda(0) = \dim V_\lambda = \prod_{\alpha \in \Delta_+} \frac{(\lambda + \rho, \alpha)}{(\rho, \alpha)}.
\ee

In the next subsection, we realize the simple roots explicitly by embedding them into Euclidean space with  {an orthonormal basis satisfying} $(e_i, e_j) = \delta_{ij}$.

\bigskip

\tikzset{
  dynkin/.style={
    circle,
    draw=black,
    fill=white,
    thick,
    inner sep=0pt,
    minimum size=6pt
  },
  dynkin line/.style={thick},
  dynkin label/.style={font=\small}
}

\subsection{Detailed properties for ADE}

\subsubsection{\texorpdfstring{\(\fkg = A_{N-1}\)}{g = AN-1}}
The simple roots are
\be
\alpha_i = e_i - e_{i+1}, \qquad (1 \le i \le N-1).
\ee
The fundamental weights are
\be
\omega_j = e_1 + \dots + e_j - \frac{j}{N}(e_1 + \dots + e_N), \qquad (1 \le j \le N-1).
\ee
The Weyl vector and highest root are
\be
\rho = \frac{1}{2} \sum_{\alpha \in \Delta_+} \alpha = \left( \frac{N-1}{2}, \frac{N-3}{2}, \dots, \frac{1-N}{2} \right) = \sum_{i=1}^N \left( \frac{N+1}{2} - i \right) e_i,
\ee
\be
\theta = \alpha_1 + \alpha_2 + \dots + \alpha_{N-1} = \omega_1 + \omega_{N-1} = e_1 - e_N,
\ee
where for $N=2$ ($A_1$) this reads $\theta = \alpha_1 = 2\omega_1 = e_1 - e_2$.

The root system and positive roots are
\be
\Delta = \big\{ e_i - e_j \mid 1 \le i , j \le N, i \neq   j \big\}, \qquad
\Delta_+ = \big\{ e_i - e_j \mid 1 \le i < j \le N \big\}.
\ee
The Dynkin diagram and Cartan matrix are
\be
\begin{tikzpicture}[baseline=(current bounding box.center), x=1.0cm, y=1.0cm]
  \node[dynkin, label={[dynkin label]below:$1$}] (1) at (0,0) {};
  \node[dynkin, label={[dynkin label]below:$2$}] (2) at (1,0) {};
  \node[inner sep=4pt] (dots) at (2,0) {$\cdots$};
  \node[dynkin, label={[dynkin label]below:$N-2$}] (n2) at (3,0) {};
  \node[dynkin, label={[dynkin label]below:$N-1$}] (n1) at (4,0) {};
  \draw[dynkin line] (1) -- (2) -- (dots) -- (n2) -- (n1);
\end{tikzpicture}
\qquad
C_{A_{N-1}} =
\begin{pmatrix}
 2 & -1 & 0 & \cdots & 0 & 0 \\
-1 & 2 & -1 & \cdots & 0 & 0 \\
 0 & -1 & 2 & \cdots & 0 & 0 \\
 \vdots & \vdots & \vdots & \ddots & \vdots & \vdots \\
 0 & 0 & 0 & \cdots & 2 & -1 \\
 0 & 0 & 0 & \cdots & -1 & 2
\end{pmatrix}.
\ee

\subsubsection{\texorpdfstring{\(\fkg = D_K\)}{g = DK} }
 For $K\geq 4$, the simple roots are
\be
\alpha_i = e_i - e_{i+1}, \qquad (1 \le i \le K-1), \qquad
\alpha_K = e_{K-1} + e_K.
\ee
The fundamental weights are
\beqn
\omega_j &=& e_1 + \dots + e_j, \quad (1 \le j \le K-2), \\
\omega_{K-1} &=& \frac{1}{2}(e_1 + \dots + e_{K-1} - e_K), \qquad
\omega_K = \frac{1}{2}(e_1 + \dots + e_K).
\eeqn
The Weyl vector and highest root are
\be
\rho = \frac{1}{2} \sum_{\alpha \in \Delta_+} \alpha = (K-1, K-2, \dots, 1, 0) = \sum_{i=1}^{K-1} (K-i)e_i,
\ee
\be
\theta = \alpha_1 + 2\alpha_2 + \dots + 2\alpha_{K-2} + \alpha_{K-1} + \alpha_K = \omega_2 = e_1 + e_2.
\ee
The root system and positive roots are
\be
\Delta = \big\{ \pm e_i \pm e_j \mid 1 \le i < j \le K \big\}, \qquad
\Delta_+ = \big\{ e_i - e_j, \; e_i + e_j \mid 1 \le i < j \le K \big\}.
\ee
The Dynkin diagram and Cartan matrix are
\be
\begin{tikzpicture}[baseline=(current bounding box.center), x=1.0cm, y=1.0cm]
  \node[dynkin, label={[dynkin label]below:$1$}] (1) at (0,0) {};
  \node[dynkin, label={[dynkin label]below:$2$}] (2) at (1,0) {};
  \node[inner sep=4pt] (dots) at (2,0) {$\cdots$};
  \node[dynkin, label={[dynkin label]below:$\scriptstyle K-3$}] (k3) at (3,0) {};
  \node[dynkin, label={[dynkin label, xshift=-5pt]below:$\scriptstyle K-2$}] (k2) at (4,0) {};
  \node[dynkin, label={[dynkin label]right:$\scriptstyle K-1$}] (k1) at (4.8,0.65) {};
  \node[dynkin, label={[dynkin label]right:$\scriptstyle K$}] (k) at (4.8,-0.65) {};
  \draw[dynkin line] (1) -- (2) -- (dots) -- (k3) -- (k2);
  \draw[dynkin line] (k2) -- (k1);
  \draw[dynkin line] (k2) -- (k);
\end{tikzpicture}
\qquad
C_{D_K} =
\begin{pmatrix}
 2 & -1 & 0 & \cdots & 0 & 0 & 0 \\
-1 & 2 & -1 & \cdots & 0 & 0 & 0 \\
 0 & -1 & 2 & \cdots & 0 & 0 & 0 \\
 \vdots & \vdots & \vdots & \ddots & \vdots & \vdots & \vdots \\
 0 & 0 & 0 & \cdots & 2 & -1 & -1 \\
 0 & 0 & 0 & \cdots & -1 & 2 & 0 \\
 0 & 0 & 0 & \cdots & -1 & 0 & 2
\end{pmatrix}.
\ee

\subsubsection{\texorpdfstring{\(\fkg = E_6\)}{g = E6}}
 We realize $E_6$ in the subspace $x_6=x_7=-x_8$ of $\mathbb R^8$. The simple roots are
\beqn
\alpha_1 &=& \frac{1}{2}(e_1 - e_2 - e_3 - e_4 - e_5 - e_6 - e_7 + e_8), \\
\alpha_2 &=& e_1 + e_2, \qquad
\alpha_3 = e_2 - e_1, \qquad
\alpha_4 = e_3 - e_2, \\
\alpha_5 &=& e_4 - e_3, \qquad
\alpha_6 = e_5 - e_4.
\eeqn
 
The fundamental weights are
\beqn
\omega_1 &=& \frac{2}{3}(e_8 - e_7 - e_6), \\
\omega_2 &=& \frac{1}{2}(e_1 + e_2 + e_3 + e_4 + e_5 - e_6 - e_7 + e_8), \\
\omega_3 &=& \frac{1}{2}(-e_1 + e_2 + e_3 + e_4 + e_5) + \frac{5}{6}(e_8 - e_7 - e_6), \\
\omega_4 &=& e_3 + e_4 + e_5 + (e_8 - e_7 - e_6), \\
\omega_5 &=& e_4 + e_5 + \frac{2}{3}(e_8 - e_7 - e_6), \\
\omega_6 &=& e_5 + \frac{1}{3}(e_8 - e_7 - e_6).
\eeqn
The Weyl vector and highest root are
\beqn
\rho &=& \sum_{i=1}^6 \omega_i = (0, 1, 2, 3, 4, -4, -4, 4),
\\
\theta &=& \alpha_1 + 2\alpha_2 + 2\alpha_3 + 3\alpha_4 + 2\alpha_5 + \alpha_6 = \omega_2\nonumber \\ &=& \frac{1}{2}(e_1 + e_2 + e_3 + e_4 + e_5 - e_6 - e_7 + e_8).
\eeqn
The root system and positive roots are
\beqn
\Delta(E_6) &=& \big\{ \pm e_i \pm e_j \mid 1 \le i < j \le 5 \big\} \nonumber \\
&& \quad \cup \Big\{ \pm \tfrac{1}{2}(e_8 - e_7 - e_6 \pm e_1 \pm e_2 \pm e_3 \pm e_4 \pm e_5) \;\Big|\nonumber \\[-2pt]&& \hspace{6em} \text{even number of minus signs among } e_1,\dots,e_5 \Big\}, \\
\Delta_+(E_6) &=& \big\{ e_j \pm e_i \mid 1 \le i < j \le 5 \big\} \nonumber \\
&& \quad \cup \Big\{ \tfrac{1}{2}(e_8 - e_7 - e_6 \pm e_1 \pm e_2 \pm e_3 \pm e_4 \pm e_5) \;\Big|\nonumber \\[-2pt]&& \hspace{6em} \text{even number of minus signs among } e_1,\dots,e_5 \Big\}.
\eeqn
The Dynkin diagram and Cartan matrix are
\be
\begin{tikzpicture}[baseline=(current bounding box.center), x=0.9cm, y=0.9cm]
  \node[dynkin, label={[dynkin label]below:$1$}] (1) at (0,0) {};
  \node[dynkin, label={[dynkin label]below:$3$}] (3) at (1,0) {};
  \node[dynkin, label={[dynkin label]below:$4$}] (4) at (2,0) {};
  \node[dynkin, label={[dynkin label]below:$5$}] (5) at (3,0) {};
  \node[dynkin, label={[dynkin label]below:$6$}] (6) at (4,0) {};
  \node[dynkin, label={[dynkin label]above:$2$}] (2) at (2,1) {};
  \draw[dynkin line] (1) -- (3) -- (4) -- (5) -- (6);
  \draw[dynkin line] (4) -- (2);
\end{tikzpicture}
\qquad\qquad
C_{E_6} =
\begin{pmatrix}
 2 & 0 & -1 & 0 & 0 & 0 \\
 0 & 2 & 0 & -1 & 0 & 0 \\
-1 & 0 & 2 & -1 & 0 & 0 \\
 0 & -1 & -1 & 2 & -1 & 0 \\
 0 & 0 & 0 & -1 & 2 & -1 \\
 0 & 0 & 0 & 0 & -1 & 2
\end{pmatrix}.
\ee

\subsubsection{\texorpdfstring{\(\fkg = E_7\)}{g = E7}}
 We realize $E_7$ in the subspace $x_7+x_8=0$ of $\mathbb R^8$. The simple roots are
\beqn
\alpha_1 &=& \frac{1}{2}(e_1 - e_2 - e_3 - e_4 - e_5 - e_6 - e_7 + e_8), \\
\alpha_2 &=& e_1 + e_2, \qquad
\alpha_3 = e_2 - e_1, \qquad
\alpha_4 = e_3 - e_2, \\
\alpha_5 &=& e_4 - e_3, \qquad
\alpha_6 = e_5 - e_4, \qquad
\alpha_7 = e_6 - e_5.
\eeqn
 The fundamental weights are
\beqn
\omega_1 &=& e_8 - e_7, \\
\omega_2 &=& \frac{1}{2}(e_1 + e_2 + e_3 + e_4 + e_5 + e_6) + (e_8 - e_7), \\
\omega_3 &=& \frac{1}{2}(-e_1 + e_2 + e_3 + e_4 + e_5 + e_6) + \frac{3}{2}(e_8 - e_7), \\
\omega_4 &=& e_3 + e_4 + e_5 + e_6 + 2(e_8 - e_7), \\
\omega_5 &=& e_4 + e_5 + e_6 + \frac{3}{2}(e_8 - e_7), \\
\omega_6 &=& e_5 + e_6 + (e_8 - e_7), \\
\omega_7 &=& e_6 + \frac{1}{2}(e_8 - e_7).
\eeqn
The Weyl vector and highest root are
\beqn
\rho &=& \sum_{i=1}^7 \omega_i = \left(0, 1, 2, 3, 4, 5, -\frac{17}{2}, \frac{17}{2}\right),
\\
\theta &=& 2\alpha_1 + 2\alpha_2 + 3\alpha_3 + 4\alpha_4 + 3\alpha_5 + 2\alpha_6 + \alpha_7 = \omega_1 = e_8 - e_7.
\eeqn
The root system and positive roots are\footnote{Equivalently, the parity condition on the half-integer roots requires an even total number of minus signs across all eight coordinates $e_1, \dots, e_8$.}
\beqn
\Delta(E_7) &=& \big\{ \pm e_i \pm e_j \mid 1 \le i < j \le 6 \big\}
\cup \big\{ \pm(e_8 - e_7) \big\} \nonumber \\
&& \quad \cup \Big\{ \tfrac{1}{2}(\pm e_1 \pm \dots \pm e_6 \pm (e_8 - e_7)) \;\Big|\nonumber \\[-2pt]&& \hspace{6em} \text{odd number of minus signs among } e_1,\dots,e_6 \Big\}, \\
\Delta_+(E_7) &=& \big\{ e_j \pm e_i \mid 1 \le i < j \le 6 \big\}
\cup \big\{ e_8 - e_7 \big\} \nonumber \\
&& \quad \cup \Big\{ \tfrac{1}{2}(\pm e_1 \pm \dots \pm e_6 + e_8 - e_7) \;\Big|\nonumber \\[-2pt]&& \hspace{6em} \text{odd number of minus signs among } e_1,\dots,e_6 \Big\}.
\eeqn
The Dynkin diagram and Cartan matrix are
\be
\begin{tikzpicture}[baseline=(current bounding box.center), x=0.9cm, y=0.9cm]
  \node[dynkin, label={[dynkin label]below:$1$}] (1) at (0,0) {};
  \node[dynkin, label={[dynkin label]below:$3$}] (3) at (1,0) {};
  \node[dynkin, label={[dynkin label]below:$4$}] (4) at (2,0) {};
  \node[dynkin, label={[dynkin label]below:$5$}] (5) at (3,0) {};
  \node[dynkin, label={[dynkin label]below:$6$}] (6) at (4,0) {};
  \node[dynkin, label={[dynkin label]below:$7$}] (7) at (5,0) {};
  \node[dynkin, label={[dynkin label]above:$2$}] (2) at (2,1) {};
  \draw[dynkin line] (1) -- (3) -- (4) -- (5) -- (6) -- (7);
  \draw[dynkin line] (4) -- (2);
\end{tikzpicture}
\qquad\qquad
C_{E_7} =
\begin{pmatrix}
 2 & 0 & -1 & 0 & 0 & 0 & 0 \\
 0 & 2 & 0 & -1 & 0 & 0 & 0 \\
-1 & 0 & 2 & -1 & 0 & 0 & 0 \\
 0 & -1 & -1 & 2 & -1 & 0 & 0 \\
 0 & 0 & 0 & -1 & 2 & -1 & 0 \\
 0 & 0 & 0 & 0 & -1 & 2 & -1 \\
 0 & 0 & 0 & 0 & 0 & -1 & 2
\end{pmatrix}.
\ee

\subsubsection{\texorpdfstring{\(\fkg = E_8\)}{g = E8}}
The root system lives in $\mathbb{R}^8$ and consists of the $D_8$ roots together with the half-integer spinor weights. The simple roots are
\beqn
\alpha_1 &=& \frac{1}{2}(e_1 - e_2 - e_3 - e_4 - e_5 - e_6 - e_7 + e_8), \\
\alpha_2 &=& e_1 + e_2, \qquad
\alpha_3 = e_2 - e_1, \qquad
\alpha_4 = e_3 - e_2, \\
\alpha_5 &=& e_4 - e_3, \qquad
\alpha_6 = e_5 - e_4, \qquad
\alpha_7 = e_6 - e_5, \qquad
\alpha_8 = e_7 - e_6.
\eeqn
 The fundamental weights are
\begingroup\setlength{\arraycolsep}{2pt}\medmuskip=2mu\thickmuskip=3mu\relax
\beqn
\omega_1 &=& 2e_8, \qquad
\omega_2 = \frac{1}{2}(e_1 + e_2 + e_3 + e_4 + e_5 + e_6 + e_7 + 5e_8), \\
\omega_3 &=& \frac{1}{2}(-e_1 + e_2 + e_3 + e_4 + e_5 + e_6 + e_7 + 7e_8), \quad
\omega_4 = e_3 + e_4 + e_5 + e_6 + e_7 + 5e_8, \\
\omega_5 &=& e_4 + e_5 + e_6 + e_7 + 4e_8, \qquad
\omega_6 = e_5 + e_6 + e_7 + 3e_8, \\
\omega_7 &=& e_6 + e_7 + 2e_8, \qquad
\omega_8 = e_7 + e_8.
\eeqn\endgroup
The Weyl vector and highest root are
\beqn
\rho &=&\sum_{i=1}^8 \omega_i = (0, 1, 2, 3, 4, 5, 6, 23),
\\
\theta &=& 2\alpha_1 + 3\alpha_2 + 4\alpha_3 + 6\alpha_4 + 5\alpha_5 + 4\alpha_6 + 3\alpha_7 + 2\alpha_8 = \omega_8 = e_7 + e_8.
\eeqn
The root system and positive roots are
\begingroup\setlength{\arraycolsep}{2pt}\medmuskip=2mu\thickmuskip=3mu\relax
\beqn
\Delta(E_8) &=& \big\{ \pm e_i \pm e_j \mid 1 \le i < j \le 8 \big\}
\nonumber \\&& \quad \cup \Big\{ \tfrac{1}{2}(\pm e_1 \pm e_2 \pm \dots \pm e_8) \;\Big|\; \text{even number of minus signs} \Big\}, \\
\Delta_+(E_8) &=& \big\{ e_j \pm e_i \mid 1 \le i < j \le 8 \big\}
\nonumber \\&& \quad \cup \Big\{ \tfrac{1}{2}(\pm e_1 \pm e_2 \pm \dots \pm e_7 + e_8) \;\Big|\; \text{even number of minus signs} \Big\}.
\eeqn\endgroup
The Dynkin diagram and Cartan matrix are
\be
\begin{tikzpicture}[baseline=(current bounding box.center), x=0.85cm, y=0.85cm]
  \node[dynkin, label={[dynkin label]below:$1$}] (1) at (0,0) {};
  \node[dynkin, label={[dynkin label]below:$3$}] (3) at (1,0) {};
  \node[dynkin, label={[dynkin label]below:$4$}] (4) at (2,0) {};
  \node[dynkin, label={[dynkin label]below:$5$}] (5) at (3,0) {};
  \node[dynkin, label={[dynkin label]below:$6$}] (6) at (4,0) {};
  \node[dynkin, label={[dynkin label]below:$7$}] (7) at (5,0) {};
  \node[dynkin, label={[dynkin label]below:$8$}] (8) at (6,0) {};
  \node[dynkin, label={[dynkin label]above:$2$}] (2) at (2,1) {};
  \draw[dynkin line] (1) -- (3) -- (4) -- (5) -- (6) -- (7) -- (8);
  \draw[dynkin line] (4) -- (2);
\end{tikzpicture}
\qquad\quad
C_{E_8} =
\begin{pmatrix}
 2 & 0 & -1 & 0 & 0 & 0 & 0 & 0 \\
 0 & 2 & 0 & -1 & 0 & 0 & 0 & 0 \\
-1 & 0 & 2 & -1 & 0 & 0 & 0 & 0 \\
 0 & -1 & -1 & 2 & -1 & 0 & 0 & 0 \\
 0 & 0 & 0 & -1 & 2 & -1 & 0 & 0 \\
 0 & 0 & 0 & 0 & -1 & 2 & -1 & 0 \\
 0 & 0 & 0 & 0 & 0 & -1 & 2 & -1 \\
 0 & 0 & 0 & 0 & 0 & 0 & -1 & 2
\end{pmatrix}.
\ee

\section{{High-temperature} limit of characters }\label{CardyChar}

 In this appendix, we study the  {asymptotic behavior} of the higher-rank doublet supercharacter \eqref{eq:ade-super-series}  {in} the high-temperature limit as $q\to1^-$.

Following the convention in Appendix~\ref{Liealgs}, we use \(P,Q,W,\rho\) for the weight lattice, root lattice, Weyl group and Weyl vector of a simple ADE Lie algebra $\fkg $ of rank \(r\). We normalize roots to have squared length \(2\), and  {take an integer} \(p\ge2\) with \(p(P,P)\subseteq\mathbb Z\).

For later convenience, we use the following notation
\be
 D(\eta)=\prod_{\alpha>0}(\eta,\alpha),\qquad
 A_p=\frac{(p-1)^2\norm{\rho}^2}{2p},\qquad
 \eps(\lambda)=(-1)^{p\norm{\lambda}^2}.
\ee

Now we introduce
\be
 \chi_{\cA(\fkg,p)}(q)
 %=\frac{1}{(q;q)_\infty^{\,r}}
% \sum_{\lambda\in P_+}\epsilon(\lambda)\,\dim V_\lambda\,q^{h_{p,\lambda}}
% \prod_{\alpha>0}(1-q^{(\lambda+\rho,\alpha)})
 =\frac{q^{-A_p}}{(q;q)_\infty^{\,r}D(\rho)}
 \sum_{\eta\in P}\eps(\eta-\rho)\,D(\eta)\,
 q^{\frac p2\norm{\eta-\rho/p}^2}.
 \label{eq:lattice}
\ee
 Below, we show that this is equivalent to \eqref{eq:ade-super-series} for any allowed $p$.
To prove this, we start with the right-hand side of \eqref{eq:lattice}. Every regular Weyl orbit has a unique dominant representative \(\eta_+=\lambda+\rho\), with \(\lambda\in P_+\). Weights on the walls have \(D(\eta)=0\). The sign in the summand obeys $\eps(w\eta_+-\rho)=\eps(\eta_+-\rho)=\eps(\lambda)$ since $w\eta_+-\eta_+\in Q$ and $\eps$ factors through $P/Q$.
The summation over $\eta \in P$ is thus equivalent to  {a sum over} $\lambda\in P_+$  {followed by a sum over each Weyl orbit}.
Using \(D(w\eta_+)=\det(w)D(\eta_+)\), the orbit sum reduces to the Weyl denominator
\be
 \sum_{w\in W}\det(w)\,q^{(\eta_+-w\eta_+,\rho)}
       =\prod_{\alpha>0}(1-q^{(\eta_+,\alpha)}).
\ee
For the remaining exponent, the subtraction of \(A_p\) gives
\be
 \frac p2\|\lambda+\rho-\rho/p\|^2-A_p
 =\frac p2\|\lambda\|^2+(p-1)(\rho,\lambda)= h_{p,\lambda}.
\ee
 
The Weyl dimension formula \(D(\lambda+\rho)/D(\rho)=\dim V_\lambda\) then gives
\be
 \chi_{\cA(\fkg,p)}(q)=\frac{1}{(q;q)_\infty^{\,r}}
 \sum_{\lambda\in P_+} {\eps(\lambda)}\,\dim V_\lambda\,q^{h_{p,\lambda}}
 \prod_{\alpha>0}(1-q^{(\lambda+\rho,\alpha)}).
 \ee
 This recovers \eqref{eq:ade-super-series}. The special insertion in \eqref{chiWgp} is not needed for this argument.

 %{The pairing $(x,y)\bmod\mathbb Z$ on $P/Q$ is perfect because $P^*=Q$.
  Since $p(P,P)\subset\mathbb Z$ and $Q$ is even, $\eps$ is a character of $P/Q$. We choose a shortest dominant representative $\mu$ of the corresponding class, so that
\be\label{epsmu}
\eps(\lambda)=(-1)^{p(\lambda,\lambda)}=e^{2\pi i(\mu,\lambda)}.
\ee
 For every $\alpha\in\Delta_+$, the weight $\mu-\alpha$ lies in the same coset of $P/Q$. The minimal-norm condition implies that
\be
0\le \|\mu-\alpha\|^2-\|\mu\|^2=2-2(\mu,\alpha).
\ee
 Dominance and integrality imply $(\mu,\alpha)\in\{0,1\}$, so $\mu$ is zero or a minuscule dominant  {weight}. Each class of $P/Q$ has a unique such dominant representative, as one sees by reducing the fundamental weights with mark one modulo $Q$. Since $\eps^2=1$, we have $2\mu\in Q$.
 Moreover, we have $-w_0\mu=\mu$, because $-w_0\mu$ is also dominant and belongs to the same class, where $w_0$ is the longest element of the Weyl group.
 We give the explicit representative in each ADE case in Table~\ref{ADEasym2}.

 {Equation} \eqref{epsmu} allows us to rewrite \eqref{eq:lattice} as follows:
\beqn
  \chi_{\cA(\fkg,p)}(q)&=& \frac{q^{-A_p}}{(q;q)_\infty^{\,r}D(\rho)}
 \sum_{\eta\in P}e^{2\pi i(\mu, \eta-\rho)}\,D(\eta)\,
 q^{\frac p2\norm{\eta-\rho/p}^2}\nonumber \\
 &=& \frac{q^{-A_p}e^{2\pi i(\mu, - \rho)}}{(q;q)_\infty^{\,r}D(\rho)}
 \sum_{\eta\in P}e^{2\pi i(\mu, \eta )}\,D(\eta)\,
 q^{\frac p2\norm{\eta-\rho/p}^2}.
  \label{eq:lattice-phase}
\eeqn

  For later convenience, we set
\be
q=e^{-\beta},\qquad y =2\pi/\beta,\qquad N=|\Delta_+|,\qquad d=r+2N=\dim\g,\qquad K=\sqrt{|P/Q|}\,p^{-d/2}.
\ee

 To study the asymptotic behavior in the limit $q\to1 $, we use Poisson summation on the lattice $P$.
 In particular, we will use the following identity \cite[Ch.~VII, Corollary~2.6]{sw}
  \be\label{ftsieq}
 \sum_{\eta \in P} f(\eta + \alpha)\, e^{2\pi i ( \eta, \mu )} = \frac{1}{\operatorname{vol}(P)} \sum_{\nu \in P^*} \hat{f}(\nu - \mu)\, e^{2\pi i ( \alpha, \nu - \mu )},
 \ee
where $f,\hat f$ are  {related by the Fourier transform}
\be
 \hat{f}(\nu) = \int_{\bR^r} f(\eta)\, e^{-2\pi i ( \eta, \nu )}\, d\eta, \qquad f(\eta) = \int_{\bR^r} \hat{f}(\nu)\, e^{2\pi i ( \eta, \nu )}\, d\nu.
  \ee

  In our problem, we have

\be
f(\eta)=%e^{2\pi i(\mu, \eta )}\,
D(\eta)\,
 q^{\frac p2\norm{\eta-\rho/p}^2},
\ee
and its Fourier transform is
\beqn
 \hat{f}(\nu) &=& \int_{\mathbb{R}^r} D(\eta)\,e^{-\frac{p\beta}{2}\norm{\eta-\rho/p}^2}
   e^{-2\pi i(\nu,\eta)}\,d\eta
   \label{eq:eq:fourier21}
   \\
             % \\[-1pt] && \hspace{10mm}
 &=& \left(\frac{2\pi}{p\beta}\right)^{r/2}p^{-N}e^{-2\pi^2\|\nu\|^2/(p\beta)}e^{-2\pi i(\nu,\rho)/p}D\!\left(\rho-\frac{2\pi i}{\beta}\nu\right).
 \label{eq:eq:fourier22}
\eeqn
The second equality can be proved using
Hecke's identity for a homogeneous harmonic polynomial \(H\)
\footnote{Being a homogeneous harmonic polynomial, $H$ satisfies $H(tx)=t^NH(x)$ and $\Delta H=0$, where $N$ is the degree of $H$ and $\Delta$ is the Laplacian.}
\cite[Ch.~IV, Theorem~3.4]{sw}
\be
 \int_{\mathbb R^r} H(x)e^{-a\|x\|^2/2+(b,x)}\,dx
 =\left(\frac{2\pi}{a}\right)^{r/2}
 e^{(b,b)/(2a)}H(b/a),\qquad a>0 ,
\ee
  {where analytic continuation allows us to take} $b$ complex in general.
In our case, the Weyl discriminant $D$ is indeed harmonic \cite[Theorem A.1]{decelles} \footnote{For example, consider $\fkg=A_2$ with orthonormal coordinates $(u,v)$ in the root plane.
The two simple roots can be chosen to be \((1,\sqrt{3})/\sqrt{2}\) and
\((1,-\sqrt{3})/\sqrt{2}\). Then  {we find that}
$
 D(u,v)=\frac{u+\sqrt{3}v}{\sqrt{2}}\,
         \frac{u-\sqrt{3}v}{\sqrt{2}}\,(\sqrt{2}u)
       =\frac{u^3-3uv^2}{\sqrt{2}}.
$
One can then verify that this is indeed homogeneous and harmonic because \(D(tu,tv)=t^3D(u,v)\)  {and}
$\Delta D= \partial_u^2 D+ \partial_v^2 D=0.$
}. 
Expanding the square in \eqref{eq:eq:fourier21} gives \(a=p\beta\),
\(b=\beta\rho-2\pi i\nu\), and a constant term
\(-\beta\|\rho\|^2/(2p)\). Thus

\be
  \frac{(b,b)}{2p\beta}-\frac{\beta\|\rho\|^2}{2p}=-\frac{2\pi^2\|\nu\|^2}{p\beta}-\frac{2\pi i(\nu,\rho)}p,\qquad \frac ba=\frac{\rho-iy\nu}{p}.
\ee
Since \(D\) is homogeneous of degree \(N\), we also have
\( D(\frac{b}{a})=p^{-N}D(\rho-i y\nu)\). This then establishes \eqref{eq:eq:fourier22}.

Using the identity in \eqref{ftsieq},
 \eqref{eq:lattice} can thus be rewritten as
\beqn
  \chi_{\cA(\fkg,p)}(e^{-\beta})&= &
 \frac{q^{-A_p}e^{2\pi i(\mu, - \rho)}}{(q;q)_\infty^{\,r}D(\rho)} \frac{1}{\operatorname{vol}(P)} \sum_{\nu ' \in P^*} \hat{f}(\nu ' - \mu)
 \\&= &
  \frac{e^{\beta A_p}K y^{r/2}}{(q;q)_\infty^{\,r}}\frac{e^{-2\pi i(\mu,\rho)}}{D(\rho)}
 \sum_{\nu\in Q+\mu}
 e^{-2\pi^2\norm{\nu}^2/(p\beta)}
 e^{2\pi i(\nu,\rho)/p}D(\rho+i y\nu),
\qquad \label{eqsfsdchi}
\eeqn 
where we have used $\nu=\mu-\nu'$, \(P^*=Q\) and \(\operatorname{vol}(P)^{-1}= \sqrt{|P/Q|}\) due to
$
\operatorname{vol}(P)\operatorname{vol}(Q) =1,
 \operatorname{vol}(Q)/\operatorname{vol}(P) =|P/Q|.
$

 {We next determine} the asymptotic behavior of \eqref{eqsfsdchi} in the limit $\beta \to 0$.
Since $ \nu=\mu+\alpha$, $\alpha\in Q$, we have

\be
0 \le \Vert \mu + \alpha\Vert ^2 - \Vert \mu\Vert ^2 = \Vert \alpha\Vert ^2 + 2(\mu,\alpha) \in 2 \bZ,
%= \Vert{}\alpha\Vert{}^2\bigl(1+ \langle \mu, \alpha \rangle\bigr).
\ee
where the first inequality follows from the minimal-norm choice of $\mu$ and we use the fact that $Q$ is an even lattice.
 Equality holds precisely when $\mu+\alpha\in W\mu$; the difference $\alpha$ need not be a single positive root.
Every vector $v\in W\mu$ has the same minimal norm $\|v\|^2=\|\mu\|^2$, while every
non-minimal vector $v\in(Q+\mu)\setminus W\mu$ satisfies $\|v\|^2\ge\|\mu\|^2+2$.

The dominant contribution in the limit $\beta \to 0$ thus comes from the summation over $W\mu$:
 \be
   \chi_{\cA(\fkg,p)} (e^{-\beta})
 =\frac{e^{\beta A_p}K y^{r/2}}{(q;q)_\infty^r}\,e^{-2\pi^2\|\mu\|^2/(p\beta)}\left[R_\mu(y)+\cdots\right],
 \ee
where the dots represent exponentially suppressed terms, and
\be
R_\mu(y):=e^{-2\pi i(\mu,\rho)}
 \sum_{v\in W\mu}e^{2\pi i(v,\rho)/p}\,
 \frac{D(\rho+i yv)}{D(\rho)}.
% \sim \frac{[2y\sin(\pi/p)]^M}{H}
\ee
We set
\be\label{BHM}
 B=\{\alpha>0:(\alpha,\mu)=1\},\qquad M=|B|=2(\mu,\rho),\qquad
 H=\prod_{\alpha\in B}(\alpha,\rho).
\ee
For fixed \(p\ge2\), as \(y\to+\infty\), we claim
\be
 {\displaystyle R_\mu(y)
 \sim \frac{[2y\sin(\pi/p)]^M}{H}.}
 \label{eq:orbit}
\ee
For \(\mu=0\), both sides equal one.  {We therefore assume below that} \(M>0\).
Note that the Weyl group permutes the pairs \(\{\alpha,-\alpha\}\), so for any
 $v\in W\mu$, there are exactly $M$ positive roots $\alpha$ with $(\alpha,v)=\pm1$. We thus  {split these roots according to the sign}:
\be
m_v=|\{\alpha\in \Delta_+| (\alpha, v)=1\}|,\qquad
M-m_v=|\{\alpha\in \Delta_+| (\alpha, v)=-1\}|.
\ee
Hence
\be
 2(v,\rho)=m_v-(M-m_v)=2m_v-M.
\ee
 If $m_v=M$, every positive root pairs nonnegatively with $v$. Thus $v$ is dominant and must equal $\mu$.
Writing \(\theta=\pi/p\), the binomial theorem gives
\be
 e^{2i\theta(v,\rho)} =e^{-i M\theta}(1+ e^{2i\theta }-1)^{m_v}
 =e^{-i M\theta}\sum_{j=0}^M
   \binom{m_v}{j}\bigl(e^{2i\theta}-1\bigr)^j .
\ee

As a result, we have
\beqn
 R_\mu(y)&=&
 %e^{-2\pi i(\mu,\rho)}
% \sum_{v\in W\mu}e^{2\theta i(v,\rho) }\,
% \frac{D(\rho+i yv)}{D(\rho)} =
    e^{-2\pi i(\mu,\rho)}e^{-iM\theta}\sum_{j=0}^M(e^{2i\theta}-1)^j\frac1{D(\rho)}\sum_{v\in W\mu}\binom{m_v}{j}D(\rho+iyv)
\\&=&
e^{-2\pi i(\mu,\rho)} e^{-i M\theta}\sum_{j=0}^M
 \bigl(e^{2i\theta}-1\bigr)^j
F_j(\rho, y),
\eeqn
 where
\be\label{fjxy}
 F_j(x,y)=\frac{1}{D(x)}\sum_{v\in W\mu}
 \binom{M/2+(v,x)}{j}D(x+i yv).
\ee
 The binomial coefficient here means the polynomial $\binom{z}{j}=z(z-1)\cdots(z-j+1)/j!$ for $j>0$, with $\binom{z}{0}=1$.    Let
\(N=\deg D\) and expand
\be
D(x)F_j(x,y)=\sum_{k=0}^M P_{j,k}(x)y^k.
\ee
Since \(D(x+iyv)\) is homogeneous of total degree \(N\), its \(y^k\) coefficient has degree \(N-k\) in \(x\). Hence
\be\label{Pdfs}
\deg_x P_{j,k}\le N-k+j.
\ee
 Reindexing $v$ by $wv$ in \eqref{fjxy} shows that the numerator is alternating in $x$: under $x\mapsto wx$ it acquires the factor $\det(w)$ and hence vanishes on every reflecting hyperplane.
This implies that \(P_{j,k}(x)\) is divisible by \(D(x)\), and $F_j$ is a polynomial in $x,y$. Therefore, $\deg_x DF_j \ge N$, which gives
\be
k>j\quad\Longrightarrow\quad
\deg_x P_{j,k}<N
\quad\Longrightarrow\quad P_{j,k}=0,
\ee
 {More precisely, each nonzero coefficient $P_{j,k}$ has degree at least $N$ because $D$ divides it. The   upper bound \eqref{Pdfs} forces every coefficient with $k>j$ to vanish.}
Consequently,
$
\deg_y F_j(x,y)\le j.
$

 Therefore for every \(j<M\), $\deg_y F_j(x,y)\le j<M$.
 At \(j=M\), \(\binom{m_v}{M}\) is nonzero only if $m_v=M$, which selects \(v=\mu\) alone. Hence
\be
 F_M(\rho,y)=\frac{D(\rho+i y\mu)}{D(\rho)}
 =\prod_{\alpha\in B}\left(1+\frac{i y}{(\alpha,\rho)}\right)
 =\frac{(i y)^M}{H}+O(y^{M-1}).
\ee
Since \(e^{-2\pi i(\mu,\rho)}=(-1)^M\) and
\(e^{-i\theta}(e^{2i\theta}-1)=2i\sin\theta\), we obtain
\be
 R_\mu(y)=(-1)^M(2i\sin\theta)^M\frac{(i y)^M}{H}+O(y^{M-1})
 =\frac{(2y\sin\theta)^M}{H}+O(y^{M-1}),
\ee
which proves \eqref{eq:orbit}.

 Using $(q;q)_\infty=y^{1/2}\exp[-\pi^2/(6\beta)+\beta/24](1+O(e^{-4\pi^2/\beta}))$  {together with} \eqref{eq:orbit},  {we obtain}
 \beqn
   \chi_{\cA(\fkg,p)} (e^{-\beta})
&\sim& \frac{e^{\beta A_p}K y^{r/2}}{(q;q)_\infty^r}\,e^{-2\pi^2\|\mu\|^2/(p\beta)}\, \frac{(2y\sin\theta)^M}{H}\nonumber \\
 & \sim&
 K\,\frac{[4\pi\sin(\pi/p)]^M}{H\,\beta^M}
 \exp\!\left[\frac{\pi^2}{6\beta}\left(r-\frac{12\norm{\mu}^2}{p}\right)\right].
 \label{chiCardy}
 \eeqn

 Let $p_{\mathrm{int}}=p_\fkg^{\min}$  {denote} the smallest positive multiplier making $P$ integral and $p_{\mathrm{even}}$  {the smallest one} making it even.
 When $p$ is divisible by $p_{\rm int}$ but not by $p_{\rm even}$, $\mu$ is nontrivial, while for \(p\) divisible by \(p_{\rm even}\), $\mu$ is trivial, implying \(\mu=0\), \(M=0\), \( H=1\). Table~\ref{ADEasym2} gives the explicit representatives.

\begin{table}[htbp]
\centering

\tablepadding{5pt}
\setlength{\tabcolsep}{4pt}
\begin{tabular}{|J|V V|V V V V|} % Added one more |V| for the new column
\hline
Type & \(p_{\mathrm{even}}\) & $\mu $ & \(p_{\mathrm{int}}=p_\fkg^{\min}\) & \(\mu\) & \(\|\mu\|^2\) & \(M\) \\
\hline
\(A_{n-1},\ n\) odd & \(n\) & 0 & \(n\) & --- & --- & --- \\
\(A_{n-1},\ n\) even & \(2n\) & 0 & \(n\) & \(\omega_{n/2}\) & \(n/4\) & \(n^2/4\) \\
\(D_r,\ r\equiv 0 \pmod{4}\) & \(2\) & 0 & \(2\) & --- & --- & --- \\
\(D_r,\ r\equiv 2 \pmod{4}\) & \(4\) & 0 & \(2\) & \(\omega_1\) & \(1\) & \(2r-2\) \\
\(D_r,\ r\) odd & \(8\) & 0 & \(4\) & \(\omega_1\) & \(1\) & \(2r-2\) \\
\(E_6\) & \(3\) & 0 & \(3\) & --- & --- & --- \\
\(E_7\) & \(4\) & 0 & \(2\) & \(\omega_7\) & \(3/2\) & \(27\) \\
\(E_8\) & \(1\) & 0 & \(1\) & --- & --- & --- \\
\hline
\end{tabular}
\caption{For $p\in p_{\mathrm{even}}\bZ$ we have $\mu=0$. The last three columns  {apply} only when $p\in p_{\mathrm{int}}\bZ\setminus p_{\mathrm{even}}\bZ$. A dash indicates that this set is empty.}
\label{ADEasym2}
\end{table}

Given any $\fkg$ and  {admissible} $p$, we have the corresponding $\mu$ from Table~\ref{ADEasym2}, which allows us to compute \eqref{BHM} explicitly.
This then determines the leading asymptotic behavior in \eqref{chiCardy}. The final result is given in Table~\ref{ADEasym}.

\section {The Hall--Littlewood limit of  {the} Macdonald formula}\label{HLlimits}

In this appendix, we want to compute the HL limit, $q\to 0$ with $t$ fixed, of the  {Macdonald sum in} \eqref{MacFcn}
\be\label{ScSzeta}
 \scS_{\zeta}^{(\fkg,p)}(q,t)=
\frac{1}{\prod_{d\in\mathrm{Cas}(\mathfrak g)}
(qt^{d-1};q)_\infty}
\sum_{\lambda\in P_+}
\epsilon_p(\lambda)
\left(q^{\lambda^2/2}t^{(\rho,\lambda)}\right)^p
\frac{
P_\lambda((t/q)^\zeta;q,t)
P_\lambda(t^\rho;q,t)}
{N_\lambda(q,t)}.
\ee
We consider  {the two cases} $\zeta=\sigma$ and $\zeta=\rho$.
Let $\eta$ be the dominant Weyl representative of $\zeta$, namely $\{\eta\}=W\zeta\cap P_+$. The principal specialization formula gives
\be
\frac{P_\lambda(t^\rho;q,t)}{N_\lambda(q,t)}
=
t^{-(\rho,\lambda)}
\prod_{\alpha>0}
\frac{(qt^{\rho_\alpha};q)_{\lambda_\alpha}}
     {(qt^{\rho_\alpha-1};q)_{\lambda_\alpha}}
     =t^{-(\rho,\lambda)}(1+O(q)).
\ee
Similarly
\be
P_\lambda((t/q)^\eta;q,t)
=
q^{-(\eta,\lambda)}
t^{(\eta,\lambda)}
\left(D_\lambda(t)+O(q)\right),
\ee
where $D_\lambda(t)$ is the leading-face coefficient. For $\eta=\rho$, the leading face consists of the highest weight alone, so $D_\lambda(t)=1$. Therefore the power of $q$ is now
\be
 E_p(\lambda)
=\frac{p}{2}(\lambda,\lambda)-(\eta,\lambda).
\ee

The Casimir prefactor tends to one. The leading contribution of \eqref{ScSzeta} is
\be\label{CSsfs}
 \scS_{\zeta}^{(\fkg,p)}(q,t)=
\frac{1}{\prod_{d\in\mathrm{Cas}(\mathfrak g)}
(qt^{d-1};q)_\infty}
\sum_{\lambda\in P_+}
\epsilon_p(\lambda)
q^{ E_p(\lambda)}
t^{( \eta+(p-1)\rho,\lambda)}\Big( D_\lambda(t)
+O(q)\Big).
\ee

\subsection{{Case 1}: \texorpdfstring{$\zeta=\rho$}{zeta=rho}}

In the case of $\zeta=\rho$, we write the weight as $ \lambda=\sum_{i=1}^r n_i\omega_i$
with $ n_i\in\mathbb Z_{\geq0} $. Then
\be\label{eq:review-ep}
E_p(\lambda)= \frac p2\left\|
\lambda-\frac{\rho}{p}
\right\|^2
-\frac{\rho^2}{2p}
=
\sum_i n_i\left(
\frac p2 n_iG_{ii}-c_i
\right) +p\sum_{i<j}n_in_jG_{ij}.
\ee
 Here $C$ is the Cartan matrix, $G=C^{-1}$, and $c_i=(\rho,\omega_i)=\sum_jG_{ij}$.
Note that for an irreducible ADE root system, all entries of \(C^{-1}\) are strictly positive.

 \begin{table}[htbp]
\centering
\tablepadding{5pt}
\setlength{\arraycolsep}{2pt}
\(\displaystyle
\begin{array}{|M|M|M|M|M|M|M|}
\hline
 \mathfrak g & h & (\sfp_1,\ldots,\sfp_r) & \sfp_{\max} & \lambda & \lambda^2 & (\rho,\lambda) \\ \hline
A_n & n+1 & (n+1,\ldots,n+1) & n+1 & \omega_i,\ i=1,\ldots,n & \dfrac{i(n+1-i)}{n+1} & \dfrac{i(n+1-i)}2 \\ \hline
D_n & 2n-2 & \begin{array}{@{}c@{}} (2n-2,2n-3,\ldots,n+1, \\ 2n-2,2n-2) \end{array} & 2n-2 &
\begin{array}{@{}c@{}}\omega_1 \\[2pt] \omega_{n-1},\omega_n\vphantom{\dfrac{n}{4}}\end{array} &
\begin{array}{@{}c@{}} 1 \\[2pt] \dfrac{n}{4} \end{array} &
\begin{array}{@{}c@{}} n-1 \\[2pt] \dfrac{n(n-1)}{4}\end{array} \\ \hline
E_6 & 12 & (12,11,9,7,9,12) & 12 & \omega_1,\omega_6 & \dfrac{4}{3} & 8 \\ \hline
E_7 & 18 & (17,14,11,8,10,13,18) & 18 & \omega_7 & \dfrac{3}{2} & \dfrac{27}{2} \\ \hline
E_8 & 30 & (23,17,13,9,11,14,19,29) & 29 & \omega_8 & 2 & 29 \\ \hline
\end{array}
\)\par
\caption{{Data for the HL limit with $\zeta=\rho$}. Here $\lambda\ne0,\ E_{\sfp_{\max}}(\lambda)=0$. The $D_n$ row assumes $n\ge4$.}
\label{tab:combined-classification}
\end{table}

We introduce
\be\label{eq:review-pcrit}
 \sfp_i=\frac{2(\rho,\omega_i)}{\omega_i^2}
=\frac{2\sum_j G_{ij}}{G_{ii}}, \qquad
\sfp_{\max} =\max_i \sfp_i.
\ee
 Then we have
 \be
E_p(\lambda)
=
\frac 12\sum_i n_i G_{ii}\left(
 p n_i - \sfp_i
\right) +p\sum_{i<j}n_in_jG_{ij}.
\ee
As a result,
\begin{itemize}
\item If \(p>\sfp_{\max}\), then \(E_p(\lambda)>0\) for every nonzero dominant weight.
\item If \(p=\sfp_{\max}\), then the weights $\lambda \neq 0$ with $E_p(\lambda)=0$ are precisely the fundamental weights realizing the maximum in \eqref{eq:review-pcrit}.
\item If \(p<\sfp_{\max}\), at least one fundamental weight has negative $E_p(\lambda)$.
\end{itemize}

For $p\ge\sfp_{\max}$, the HL limit  of \eqref{CSsfs} is therefore given by the following expression 
\be
J_{(\mathfrak g,p)}^{\rho}(t)
=\lim_{q\to 0} {\scS_{\rho}^{(\fkg,p)}}(q,t)=
\begin{cases}
1,&p>\sfp_{\max},\\[3pt]
1+\displaystyle\sum_{ i: \sfp_i=\sfp_{\max}}
 \epsilon_p(\omega_i)
t^{ p(\rho, \omega_i)},& p=\sfp_{\max} .
\end{cases}
\ee

For each $\fkg$, we collect the data in Table~\ref{tab:combined-classification}.
This then allows us to obtain the following  {explicit results} for $p=\sfp_{\max}$
\beqn
A_n: \quad p = n+1,\qquad J ^{\rho}(t) &=& \sum_{i=0}^n(-1)^{i(n+1-i)}t^{\frac{(n+1)i(n+1-i)}2}, \\
D_n: \quad p = 2n-2,\qquad J ^{\rho}(t) &=& 1+t^{2(n-1)^2}+2(-1)^{\frac{n(n-1)}2}t^{\frac{n(n-1)^2}2}, \\[10pt]
E_6: \quad p = 12,\qquad J ^{\rho}(t) &=& 1+2t^{96}, \\[10pt]
E_7: \quad p = 18,\qquad J ^{\rho}(t) &=& 1-t^{243}, \\[10pt]
E_8: \quad p = 29,\qquad J ^{\rho}(t) &=& 1+t^{841}.
\eeqn

\bigskip
\subsection{{Case 2}: \texorpdfstring{$\zeta=\sigma$}{zeta=sigma}}
Now we consider the case $\zeta=\sigma$  {in} \eqref{sigmaweight}, whose dominant Weyl representative is  {denoted by} $\eta$ as before.
The precise weight for each $\fkg$ is given in Table~\ref{tabdatas2}, which always takes the form $\eta=\omega_k$  {for some} $k$.
\footnote{In type $A_{2k-2}$, the choice of $\sigma$  {has a sign ambiguity}. We choose the sign so that $\eta=\omega_k$ as in Table~\ref{tabdatas2}. The opposite sign gives $\omega_{k-1}$, which is related to $\omega_k$ by duality. Note that the two signs give the same final result. }

 Then we have the following inequality
\be
(\lambda,\lambda)\ge(\eta,\lambda),
\qquad \lambda\in P_+.
\ee
This inequality determines the sign of the leading exponent
\be
 E_p(\lambda)
=\frac{p}{2}(\lambda,\lambda)-(\eta,\lambda).
\ee
If $p>2$, then $E_p>0$ for all $\lambda\ne0$. 
%For $0<p<2$, we have $E_p(\eta)=(p/2-1)\|\eta\|^2<0$, leading to divergence in \eqref{CSsfs} in the limit $q\to 0$.   
Since we restrict to $p\ge 2$ in our VOAs, we next    just need to consider  $p=2$, which is the focus below.  \footnote{Our discussions below   only  concern  the formula \eqref{ScSzeta}, and we ignore the fact that $\cA(\fkg,p)$ is not a local VOA for $p=2$ and $\fkg= A_{n>1},D_{2k+1},E_6 $. } In this case, we have
\be\label{E2lamd}
E_2(\lambda)
=
\sum_i n_i(n_iG_{ii}-G_{ki})
+2\sum_{i<j}n_in_jG_{ij},
\ee
where $G$ is the  {inverse of the Cartan} matrix as before.
In particular, we have %$G_{ij}>0$ and
\be
G_{ij}>0, \qquad
G_{ii}\geq G_{ki}
\qquad\forall i,j.
\ee
 {The second inequality uses the specific node $k$ in Table~\ref{tabdatas2}, and can be verified case by case for all $\fkg$.

Therefore, every term in \eqref{E2lamd} is nonnegative. For $\lambda\ne0$, equality
is possible only when precisely one Dynkin label equals
one:
\be
E_2(\lambda)=0
\iff
\lambda=0
\quad\text{or}\quad
\lambda=\omega_i,\quad i\in S_{\mathfrak g},
\ee
where
\be
S_{\mathfrak g}
=
\{i\mid G_{ii}=G_{ki}\}.
\ee

 {We next evaluate} $D_\lambda(t)$ for $\lambda=\omega_i$. Let
\be
W_k=\langle r_i:i\in \{1,\ldots,r\}\setminus\{k\} \rangle,
\ee
where $r_i$ is the Weyl reflection  {in the simple root} $\alpha_i$, and $W_k$ is the stabilizer of $\omega_k$.}
Then
\be
 m_i:=D_{\omega_i}(t)
  =|W_k\cdot\omega_i| ,\qquad \qquad (i\in S_{\mathfrak g}),
\ee
which is independent of $t$. The corresponding  {data are} given in Table~\ref{tabdatas2}.

With all these data, we find the following expressions for the HL limit
\be
J_{\mathfrak g}^{\sigma}(t)
=\lim_{q\to 0} {\scS_{\sigma}^{(\fkg,2)}}(q,t)=
1+
\sum_{i\in S_{\mathfrak g}}
 m_i\, \epsilon_2(\omega_i)\,
t^{(\rho+\omega_k,\omega_i)}.
\label{ADEp2}
\ee

 \begin{table}[H]
\centering
\tablepadding{6pt}
\setlength{\arraycolsep}{2pt}
\(\displaystyle
\begin{array}{|M|M|M|M|M|M|M|}
\hline
\mathfrak g & \eta & (\eta,\eta) & S_{\mathfrak g} & D_{\omega_i} & (\rho+\eta,\omega_i) & \epsilon_2(\omega_i)\\ \hline
A_{2k-2} & \omega_k & \dfrac{k(k-1)}{2k-1} & \{k\} & 1 &
\dfrac{k(k-1)(2k+1)}{2(2k-1)} &
\displaystyle \exp\left( \frac{2\pi i k(k-1)}{2k-1} \right)\\
A_{2k-1} & \omega_k & \dfrac{k}{2} & \{k\} & 1 &
\dfrac{k(k+1)}{2} &
(-1)^k \\
D_{2k+1} & \omega_k & k & \{1,\ldots,k\} & \binom{k}{i} &
\dfrac{i( 4k+3-i)}2 &
+1 \\
D_{2k} & \omega_k & k &
 \{1,\ldots,k\}\cup\{2k-1,2k\} &
\begin{cases} \binom{k}{i} \\ 2^{k-1} \end{cases} &
\begin{cases} \dfrac{i( 4k+1-i)}2 \\ k^2 \end{cases} &
\begin{cases} +1 \\ (-1)^k \end{cases} \\
E_6 & \omega_2 & 2 & \{2\} & 1 & 13 & +1 \\
E_7 & \omega_2 & \dfrac{7}{2} & \{1,2,7\} & (7,1,7) & (19,28,15) & (+1,-1,-1) \\
E_8 & \omega_1 & 4 & \{1,8\} & (1,14) & (50,31) & (+1,+1) \\ \hline
\end{array}
\)\par
\caption{{Data for the HL limit with $\zeta=\sigma$}. Here $\omega_i\ne0,\ E_2(\omega_i)=0$ for $i\in S_\fkg$. In the $D_{2k}$ row the upper entries refer to $1\le i\le k$ and the lower ones correspond to the two spin nodes $i=2k-1,2k$. We assume $n\ge1$ in type $A_n$ and $n\ge4$ in type $D_n$.}
\label{tabdatas2}
\end{table}

  For \(A_n\) and $D_n$, we have
  \be
J_{A_n}^{\sigma}(t)
=
1+
\exp\left(
\frac{2\pi i k(n+1-k)}{n+1}
\right)
t^{\frac{k(n+1-k)(n+3)}{2(n+1)}},\qquad
k=\lceil(n+1)/2\rceil,
\ee
and
\be
J_{D_n}^{\sigma}(t)
=
1+
\sum_{i=1}^k
\binom{k}{i}
t^{\frac{i(2n-i+1)}2}
+
\delta_{n\equiv0\ ({\rm mod}\ 2)}
(-1)^k2^k t^{k^2},\qquad
k=\lfloor n/2\rfloor. \label{JDns}
\ee

For the exceptional groups, we have
\beqn
J_{E_6}^{\sigma}(t)
&=& 1+t^{13},\\
J_{E_7}^{\sigma}(t)
&=& 1-7t^{15}+7t^{19}-t^{28}, \label{JE7s} \\
J_{E_8}^{\sigma}(t)
&=& 1+14t^{31}+t^{50}. \label{JE8s}
\eeqn

 \section{{Equality of the Schur index and the character}}\label{IndxEq}

 Our goal in this appendix is to establish the  {following equality }
  \be\label{eq:A4-final}
 \scF^{(A_4,\frac53)}(q;x^*) = \frac{1}{5q}\left(\frac{f_5}{f_1}-f_1^4\right),\qquad x^*=\frac{2\rho}{3},
\ee
where $ \scF^{(\fkg,p)}$ is defined  in \eqref{Fgpch}
\be\label{Fgpch22}
 \scF^{(\fkg,p)}(q ; X) = \frac{1}{(q; q)^r_\infty} \sum_{\lambda \in P_+(\mathfrak{g})} \chi_\lambda(X) q^{ h_{ p ,\lambda}} \prod_{\alpha \in \Delta_+(\fkg) } \left( 1 - q^{(\lambda + \rho, \alpha)} \right).
\ee
We will use the notation $ \scF^{(\fkg,p)}(q ; X)$ and $ \scF^{(\fkg,p)}(q ; x)$ interchangeably for $X=e^{2\pi ix}$. 
% 
% The Weyl character formula and the finite Weyl denominator identity are
%\beqn
%g(x)\chi_\lambda(e^{2\pi ix})
%&=& \sum_{u\in W}\det(u)
%e^{2\pi i(u(\lambda+\rho),x)},\\
%\prod_{\alpha>0}(1-q^{(\nu,\alpha)})
%&=& q^{(\nu,\rho)}
%\sum_{v\in W}\det(v)q^{-(\nu,v\rho)}.
%\label{eq:two-weyl-identities}
%\eeqn
%%  

\subsection{{General reformulation}}

We use the product notation
\be
(a;q)_\infty = \prod_{n=0}^{\infty}(1-aq^n),
\qquad
(a_1,\dots,a_k;q)_\infty = \prod_{j=1}^k(a_j;q)_\infty,
\qquad
f_m = (q^m;q^m)_\infty.
\ee

Let $\mathfrak g$ be a  {simply laced} simple Lie algebra of rank $r$. We write $W$ for its
Weyl group, $Q$ for the root lattice, $P$ for the weight lattice, $\Delta_+$ for the positive roots, and $\rho$ for the Weyl vector. We use the invariant inner
product $(\cdot,\cdot)$ and the Weyl denominator
\be\label{gx}
g(x) = \sum_{w\in W}\det(w)\,e^{2\pi i(w\rho,x)}
     = \prod_{\alpha\in\Delta_+}\!\bigl(e^{\pi i(\alpha,x)}-e^{-\pi i(\alpha,x)}\bigr)
 = e^{ 2 \pi i(\rho,x)} \prod_{\alpha\in\Delta_+}\!\bigl(1-e^{-2\pi i(\alpha,x)}\bigr),
\ee
where the second equality follows  {from the Weyl} denominator identity 
\be
\prod_{\alpha>0}(1-q^{(\nu,\alpha)})
 =q^{(\nu,\rho)}
\sum_{v\in W}\det(v)q^{-(\nu,v\rho)}.
\ee

%
%\be
%\sum_{w \in W} \det(w)\, e^{w(\lambda + \rho)}
%=\sum_{w \in W} \det(w)\, e^{w(\lambda + \rho)}
%\ee

 Meanwhile, the Weyl character formula gives
 \be
 g(x)\chi_\lambda(e^{2\pi ix})
 =\sum_{u\in W}\det(u)
e^{2\pi i(u(\lambda+\rho),x)}.
\ee

Using these identities, we can rewrite \eqref{Fgpch22} as
\be
f_1^rg(x) \scF^{(\fkg,p)}(q;x)
=
\sum_{\nu\in\rho+P_+}
\sum_{u,v\in W}
\det(u)\det(v)
e^{2\pi i(u\nu,x)} q^{h_{p,\nu-\rho}+(\nu,\rho)-(\nu,v\rho)},
\label{eq:double-weyl}
\ee
where $\nu=\lambda+\rho$.
%The exponent in \eqref{eq:double-weyl} can be simplified
%$
%h_{p,\nu-\rho}+(\nu,\rho)
%=\frac p2(\nu,\nu)
%+\left(1-\frac p2\right)(\rho,\rho).
%$

Now we change variables
\be
\eta=u\nu,\qquad w=uv,
\ee
 {so that}
\be
(\nu,v\rho)=(\eta,w\rho),\qquad
\det(u)\det(v)=\det(w).
\ee
As $\nu$ runs over the strictly dominant weights and $u$ over $W$, $\eta$ ranges over all regular weights exactly once. Singular weights contribute zero to the alternating sum, so we can extend the sum to all of $P$.

Finally, the exponent in \eqref{eq:double-weyl}  {simplifies as follows.}
\beqn
h_{p,\nu-\rho}+(\nu,\rho)-(\nu,v\rho)
&=& \frac p2(\eta,\eta)
+\left(1-\frac p2\right)(\rho,\rho)-(\eta,w\rho)\nonumber\\&=&
\frac p2\left\|\eta-\frac{w\rho}{p}\right\|^2
-\frac{(p-1)^2}{2p}(\rho,\rho).
\eeqn

Consequently, we have

\be\label{eq:general-lattice}
 \scF^{(\fkg,p)}(q;x)
= \frac{q^{-A_p}}{f_1^r\,g(x)}\,\Theta_{\mathfrak{g},p}(q;x),
\qquad
\Theta_{\mathfrak{g},p}(q;x)
= \sum_{w\in W}\det(w)\sum_{\eta\in P}
  e^{2\pi i(\eta,x)}\,q^{\frac{p}{2}\left\|\eta-\frac{w\rho}{p}\right\|^2}.
\ee
 In the normalization used here, $A_p=(p-1)^2\|\rho\|^2/(2p)$, which is independent of $x$. The Gaussian
in $\eta$ makes the theta series and its $x$-derivatives converge uniformly
on compact sets, so we may differentiate the series term by term.

Suppose $g$ has a zero of order $m$ at $x^*$ and the quotient extends
holomorphically there. To evaluate it at $x^*$, choose a homogeneous
constant-coefficient differential operator $\mathscr L$ of order $m$ such that
\be
 \left.\mathscr{L}g(x)\right|_{x=x^*} \ne 0.
\ee
Apply $\mathscr L$ to $g\, \scF^{(\fkg,p)}=q^{-A_p}f_1^{-r}
\Theta_{\mathfrak g,p}$. In the product rule, any derivative falling on
$ \scF^{(\fkg,p)}$ leaves fewer than $m$ derivatives on $g$, so
every such term vanishes at $x^*$. The only surviving term is
$(\mathscr Lg)(x^*)\, \scF^{(\fkg,p)}(q;x^*)$, giving
\be\label{eq:general-confluent}
 \scF^{(\fkg,p)}(q;x^*)
= \frac{q^{-A_p}}{f_1^r}\,
  \frac{\left.\mathscr{L}\Theta_{\mathfrak{g},p}(q;x)\right|_{x=x^*}}{\left.\mathscr{L}g(x)\right|_{x=x^*}}.
\ee

\bigskip
\subsection{Special case of \texorpdfstring{$A_4$}{A4} at \texorpdfstring{$p=5/3$}{p=5/3} and index equality}

We now specialize to $A_4$ at $p=5/3$.
For $A_4$, the Weyl group $S_5$ permutes five coordinates. The Cartan subspace
is $V=\{v\in\mathbb R^5:\sum_{i=1}^5 v_i=0\}$ with the standard Euclidean inner product.
The positive roots are $e_i-e_k$ for $1\le i<k\le 5$,  {where the $e_i$ are} the standard
basis vectors. In particular, the root lattice, weight lattice, and Weyl vector are
\be
Q = V\cap\mathbb Z^5, \qquad
P = \Bigl\{v\in V : v_i-v_j\in\mathbb{Z}\ \text{for all }i,j\Bigr\}, \qquad
\rho = (2,1,0,-1,-2),
\ee
so $\|\rho\|^2=10$. Set $X_i=e^{2\pi i x_i}$.
For every $x$ in the complexified Cartan space, $\sum_i x_i=0$ implies
$\prod_i X_i=1$. Each root factor in \eqref{gx} is
$e^{-\pi i(x_i+x_k)}(X_i-X_k)$. Each coordinate occurs in four pairs,
so the exponential prefactors multiply to $1$, giving
\be\label{gxfc}
g(x) = \prod_{1\le i<k\le 5}(X_i-X_k).
\ee
We evaluate at $x^*=2\rho/3$. Since $\|\rho\|^2=10$, the normalization is $A_{5/3}=(2/3)^2\cdot 10/(10/3)=4/3$.

Our goal is to prove the following equality:
\label{prop:A4-5-3}
 \be\label{eq:A4-final-restated}
 \scF^{(A_4,\frac53)}(q;x^*) = \frac{1}{5q}\left(\frac{f_5}{f_1}-f_1^4\right),
\ee
 for $\mathfrak{g}=A_4$, $p=5/3$, and $x^*=\frac{2\rho}{3}$.

\begin{proof}
For convenience, set
\be
\omega = e^{2\pi i/3}, \qquad \xi = e^{2\pi i/5}, \qquad t = q^{1/3}.
\ee

\medskip
\noindent\textbf{Step 1.\enspace The two vanishing factors.}
At $x^* = \frac{2\rho}{3} = \bigl(\frac43,\frac23,0,-\frac23,-\frac43\bigr)$, we have
\be
e^{2\pi i x^*} = (\omega,\omega^2,1,\omega,\omega^2).
\ee
Only $X_1=X_4=\omega$ and $X_2=X_5=\omega^2$ coincide. Hence \eqref{gxfc} factors as
\be
g(x) = (X_1-X_4)(X_2-X_5)\,R(x), \qquad R(x^*)\ne 0,
\ee
where $R$ is the product of the other eight differences.
Choose $U=e_1-e_4$ and $V=e_2-e_5$, and define the normalized directional derivative
\be
\partial_A f(x) = \frac{1}{2\pi i}\left.\frac{d}{ds}\right|_{s=0} f(x+sA).
\ee

 Then $\partial_A X_j = A_j X_j$, giving
\be
\tablepadding{3pt}
\begin{array}{|M|M|M|}\hline
  & \partial_U & \partial_V\\ \hline
 X_1-X_4 & X_1+X_4 & 0\\
 X_2-X_5 & 0 & X_2+X_5 \\ \hline
\end{array}
\ee
In the product rule for $\partial_U\partial_V g(x^*)$, each vanishing factor
 {must be differentiated once}, leaving a single term whose differentiated factors yield
\be
\partial_U(X_1-X_4)\big|_{x^*}\cdot \partial_V(X_2-X_5)\big|_{x^*}
= (2\omega)(2\omega^2) = 4.
\ee
For $R(x^*)$, group the eight differences as four of type $\omega-\omega^2$, two of type $\omega-1$, and two of type $\omega^2-1$; the index order $i<k$ reverses one sign in each group (at $(2,4)$, $(3,4)$, and $(3,5)$). Using $\omega-\omega^2=i\sqrt{3}$ and $(\omega-1)(\omega^2-1)=3$, we get
\be
R(x^*) = -(\omega-\omega^2)^4\cdot\bigl[-(\omega-1)^2\bigr]\cdot\bigl[-(\omega^2-1)^2\bigr]
= -(i\sqrt{3})^4\cdot\bigl[(\omega-1)(\omega^2-1)\bigr]^2
= -9\cdot 9 = -81.
\ee
Consequently, $\partial_U\partial_V g(x^*) = 4(-81) = -324$.

The same two pairs guarantee regularity of $\Theta/g$: $\Theta$ is $Q$-periodic (since $(P,Q)\subset\mathbb{Z}$) and alternates under coordinate swaps (by $\det(w)$), while both swaps $(1\,4)$ and $(2\,5)$ fix $x^*$ modulo $Q$ (as $x^*_1-x^*_4=x^*_2-x^*_5=2$). Hence $(x_1-x^*_1)-(x_4-x^*_4)$ and $(x_2-x^*_2)-(x_5-x^*_5)$ both divide $\Theta$ at $x^*$, canceling the two simple zeros of $g$. Applying \eqref{eq:general-confluent} with $\partial_A e^{2\pi i(\lambda,x)}=(\lambda,A)e^{2\pi i(\lambda,x)}$ and $\frac56\|\eta-\frac35 w\rho\|^2=\frac{1}{30}\|3w\rho-5\eta\|^2$ gives
\be\label{eq:A4-confluent}
 \scF^{(A_4,\frac53)}(q;x^*)
= -\frac{q^{-4/3}}{324 f_1^4}
  \sum_{w\in S_5}\det(w)\sum_{\eta\in P}
  (\eta,U)(\eta,V)\,e^{2\pi i(\eta,x^*)}\,q^{\frac{1}{30}\|3w\rho-5\eta\|^2}.
\ee

\medskip
\noindent\textbf{Step 2.\enspace Five lifts and reduction to one shifted pair.}
Put $r=w\rho$ and group \eqref{eq:A4-confluent} by $y=3r-5\eta$, which fixes
the Gaussian. For $\eta\in P$, the integers $5\eta_i=\sum_j(\eta_i-\eta_j)$ have a common
residue modulo $5$, whereas the coordinates of $r$ run over all five residues. Since $\sum_i y_i=0$,
each $y$ lies in
\be
Y = \{y\in Q : y_i\bmod 5\ \text{are pairwise distinct}\}.
\ee
Conversely, fix $y\in Y$ and choose the common residue $c\in\mathbb{Z}_5$ of the
$5\eta_i$. Since $3^{-1}\equiv 2\pmod 5$,
\be
3r_i - y_i \equiv c \pmod 5
\quad\Longleftrightarrow\quad
r_i \equiv 2y_i + d \pmod 5, \qquad d \equiv 2c \pmod 5.
\ee
Let $\mathsf b(k)$ represent $k\bmod 5$ in $\{-2,-1,0,1,2\}$. For each $d\in\mathbb{Z}_5$,
the entries $r_i=\mathsf b(2y_i+d)$ are pairwise distinct and determine a unique permutation $r=w\rho$, and then $\eta=(3r-y)/5\in P$.
Thus, for each fixed $y\in Y$, the five choices of $d$ give exactly five lifts $(w,\eta)$.

These five lifts share two properties relevant to \eqref{eq:A4-confluent}:
\begin{enumerate}
\item Common sign: Write $\epsilon(y)=\det(v)$ for the unique $v\in S_5$ with $y\equiv v\rho\pmod 5$. On $\mathbb{Z}_5$, multiplication by $2$ is the odd $4$-cycle $(1\,2\,4\,3)$, while translation by $d$ is even (the identity or a $5$-cycle). Hence $\det(w)=-\epsilon(y)$.

\item Common phase: From $y=3r-5\eta$ we have $\eta-y=3(2\eta-r)$. Since $\rho\in Q$ and $2\eta-r\in P$,
\be
(\eta-y,x^*) = 2(2\eta-r,\rho) \in \mathbb{Z}, \qquad\text{so}\qquad
e^{2\pi i(\eta,x^*)} = e^{2\pi i(y,x^*)}.
\ee
\end{enumerate}

 {Thus the sum over the five lifts for a given $y$  {has the common factor} $-5\epsilon(y)e^{2\pi i(y,x^*)}q^{\|y\|^2/30}$ multiplying the average $\langle(\eta,U)(\eta,V)\rangle$, where $\langle\cdot\rangle=\frac15\sum_{d\in\mathbb Z_5}(\cdot)$.} As $d$ varies, each $r_i$ runs once through $\{-2,-1,0,1,2\}$, so $\langle r_i\rangle=0$. Expanding $25(\eta,U)(\eta,V)=\bigl(3(r,U)-(y,U)\bigr)\bigl(3(r,V)-(y,V)\bigr)$, both terms linear in $r$ have mean zero, leaving
\be
\langle(\eta,U)(\eta,V)\rangle
= \frac{1}{25}(y,U)(y,V) + \frac{9}{25}\langle(r,U)(r,V)\rangle.
\ee

To compute $\langle r_i r_k\rangle$ for $i\ne k$, note that $r_i=\mathsf b(2y_i+d)$  {runs through the cycle} $(\mathsf b(0),\ldots,\mathsf b(4))=(0,1,2,-2,-1)$ starting at $2y_i$. Hence $5\langle r_i r_k\rangle$ is its dot product with the same row shifted by $m=2(y_k-y_i)\not\equiv 0\pmod 5$. For shifts $m=1$ and $m=2$, the dot products are $0+2-4+2+0=0$ and $0-2-2+0-1=-5$, respectively, and reversing a shift preserves the dot product. Thus
\be
\frac{1}{5}\sum_{d\in\mathbb{Z}_5}\mathsf{b}(d)\,\mathsf{b}(d+m)
= \begin{cases}
  0 & \text{if } m\equiv\pm 1\pmod 5,\\
 -1 & \text{if } m\equiv\pm 2\pmod 5.
\end{cases}
\ee

Since multiplication by $2$ interchanges the residue pairs $\{\pm 1\}$ and $\{\pm 2\}$ modulo $5$, we obtain
\be
\langle r_i r_k\rangle
= \begin{cases}
 -1 & \text{if } y_i-y_k\equiv\pm 1\pmod 5,\\
  0 & \text{if } y_i-y_k\equiv\pm 2\pmod 5.
\end{cases}
\ee
Using $\xi+\xi^{-1}=(\sqrt{5}-1)/2$ and $\xi^2+\xi^{-2}=(-\sqrt{5}-1)/2$, this is equivalently written as
\be\label{rikavs}
\langle r_i r_k\rangle
= \alpha - \frac{1}{\sqrt{5}}\bigl(\xi^{y_i-y_k}+\xi^{-(y_i-y_k)}\bigr),
\qquad \alpha = -\frac{\sqrt{5}+1}{2\sqrt{5}}, \qquad i \neq k .
\ee

Because $(r,U)(r,V)=(r_1-r_4)(r_2-r_5)=r_1r_2-r_1r_5-r_4r_2+r_4r_5$, the constant parts cancel as $\alpha-\alpha-\alpha+\alpha=0$.

Now introduce the alternating theta series
\be\label{eq:A4-H}
H(x) = \sum_{y\in Y}\epsilon(y)\,q^{\|y\|^2/30}e^{2\pi i(y,x)}.
\ee
The term $(y,U)(y,V)$ yields $\partial_U\partial_V H(x^*)$. Since $e^{2\pi i(y,x^*)}\,\xi^{\pm(y_i-y_k)}=e^{2\pi i(y,\,x^*\pm(e_i-e_k)/5)}$, the remaining terms translate $H$ into the pairs
\be
S_{ik} = H\bigl(x^*+(e_i-e_k)/5\bigr) + H\bigl(x^*-(e_i-e_k)/5\bigr),
\ee
and  {$25$ times the weighted sum of the lift averages} equals
\be
\partial_U\partial_V H(x^*)
- \frac{9}{\sqrt{5}}\bigl[(S_{12}-S_{15})-(S_{42}-S_{45})\bigr].
\ee

Since $x^*_1-x^*_4=x^*_2-x^*_5=2$, the transpositions $(1\,4)$ and $(2\,5)$ fix $x^*$ modulo $Q$. Because $H$ is $Q$-periodic (as $y\in Q$) and alternates under coordinate swaps (by $\epsilon(y)$), the swap $(2\,5)$ gives $S_{i5}=-S_{i2}$ for $i\in\{1,4\}$, and the swap $(1\,4)$ gives $S_{42}=-S_{12}$. Hence
\be
S_{15} = S_{42} = -S_{12}, \qquad S_{45} = S_{12}, \qquad
S_{12}-S_{15}-S_{42}+S_{45} = 4S_{12}.
\ee
Set $d_0=e_1-e_2$, so $S_{12}=H(x_+)+H(x_-)$ with $x_\pm=x^*\pm d_0/5$. Multiplying the average by $5$, canceling the minus sign of $\det(w)=-\epsilon(y)$ against $-324$, and collecting $5/(324\cdot 25)=1/1620$ and $9\cdot 4=36$, we obtain
\be\label{eq:A4-pair-reduction}
 \scF^{(A_4,\frac53)}(q;x^*)
= \frac{q^{-4/3}}{1620 f_1^4}
  \left[\partial_U\partial_V H(x^*)
  - \frac{36}{\sqrt{5}}\bigl(H(x_+)+H(x_-)\bigr)\right],
\qquad x_\pm = x^* \pm \frac{d_0}{5}.
\ee

\medskip
\noindent\textbf{Step 3.\enspace The mixed derivative at $x^*$.}
Write $J_b := (b;b)_\infty$ (so $J_q = f_1$) and introduce the odd theta product
\be\label{eq:B-def}
B_b(v) := 2\sin(\pi v)\,(b e^{2\pi i v}, b e^{-2\pi i v}; b)_\infty.
\ee
Observe directly from \eqref{eq:B-def} that $B_b$ is odd and $1$-antiperiodic, and hence symmetric about $v=1/2$:
\be\label{eq:B-sym}
B_b(-v) = -B_b(v), \qquad B_b(v+1) = -B_b(v), \qquad B_b(1-v) = B_b(v).
\ee

Every $y\in Y$ has a unique decomposition $y=5\alpha+\sigma\rho$ with $\sigma\in S_5$ (determined by $y\bmod 5$), $\epsilon(y)=\det(\sigma)$, and $\alpha=(y-\sigma\rho)/5\in Q$. Since $\|\rho\|^2=10$ and $q=t^3$, the Gaussian weight in \eqref{eq:A4-H} becomes
\be
q^{\|y\|^2/30} = t^{\|5\alpha+\sigma\rho\|^2/10} = t\cdot t^{\frac{5}{2}\|\alpha\|^2 + (\alpha,\sigma\rho)}.
\ee
Thus $H(x)$ is $t$ times the affine $A_4$ Macdonald--Weyl denominator series with base $t$. By the affine $A_4$ denominator identity~\cite[Corollary~6.2]{RosengrenSchlosser2006} (case $n=5$),
\be\label{eq:A4-macdonald}
H(x)
= t\,g(x)\,J_t^4 \prod_{i\ne j}(tX_i/X_j;t)_\infty
= -t\,J_t^4 \prod_{1\le i<j\le 5} B_t(x_i-x_j),
\ee
where the second equality uses $e^{\pi i(x_i-x_j)}-e^{-\pi i(x_i-x_j)}=2i\sin(\pi(x_i-x_j))$ for each of the $\binom{5}{2}=10$ pairs $i<j$, contributing $i^{10}=-1$, and pairs the $(i,j)$ and $(j,i)$ factors of $\prod_{i\ne j}(tX_i/X_j;t)_\infty$.

We now evaluate $\partial_U\partial_V H(x^*)$ using the first product in \eqref{eq:A4-macdonald}. Because $g$ vanishes to order $2$ at $x^*$, both derivatives in $\partial_U\partial_V H(x^*)$ must hit $g$:
\be
\partial_U\partial_V H(x^*)
= t\,\partial_U\partial_V g(x^*)\cdot J_t^4 \prod_{i\ne j}(tX_i/X_j;t)_\infty\Big|_{x=x^*}.
\ee
At $x^*$, we have $e^{2\pi i x^*}=(\omega,\omega^2,1,\omega,\omega^2)$, so among the $20$ ordered ratios $X_i/X_j$ ($i\ne j$), the values $1,\omega,\omega^2$ occur with multiplicities $4,8,8$, respectively. Combining the four copies of $(t;t)_\infty$ from $1$ with the prefactor $J_t^4=(t;t)_\infty^4$ produces $8$ complete triples of cube roots of unity. Using $(1-v)(1-\omega v)(1-\omega^2 v)=1-v^3$ with $t^3=q$, we have
\be\label{eq:triple-cube}
(t, t\omega, t\omega^2; t)_\infty = \prod_{n=1}^{\infty}(1-t^{3n}) = (q;q)_\infty = f_1,
\ee
and hence $J_t^4\prod_{i\ne j}(tX_i/X_j;t)_\infty|_{x=x^*} = f_1^8$. Substituting $\partial_U\partial_V g(x^*)=-324$ from Step~1 gives
\be\label{eq:A4-deriv-val}
\partial_U\partial_V H(x^*) = -324\,t f_1^8.
\ee

\medskip
\noindent\textbf{Step 4.\enspace The two shifted values $H(x_\pm)$.}
Put $c=1/3$ and $h=1/5$. We first establish two cubic theta identities relating base $t$ to base $q=t^3$.
\beqn\label{eq:cubic-ids}
B_t(v)\,B_t(c+v)\,B_t(c-v) &=& B_q(3v), \\
B_t(c+v) + B_t(c-v) &=& B_t(c)\,\frac{B_q(2v)}{B_q(v)}.\label{eq:cubic-sum}
\eeqn

 For the first identity, the sine prefactors satisfy
\be
8\sin(\pi v)\sin\!\left(\tfrac{\pi}{3}+\pi v\right)\sin\!\left(\tfrac{\pi}{3}-\pi v\right)
= 8\sin(\pi v)\!\left(\tfrac{3}{4}-\sin^2(\pi v)\right)
= 2\sin(3\pi v),
\ee
while setting $z=e^{2\pi i v}$ groups the infinite products into triples of cube roots of unity:
\be
(tz, t\omega z, t\omega^2 z; t)_\infty (tz^{-1}, t\omega z^{-1}, t\omega^2 z^{-1}; t)_\infty
= (qz^3, qz^{-3}; q)_\infty.
\ee
Multiplying these two relations gives \eqref{eq:cubic-ids}.

For the second identity, introduce $j_b(z) := (b,z,b/z;b)_\infty$, so that $2\sin(\pi v)=-ie^{\pi i v}(1-e^{-2\pi i v})$ rewrites \eqref{eq:B-def} as
\be\label{eq:B-to-j}
B_b(v) = -\frac{i e^{\pi i v}}{J_b}\,j_b(e^{-2\pi i v}).
\ee
Set $u=e^{-2\pi i v}$. Using $e^{\pi i/3}=-\omega^2$, $e^{-\pi i/3}=-\omega$, and $B_t(c-v)=-B_t(v-c)$, we obtain
\be
B_t(c+v) = \frac{i\omega^2 e^{\pi i v}}{J_t}\,j_t(\omega^2 u),
\qquad
B_t(c-v) = -\frac{i\omega e^{\pi i v}}{J_t}\,j_t(\omega u),
\ee
and therefore
\be\label{eq:B-sum-j}
B_t(c+v) + B_t(c-v)
= \frac{i e^{\pi i v}}{J_t}\bigl(\omega^2 j_t(\omega^2 u) - \omega j_t(\omega u)\bigr).
\ee
Expanding $j_t(z)=\sum_{n\in\mathbb{Z}}(-1)^n t^{\binom{n}{2}}z^n$ by the Jacobi triple product and  {splitting the sum according to $n\bmod 3$}, we find that the $n\equiv 2\pmod 3$ terms cancel (as $\omega^6-\omega^3=0$), while the terms with $n=3k$ and $n=3k+1$ (reindexed by $k\mapsto -k$) combine into
\be
\omega^2 j_t(\omega^2 u) - \omega j_t(\omega u)
= (\omega^2-\omega)\sum_{k\in\mathbb{Z}} q^{\frac{3k^2-k}{2}}\bigl((-u)^{3k}-(-u)^{1-3k}\bigr).
\ee

By Watson's quintuple product identity \cite{Watson1929}, this sum equals
\beqn
\sum_{k\in\mathbb{Z}} q^{\frac{3k^2-k}{2}}\bigl((-u)^{3k}-(-u)^{1-3k}\bigr)
&=&
(q,-u,-q/u;q)_\infty(qu^2,q/u^2;q^2)_\infty
\\&=&
(q;q)_\infty\,\frac{(u^2,q/u^2;q)_\infty}{(u,q/u;q)_\infty}
= f_1\,\frac{j_q(u^2)}{j_q(u)},
\eeqn
where we used
\beqn
(u^2;q)_\infty&=& (u,-u;q)_\infty(qu^2;q^2)_\infty,\\
(q/u^2;q)_\infty&=& (q/u,-q/u;q)_\infty(q/u^2;q^2)_\infty.
\eeqn

Substituting this into \eqref{eq:B-sum-j} and noting that $i(\omega^2-\omega)=\sqrt{3}$, that $J_t B_t(c)=\allowbreak \sqrt{3}(t,t\omega,t\omega^2;t)_\infty=\sqrt{3}\,f_1$ by \eqref{eq:triple-cube}, and that $e^{\pi i v} j_q(u^2)/j_q(u)=B_q(2v)/B_q(v)$ by \eqref{eq:B-to-j}, we obtain \eqref{eq:cubic-sum}.

We now apply \eqref{eq:A4-macdonald} and \eqref{eq:cubic-ids} to $x_\pm = x^* \pm h(e_1-e_2)$. Subtracting $(1,1,0,-1,-1)\in Q$ shifts $x_\pm$ to
\be
\tilde{x}_\pm := x_\pm - (1,1,0,-1,-1) = (c\pm h,\,-c\mp h,\,0,\,c,\,-c).
\ee
Because $H$ is $Q$-periodic, $H(x_\pm)=H(\tilde{x}_\pm)$. Writing $s=\pm h$, we group the ten factors $B_t(\tilde{x}_{\pm,i}-\tilde{x}_{\pm,j})$ ($1\le i<j\le 5$) in \eqref{eq:A4-macdonald} using \eqref{eq:B-sym} and $2c=1-c$:
\begin{itemize}
\item $i,j\in\{1,2\} $: The difference $2c+2s=1-(c-2s)$ gives $B_t(c-2s)=B_t(c\mp 2h)$.
\item $i,j\in\{3,4,5\}$: The pairs $(3,4),(3,5),(4,5)$ give $B_t(-c)B_t(c)B_t(2c) = -B_t(c)^3$.
\item $i\in \{1,2\}$ and $j\in\{3,4,5\}$: From $i=1$, the pairs $(1,3),(1,4),(1,5)$ give $B_t(c+s)B_t(s)B_t(2c+s)=B_t(s)B_t(c+s)B_t(c-s)=B_q(3s)$. From $i=2$, the pairs $(2,3),(2,4),(2,5)$ are the exact negatives of these three arguments, contributing $-B_q(3s)$. Together the six cross factors give $-B_q(3s)^2=-B_q(3h)^2$, independent of the sign of $s$.
 {The sign reversal pairs $(1,3),(1,4),(1,5)$ with $(2,3),(2,5),(2,4)$, respectively.}

\end{itemize}

Multiplying by the prefactor $-t J_t^4$ in \eqref{eq:A4-macdonald} yields
\be
H(x_\pm) = -t\,J_t^4\,B_t(c)^3\,B_q(3h)^2\,B_t(c\mp 2h).
\ee
Summing $H(x_+)+H(x_-)$ and applying \eqref{eq:cubic-sum} at $v=2h$, together with $J_t B_t(c)=\sqrt{3}\,f_1$ (so $J_t^4 B_t(c)^4=9f_1^4$) and the reflections $3h=1-2h$, $4h=1-h$ via \eqref{eq:B-sym}, gives
\beqn
H(x_+)+H(x_-)
&=& -t\,J_t^4 B_t(c)^4 B_q(3h)^2\,\frac{B_q(4h)}{B_q(2h)}
\nonumber \\&=& -9t f_1^4\,B_q(2h)^2\,\frac{B_q(h)}{B_q(2h)}
= -9t f_1^4\,B_q(h)B_q(2h).\label{eq:A4-Hsum}
\eeqn
Finally, since $h=1/5$ and $\xi=e^{2\pi i/5}$, the product $B_q(h)B_q(2h)$ collects all four nontrivial fifth roots of unity:
\be
B_q(h)B_q(2h)
= 4\sin(\pi/5)\sin(2\pi/5)\,(q\xi,q\xi^{-1},q\xi^2,q\xi^{-2};q)_\infty
= \sqrt{5}\,\frac{f_5}{f_1}.
\ee
Indeed, the infinite product satisfies $f_1\prod_{j=1}^4(q\xi^j;q)_\infty=\prod_{n=1}^{\infty}(1-q^{5n})=f_5$, while the sine factor is positive and its square is
\be
\bigl(4\sin(\pi/5)\sin(2\pi/5)\bigr)^2
= |1-\xi|^2|1-\xi^2|^2
= \prod_{j=1}^4(1-\xi^j)
  = 5.
\ee
Substituting this into \eqref{eq:A4-Hsum} gives
\be\label{eq:A4-pair-val}
H(x_+)+H(x_-) = -9\sqrt{5}\,t f_1^3 f_5.
\ee
Inserting \eqref{eq:A4-deriv-val} and \eqref{eq:A4-pair-val} into \eqref{eq:A4-pair-reduction} and using $q^{-4/3}t=q^{-1}$, we conclude that
\be
 \scF^{(A_4,\frac53)}(q;x^*)
= \frac{q^{-4/3}}{1620 f_1^4}\bigl(-324\,t f_1^8 + 324\,t f_1^3 f_5\bigr)
= \frac{1}{5q}\left(\frac{f_5}{f_1}-f_1^4\right).\qedhere
\ee
\end{proof}
\section{Equality of the three Macdonald series}\label{Mdeqs}

In this appendix, we prove the equality of three expressions  {for the Macdonald index}.  {We use the pairs of variables $(q,T)$ and $(q,t)$ interchangeably. They are related by} $t=qT$ and thus $T=t/q$.

Throughout, we fix $0<|q|<1$ and let $m\in\mathbb Z_{\ge0}$, $p:=4m+2$.
 {All $q$-Pochhammer symbols} have base $q$, and we write
\be
(x)_0:=1, \qquad
(x)_n := (x;q)_n = \prod_{k=0}^{n-1}(1-xq^k) \quad (n\ge 0),
\qquad
(x)_\infty := (x;q)_\infty = \prod_{k=0}^{\infty}(1-xq^k).
\ee
For any formal power series $f(x)$, we write $\operatorname{coef}_{x^j} f(x)$ for the coefficient of $x^j$ in $f(x)$.

\bigskip
The three expressions for the Macdonald  {index are as follows.}
\begin{enumerate}
\item The Nahm sum of~\cite[Eqs.~(43)--(45)]{Jiang:2026keq},
\be\label{eq:Nm-def}
\mathcal{N}_m
= \sum_{\boldsymbol{n}\ge 0}
  \frac{(-1)^{n_+ + n_-}\,q^{E(\boldsymbol{n})}\,T^{D(\boldsymbol{n})}}
       {(q)_{n_+}(q)_{n_-}\prod_{i=1}^{p-1}(q)_{n_i}},
\ee
where the $p+1$ entries of $\boldsymbol{n}=(n_+,n_-,n_1,\ldots,n_{p-1})\in\mathbb{Z}_{\ge 0}^{p+1}$ are summed independently over nonnegative integers, and
\beqn\label{eq:ED}
D(\boldsymbol{n}) &=& 2mn_+ + (2m+1)n_- + \sum_{i=1}^{p-1} i n_i, \\
E(\boldsymbol{n}) &=& \sum_A d_A n_A + \sum_A K_{AA}\binom{n_A}{2} + \sum_{A<B} K_{AB} n_A n_B.\label{eq:ED-E}
\eeqn
Here $A,B$ run over $\{+,-,1,\ldots,p-1\}$,  {the sum over $A<B$ counts each unordered pair once}, and the entries of $d$ and the symmetric matrix $K$ are given by
\beqn
d_+ &=& d_- = 3m+1, \qquad d_i = 2i, %\qquad K_{++} = K_{+-} = K_{--} = 2m+1,
 \\
K_{+,i} &=& K_{-,i} = i, \quad K_{ij} = 2\min(i,j),\quad K_{++} = K_{+-} = K_{--} = 2m+1.
\eeqn

\item The $q$-hypergeometric series
\be\label{eq:Sm-def}
\cS_m
= \frac{1}{(qt)_\infty}
  \sum_{r=0}^{\infty} (-1)^r q^{mr^2+\binom{r+1}{2}} t^{2mr}\,
  \frac{(qt)_r}{(t)_r}\, Q_r,
\qquad
Q_r := \sum_{j=0}^r \frac{(t)_j(t)_{r-j}}{(q)_j(q)_{r-j}}\,T^j.
\ee

\item The multisum, given for $m\ge 1$ by
\beqn
\mathcal{B}_m
&=& \frac{(qt^2)_\infty}{(qt)_\infty}
   \sum_{n_m\ge\cdots\ge n_1\ge 0}
   \frac{t^{2\sum_{i=1}^m n_i}\,q^{\sum_{i=1}^m n_i^2}}
        {\prod_{i=2}^m(q)_{n_i-n_{i-1}}}\,
   \frac{(t)_{n_1}(qt)_{n_1}}{(qt^2)_{2n_1}} \nonumber \\
&=& \frac{(q^3 T^2)_\infty}{(q^2 T)_\infty}
   \sum_{n_m\ge\cdots\ge n_1\ge 0}
   \frac{T^{2\sum_{i=1}^m n_i}\,q^{\sum_{i=1}^m(n_i^2+2n_i)}}
        {\prod_{i=2}^m(q)_{n_i-n_{i-1}}}\,
   \frac{(qT)_{n_1}(q^2 T)_{n_1}}{(q^3 T^2)_{2n_1}}.\label{eq:Bm-def}
\eeqn
For $m=1$, the denominator product is empty and \eqref{eq:Bm-def} reduces to
\be\label{eq:B1-def}
\mathcal{B}_1
= \frac{(q^3 T^2)_\infty}{(q^2 T)_\infty}
  \sum_{n=0}^{\infty} T^{2n}\,q^{n^2+2n}\,
  \frac{(qT)_n(q^2 T)_n}{(q^3 T^2)_{2n}}.
\ee
For $m=0$, we define $\mathcal{B}_0  := (q)_\infty(t)_\infty = (q)_\infty(qT)_\infty$.
\end{enumerate}

Our goal is to prove the equality $\mathcal{N}_m = \cS_m = \mathcal{B}_m$ for every $m\in\mathbb{Z}_{\ge 0}$ in two steps: Theorem~\ref{thm:Nm-Sm} establishes $\mathcal{N}_m = \cS_m$, and Theorem~\ref{thm:Sm-Bm} establishes $\cS_m = \mathcal{B}_m$.

 \subsection*{Preliminaries}

Our proof  {uses} two standard tools from $q$-series:

\begin{enumerate}
\item \emph{Finite and infinite $q$-binomial theorems.} For every $k\in\mathbb{Z}_{\ge 0}$ and $|x|<1$,
\be\label{eq:q-binom}
\frac{(z)_k}{(q)_k} = \sum_{s=0}^k \frac{(-z)^s q^{\binom{s}{2}}}{(q)_s(q)_{k-s}},
\qquad
\frac{(ax)_\infty}{(x)_\infty} = \sum_{n=0}^{\infty} \frac{(a)_n}{(q)_n}\,x^n.
\ee

\item \emph{Bailey pairs and the limiting Bailey chain.} Recall that a pair of sequences $(\alpha_r,\beta_n)_{r,n\ge 0}$ is a \emph{Bailey pair relative to $a$} if
\be\label{eq:bailey-def}
\beta_n = \sum_{r=0}^n \frac{\alpha_r}{(q)_{n-r}(aq)_{n+r}} \qquad (n\ge 0).
\ee
 Whenever the sums converge absolutely and the denominators are nonzero,  {iterating the transformation in} \cite[Eq.~(2.2)]{warnaar200950yearsbaileyslemma} $\ell-1$ times and applying \cite[Eq.~(1.6)]{warnaar200950yearsbaileyslemma} gives \be\label{eq:bailey-limit}
\sum_{n_\ell\ge\cdots\ge n_1\ge 0}
\frac{\prod_{i=1}^{\ell} a^{n_i} q^{n_i^2}}
     {\prod_{i=2}^{\ell} (q)_{n_i - n_{i-1}}}\,\beta_{n_1}
= \frac{1}{(aq)_\infty} \sum_{r=0}^{\infty} a^{\ell r} q^{\ell r^2} \alpha_r.
\ee

\end{enumerate}

\subsection*{Step 1: Equality of $\mathcal{N}_m$ and $\cS_m$}

We first prove the following useful lemma:

\begin{lemma}\label{lem:s-conv}
For all integers $j,k\ge 0$, the following identity holds:
\be\label{eq:s-conv}
\sum_{s=0}^{\min(j,k)} \frac{(-t)^s q^{\binom{s}{2}}(t)_{j+k-s}}{(q)_s(q)_{j-s}(q)_{k-s}}
= \frac{(t)_j(t)_k}{(q)_j(q)_k}.
\ee
\end{lemma}

\begin{proof}
Our strategy is to fix $k\ge 0$ and consider the generating function in $x$, defined by summing both sides of \eqref{eq:s-conv} against $x^j$ over $j\ge 0$.

From $(tx)_\infty = (tx)_k(tq^k x)_\infty$, we have
\be\label{feqs}
\frac{(t)_k}{(q)_k}\,\frac{(tx)_\infty}{(x)_\infty}
= (t)_k\,\frac{(tx)_k}{(q)_k}\,\frac{(tq^k x)_\infty}{(x)_\infty}.
\ee
Applying the infinite $q$-binomial theorem \eqref{eq:q-binom} with $a=t$ to the LHS of \eqref{feqs} gives
\be\label{fesfsf1}
\frac{(t)_k}{(q)_k}\,\frac{(tx)_\infty}{(x)_\infty}
= \sum_{j=0}^{\infty} \frac{(t)_j(t)_k}{(q)_j(q)_k}\,x^j.
\ee
On the RHS of \eqref{feqs}, applying the finite $q$-binomial theorem \eqref{eq:q-binom} (with $z=tx$) and the infinite $q$-binomial theorem \eqref{eq:q-binom} (with $a=tq^k$) gives
\beqn
(t)_k\,\frac{(tx)_k}{(q)_k}\,\frac{(tq^k x)_\infty}{(x)_\infty}
&=& (t)_k \left(\sum_{s=0}^k \frac{(-t)^s q^{\binom{s}{2}}}{(q)_s(q)_{k-s}}\,x^s\right)
         \left(\sum_{l=0}^{\infty} \frac{(tq^k)_l}{(q)_l}\,x^l\right) \\
&=& \sum_{s=0}^k \sum_{l=0}^{\infty}
   \frac{(-t)^s q^{\binom{s}{2}}(t)_{k+l}}{(q)_s(q)_{k-s}(q)_l}\,x^{s+l} \\
&=& \sum_{j=0}^{\infty}
   \left(\sum_{s=0}^{\min(j,k)}
         \frac{(-t)^s q^{\binom{s}{2}}(t)_{j+k-s}}{(q)_s(q)_{j-s}(q)_{k-s}}\right) x^j,
         \label{fesfsf2}
\eeqn
where we used $(t)_k(tq^k)_l = (t)_{k+l}$ and $j=s+l$ (so $l=j-s\ge 0$, which restricts $0\le s\le \min(j,k)$).
Equation \eqref{feqs} gives the equality of the two series in \eqref{fesfsf1} and \eqref{fesfsf2}.
Taking $\operatorname{coef}_{x^j}$ yields \eqref{eq:s-conv}.
\end{proof}

\begin{theorem}\label{thm:Nm-Sm}
For every $m\in\mathbb{Z}_{\ge 0}$ and independent variables $q,T$ with $t=qT$,
\be
\mathcal{N}_m = \cS_m.
\ee
\end{theorem}

\begin{proof}
Set $a := n_-$, $b := n_+$, $N := a+b$, and introduce the sums
\be
L_j := \sum_{i=j}^{p-1} n_i \quad (1\le j\le p-1), \qquad L_p := 0.
\ee
Since $n_j = L_j - L_{j+1}$, summing over $(n_1,\ldots,n_{p-1})\in\mathbb{Z}_{\ge 0}^{p-1}$ is equivalent to summing over $L_1\ge\cdots\ge L_{p-1}\ge 0$.  {It follows that}
\be
\sum_{j=1}^{p-1} L_j = \sum_{i=1}^{p-1} i n_i,
\qquad
\sum_{j=1}^{p-1} L_j^2 = \sum_{i,k=1}^{p-1} \min(i,k) n_i n_k.
\ee
Using $\binom{a}{2}+ab+\binom{b}{2}=\binom{N}{2}$ in the $\{+,-\}$ sub-block of $K$ and $2i\binom{n_i}{2}=in_i^2-in_i$ in the $\{1,\ldots,p-1\}$ sub-block, \eqref{eq:ED} and \eqref{eq:ED-E} become
\beqn
D(\boldsymbol{n}) &=& 2mN + a + \sum_{j=1}^{p-1} L_j, \\
E(\boldsymbol{n}) &=& (3m+1)N + (2m+1)\binom{N}{2} + (N+1)\sum_{j=1}^{p-1} L_j + \sum_{j=1}^{p-1} L_j^2.
\eeqn

Using $(m+1)N+(2m+1)\binom{N}{2}=mN^2+\binom{N+1}{2}$, we can rewrite \eqref{eq:Nm-def} as
\beqn\label{eq:Nm-fact}
\mathcal{N}_m
&=& \sum_{a,b=0}^{\infty}
  \frac{(-1)^N q^{mN^2+\binom{N+1}{2}} t^{2mN} T^a}{(q)_a(q)_b}\,H_{p-1}(tq^N),
\\
H_{p-1}(u) &:=& \sum_{L_1\ge\cdots\ge L_{p-1}\ge 0}
              \prod_{j=1}^{p-1} \frac{u^{L_j} q^{L_j^2}}{(q)_{L_j - L_{j+1}}}.\label{eq:H-tail}
\eeqn

The multisum $H_{p-1}(u)$ is the LHS of \eqref{eq:bailey-limit} with parameter $u$ (in place of $a$), $\ell=p$, and the unit Bailey pair relative to $u$,
\be
\widehat{\beta}_n = \delta_{n,0},
\qquad
\widehat{\alpha}_s = (-1)^s q^{\binom{s}{2}}\frac{1-uq^{2s}}{1-u}\,\frac{(u)_s}{(q)_s}.
\ee

Indeed, $\widehat{\beta}_{n_1}=\delta_{n_1,0}$ forces $n_1=0$, leaving $(n_p,\ldots,n_2)=(L_1,\ldots,L_{p-1})$. Using $(1-u)(uq)_\infty=(u)_\infty$, the equality in \eqref{eq:bailey-limit} gives
\be
H_{p-1}(u)
= \frac{1}{(u)_\infty}\sum_{s=0}^{\infty}
  (-1)^s q^{\binom{s}{2}+ps^2} u^{ps}(1-uq^{2s})\frac{(u)_s}{(q)_s}.
\ee
At $u=tq^N$, the $u$-factors simplify via $1-uq^{2s} = 1-tq^{N+2s}$ and $\frac{(u)_s}{(u)_\infty} = \frac{1}{(tq^{N+s})_\infty} = \frac{(t)_{N+s}}{(t)_\infty}$, giving
\be
H_{p-1}(tq^N)
= \sum_{s=0}^{\infty}
  (-1)^s q^{\binom{s}{2}+ps^2} t^{ps}q^{Nps} (1-tq^{N+2s}) \frac{(t)_{N+s}}{(t)_\infty(q)_s}.
\ee
 {Substitute this expression into \eqref{eq:Nm-fact} and set $j=a+s$, $k=b+s$ and $r=j+k=N+2s$. Then $0\le s\le\min(j,k)$, $a=j-s$, $b=k-s$ and $N+s=r-s$. Using $N=r-2s$ and $p=4m+2$ gives}
\beqn
mN^2 + \binom{N+1}{2} + pNs + ps^2 &=& mr^2 + \binom{r+1}{2} - s, \\
t^{2mN+ps} T^a &=& t^{2mr} T^j (qt)^s.
\eeqn
As a result, \eqref{eq:Nm-fact} becomes
\be
\mathcal{N}_m
= \frac{1}{(t)_\infty} \sum_{j,k=0}^{\infty}
  (-1)^r q^{mr^2+\binom{r+1}{2}} t^{2mr}(1-tq^r) T^j\, C_{j,k},
\qquad
C_{j,k} := \sum_{s=0}^{\min(j,k)}
           \frac{(-t)^s q^{\binom{s}{2}}(t)_{j+k-s}}{(q)_s(q)_{j-s}(q)_{k-s}}.
\ee
By Lemma~\ref{lem:s-conv}, $C_{j,k}=\frac{(t)_j(t)_k}{(q)_j(q)_k}$, so summing over $j+k=r$ gives
\be\label{Qrsers}
Q_r=
\sum_{j=0}^r C_{j,r-j} T^j = \sum_{j=0}^r \frac{(t)_j(t)_{r-j}}{(q)_j(q)_{r-j}} T^j.
\ee
 {Collecting these terms, we obtain}
\beqn
\mathcal{N}_m
&=& \frac{1}{(t)_\infty} \sum_{r=0}^{\infty}
  (-1)^r q^{mr^2+\binom{r+1}{2}} t^{2mr}(1-tq^r)Q_r
\\&=&
\frac{1}{(qt)_\infty} \sum_{r=0}^{\infty}
  (-1)^r q^{mr^2+\binom{r+1}{2}} t^{2mr} \frac{(qt)_r}{(t)_r}\, Q_r
= \cS_m,
\eeqn
where we have  {grouped the summands} according to $r=j+k$ and used $(t)_\infty=(1-t)(qt)_\infty$, and hence $\frac{1-tq^r}{(t)_\infty}=\frac{(qt)_r}{(qt)_\infty(t)_r}$. This establishes the desired equality $\mathcal{N}_m=\cS_m$.
\end{proof}

\bigskip

\subsection*{Step 2: Equality of $\cS_m$ and $\mathcal{B}_m$}

We now  {verify the following seed Bailey pair}.

\begin{lemma}\label{lem:seed-bailey}
Define
\be\label{eq:Q-alpha}
\alpha_r := (-1)^r q^{\binom{r+1}{2}} \frac{1-tq^r}{1-t}\, Q_r,
\qquad
\beta_n := \frac{(t)_n(qt)_n}{(qt^2)_{2n}},
\ee
where $Q_r$ is given in \eqref{Qrsers}.
Then $(\alpha_r,\beta_n)_{r,n\ge 0}$ is a Bailey pair relative to $t^2$, i.e., for every $n\ge 0$,
\be\label{eq:seed-bailey-rel}
\sum_{r=0}^n \frac{\alpha_r}{(q)_{n-r}(qt^2)_{n+r}} = \beta_n.
\ee
\end{lemma}

\begin{proof}
We introduce the generating function for $Q_r$:
\be
G(x) := \sum_{r=0}^{\infty} Q_r x^r = \sum_{r=0}^{\infty} \sum_{j=0}^r \frac{(t)_j(t)_{r-j}}{(q)_j(q)_{r-j}} T^j x^r
= \frac{(tTx)_\infty(tx)_\infty}{(Tx)_\infty(x)_\infty}
= \frac{(tTx)_\infty}{(x)_\infty(1-Tx)},
\ee
where we used the infinite $q$-binomial theorem \eqref{eq:q-binom} and $(Tx)_\infty = (1-Tx)(tx)_\infty$ (as $t=qT$).

Using $(tTx)_\infty=(1-tTx)(t^2 x)_\infty$, $(x)_\infty=(1-x)(qx)_\infty$, and $qT=t$, we factor $(t^2 x)_\infty/(x)_\infty$ out of both $G(x)$ and $G(qx)$:
\be
G(x) = \frac{(t^2 x)_\infty}{(x)_\infty}\,\frac{1-tTx}{1-Tx},
\qquad
G(qx) = \frac{(t^2 x)_\infty}{(x)_\infty}\,\frac{1-x}{1-tx}.
\ee
Because $\frac{1-tTx}{1-Tx}=t+\frac{1-t}{1-Tx}$ and $\frac{t(1-x)}{1-tx}=1-\frac{1-t}{1-tx}$, subtracting gives
\be\label{eq:G-comb}
\sum_{r=0}^{\infty} \frac{1-tq^r}{1-t}\, Q_r x^r
= \frac{G(x)-tG(qx)}{1-t}
= \frac{(t^2 x)_\infty}{(x)_\infty}
  \left(\frac{1}{1-tx}+\frac{1}{1-Tx}-1\right).
\ee

For fixed $n\ge 0$, set $K_n(x) := (q^{-n}x)_\infty/(t^2 q^n x)_\infty$. By the infinite $q$-binomial theorem \eqref{eq:q-binom} (with $a=t^{-2}q^{-2n}$ and argument $t^2 q^n x$), for $0\le r\le n$ we have
\begingroup\setlength{\arraycolsep}{2pt}\medmuskip=2mu\thickmuskip=3mu\relax
\beqn
\operatorname{coef}_{x^{n-r}} K_n(x)
&=& \frac{(t^{-2}q^{-2n})_{n-r}(t^2 q^n)^{n-r}}{(q)_{n-r}}
\\&=&
 \frac{1}{(q)_{n-r}}\prod_{l=r+1}^n(t^2 q^n - q^{-l})
= (-1)^{n-r} q^{\binom{r+1}{2}-\binom{n+1}{2}}
  \frac{(qt^2)_{2n}}{(q)_{n-r}(qt^2)_{n+r}},
  \label{cofsdfsf}
\eeqn\endgroup
where  {we reindexed the product by setting $l=n-i$} and wrote $t^2 q^n - q^{-l} = -q^{-l}(1-t^2 q^{n+l})$.

Now take $\operatorname{coef}_{x^0}$ of $x^{-n}K_n(x)\frac{G(x)-tG(qx)}{1-t}$ to extract the constant term. On the series side, we pair $\operatorname{coef}_{x^r}\frac{G(x)-tG(qx)}{1-t}$ in \eqref{eq:G-comb} with $\operatorname{coef}_{x^{n-r}}K_n(x)$ in \eqref{cofsdfsf} and consider
\begingroup\setlength{\arraycolsep}{1pt}\thinmuskip=2mu\medmuskip=1.5mu\thickmuskip=3mu\relax
\beqn
\operatorname{coef}_{x^0}\!\left(x^{-n}K_n(x)\frac{G(x)-tG(qx)}{1-t}\right)
&=&
\sum_{r=0}^n (-1)^{n-r}\frac{1-tq^r}{1-t} Q_r
 q^{\binom{r+1}{2}-\binom{n+1}{2}}
  \frac{(qt^2)_{2n}}{(q)_{n-r}(qt^2)_{n+r}}
\\&=& (-1)^n q^{-\binom{n+1}{2}} (qt^2)_{2n}
  \sum_{r=0}^n \frac{\alpha_r}{(q)_{n-r}(qt^2)_{n+r}},
  \label{eq26s}
\eeqn\endgroup
where $\alpha_r$ is defined in \eqref{eq:Q-alpha}.

On the product side, we introduce
\begingroup\setlength{\arraycolsep}{2pt}\medmuskip=2mu\thickmuskip=3mu\relax
\beqn
P_n(x)
&=& x^{-n} K_n(x)\frac{(t^2 x)_\infty}{(x)_\infty}
= x^{-n}(q^{-n}x)_n(t^2 x)_n
= \prod_{i=1}^n(x^{-1}-q^{-i})(1-tTq^i x)
 \label{Pnfsf}
\\&=&
 \prod_{i=1}^n(x^{-1}+tTx- q^{-i}-tTq^i)
 = \sum_{m=-n}^n c_m x^m.\qquad
\eeqn\endgroup
  {It follows from} the product that \(P_n((tTx)^{-1})=P_n(x)\), implying \(c_{-j}(tT)^j=c_j\), i.e., \(c_{-j}T^j=c_j t^{-j}\). To account for the remaining factor in \eqref{eq:G-comb}, we expand
\[
\frac{1}{1-tx}+\frac{1}{1-Tx}-1
= \sum_{j=0}^{\infty} t^j x^j + \sum_{j=1}^{\infty} T^j x^j.
\]
As a result,
\begingroup\setlength{\arraycolsep}{2pt}\medmuskip=2mu\thickmuskip=3mu\relax
\beqn
\operatorname{coef}_{x^0}\!\left(P_n(x)\left(\frac{1}{1-tx}+\frac{1}{1-Tx}-1\right)\right)
&=& \sum_{j=0}^n c_{-j} t^j + \sum_{j=1}^n c_{-j} T^j \\
&=& \sum_{j=0}^n c_{-j} t^j + \sum_{j=1}^n c_j t^{-j}
 = P_n(t^{-1})
 \\&=& (-1)^n q^{-\binom{n+1}{2}} (qt)_n(t)_n,
  \label{eq26ss}
\eeqn\endgroup
where in the last step we used the identity obtained from the product form of \(P_n(x)\) in \eqref{Pnfsf},
\be
P_n(t^{-1})
= \prod_{i=1}^n(t-q^{-i})(1-tq^{i-1})
= \prod_{i=1}^n(-q^{-i})(1-tq^i)(1-tq^{i-1})
= (-1)^n q^{-\binom{n+1}{2}} (qt)_n(t)_n.
\ee

Comparing the two expressions for $\operatorname{coef}_{x^0}$ in \eqref{eq26s} and \eqref{eq26ss} gives
\be
 (-1)^n q^{-\binom{n+1}{2}} (qt^2)_{2n}
  \sum_{r=0}^n \frac{\alpha_r}{(q)_{n-r}(qt^2)_{n+r}} = (-1)^n q^{-\binom{n+1}{2}} (qt)_n(t)_n.
\ee
Dividing by $(-1)^n q^{-\binom{n+1}{2}}(qt^2)_{2n}$ yields \eqref{eq:seed-bailey-rel}.
\end{proof}

\begin{theorem}\label{thm:Sm-Bm}
For every $m\in\mathbb{Z}_{\ge 0}$ and independent variables $q,T$ with $t=qT$,
\be
\cS_m = \mathcal{B}_m.
\ee
Together with Theorem~\ref{thm:Nm-Sm}, this establishes $\mathcal{N}_m = \cS_m = \mathcal{B}_m$.
\end{theorem}

\begin{proof}
Using $(qt)_r/(t)_r = (1-tq^r)/(1-t)$ and \eqref{eq:Q-alpha}, we rewrite \eqref{eq:Sm-def} as
\be\label{eq:Sm-alpha}
(qt)_\infty \cS_m = \sum_{r=0}^{\infty} t^{2mr} q^{mr^2} \alpha_r.
\ee

For $m\ge 1$, applying the limiting Bailey chain \eqref{eq:bailey-limit} with $a=t^2$ and $\ell=m$ to Lemma~\ref{lem:seed-bailey} gives
\be
(qt)_\infty \cS_m = \sum_{r=0}^{\infty} t^{2mr} q^{mr^2} \alpha_r=
  (qt^2)_\infty
   \sum_{n_m\ge\cdots\ge n_1\ge 0}
   \frac{t^{2\sum_{i=1}^m n_i}\,q^{\sum_{i=1}^m n_i^2}}
        {\prod_{i=2}^m(q)_{n_i-n_{i-1}}}\,
   \frac{(t)_{n_1}(qt)_{n_1}}{(qt^2)_{2n_1}},
\ee
which yields $\mathcal{B}_m = \cS_m$ upon dividing by $(qt)_\infty$.

For $m=0$, taking $n\to\infty$ in \eqref{eq:seed-bailey-rel} gives
\be
\frac{(qt)_\infty}{(q)_\infty(qt^2)_\infty}\, \cS_0
= \frac{1}{(q)_\infty(qt^2)_\infty}\sum_{r=0}^{\infty}\alpha_r
= \lim_{n\to\infty}\beta_n
= \frac{(t)_\infty(qt)_\infty}{(qt^2)_\infty},
\ee
and therefore $ \cS_0 = (q)_\infty(t)_\infty = \mathcal{B}_0$.
\end{proof}

 \section{An unconventional free-field realization of the VOA associated with   $\cX$} \label{freeXVOA}

 Given the success of free-field screening constructions of the associated VOAs for all other SCFTs, we attempt here to find a similar free-field realization for the remaining $\cX$. 

 We start with two free free bosons:
\[
\phi_i(z)\phi_j(w)\sim\delta_{ij}\log(z-w),
\qquad i,j=1,2,
\]
with background charge 
\[
Q=-\rho_{B_2}=(-\frac32,-\frac12).
\]

Let 
\be
J=\p\phi_1, \qquad
H=\p\phi_2, \qquad
E_{m,n}=e^{m\phi_1+n\phi_2} .
\ee
All products   are understood to be  free-field Wick    normally  ordered, and the  cocycle is 
\(\epsilon((m,n),(r,s))=(-1)^{nr}\).

Then the strong generators are given as follows.   The stress tensor is
\[ 
T=\frac12(J^2+H^2)-\frac32J'-\frac12H' ,
\]
which gives the central charge $  c=-28$.  For $E_{m,n}$, the conformal weight is $h(E_{m,n})=(m^2+n^2+3m+n)/2$, and the fermion parity is  $(-1)^{m+n}$.

  The two fermionic generators of weight two are
\beqn
\Lambda_+ &=& E_{1,0}+\left(-J+\frac32 H\right)E_{0,1},\\
\Lambda_- &=& -\frac18 E_{-1,0}'''
+\frac34(H^2-H')E_{-1,0}'
+\frac38(2HH'-H'')E_{-1,0}\nonumber\\
&&{}-\frac12 J E_{0,-1}'+\frac34 E_{0,-1}''
-\frac38\left[(3J-H)^2-3J'+H'\right]E_{-2,1}.
\eeqn
The three bosonic generators of weight three are  
\beqn
W_{++}(w) &=& 2E_{1,1}(w)+E_{0,2}(w),\\
W_{+-}(w) &=& \operatorname{Res}_{z=w}
\left[\Lambda_+(z)\Lambda_-(w)\right]-\frac12\p T(w),\\
W_{--}(w) &=& \operatorname{Res}_{z=w}
\left[\Lambda_-(z)\Lambda_-(w)\right].
\eeqn
In a more covariant form, they are just $W_{ab}=\tfrac12((\Lambda_a)_{(0)}\Lambda_b+(\Lambda_b)_{(0)}\Lambda_a)$.

Using this free field realization, one can verify the following null relations directly:
\be
\mathcal N^{(5)}_{abc}
=(W_{(ab}\Lambda_{c)})=0, \qquad 
\mathcal N^{(6)}_{abcd}
=(W_{(ab}W_{cd)})=0,\qquad \cdots. 
\ee

Furthermore, we find that the VOA can be realized as   the sub-VOA of the lattice VOA  $V_{Q(B_2)}$ associated with the root lattice of $B_2$:
\be
\cV_\cX\cong \ker S\cap \ker P \subset V_{Q(B_2)},
\ee
where the first is a screening charge
\be
S 
 =\oint\frac{dz}{2\pi i}\,e^{\phi_2(z)}.
\ee
The second operator, $P$, is a spectral projector, defined by
\be\label{Pdef}
P=\frac{e^{2\pi iN/5}-1}{e^{2\pi i/5}-1}, \qquad
N\mathcal O(w)=
\oint_w\frac{dz}{2\pi i}(z-w)\Theta(z)\mathcal O(w),
\ee
 where 
\beqn
\Theta&=&E_{1,-1}-\frac{11}{4}E_{-2,2} +\frac14\left(7J^2+4JH+9H^2-3J'+5H'\right) \nonumber\\
&&
+\frac14\left(5J^2-3JH-H^2+3J'-5H'\right)E_{-1,1}.
\eeqn
Here $\Theta$ has weight two, whereas an ordinary screening current has weight one.

The screening charge $S$ is nilpotent, whereas $P$ can be shown to be idempotent
\be
S^2=0, \qquad P^2=P.
\ee
The usage of $P$ thus makes this  construction   very unconventional. Nevertheless we are able to reproduce the supercharacter by enumerating the states in the joint kernel explicitly, up to $q^{20}$. 
One can also check that the previous strong generators are indeed in the kernels of $S$ and $P$.   \footnote{By computing the double poles with \(\Theta\), we find that each strong generator belongs to a direct sum of eigenspaces of \(N\) with eigenvalues in \(5\mathbb Z\). Consequently, \(P\) annihilates all the strong generators.}
  It would be interesting to understand this better and potentially find broader generalizations of this construction of VOAs. 
%  

% Bibliography embedded in this review copy for portability.
% To use the author's BibTeX database instead, replace this environment.
 
 \bibliographystyle{JHEP} 
% \bibliography{ref} 
 
 \bibliography{Higgsless_VOA_refs}
 
 % \bibliography{/Users/hongliang/References/references}

\end{document}